\documentclass[12pt]{article}
\usepackage{amsfonts}
\usepackage{amssymb}
\usepackage{graphicx}
\usepackage{setspace}
\usepackage{natbib}
\usepackage{amsmath}
\usepackage{amsthm}
\allowdisplaybreaks[2]
\usepackage{palatino}
\usepackage{paralist}
\usepackage{subcaption}
\usepackage{xcolor}

\usepackage{multirow}
\usepackage{booktabs}
\usepackage{array}
\usepackage{dsfont}
\usepackage{indentfirst}
\usepackage{enumerate}
\usepackage{longtable}
\usepackage{caption}
\usepackage{tikz}
\usepackage{lscape}
\usepackage{adjustbox}
\usetikzlibrary{arrows,arrows.meta,positioning,calc}
\usepackage[ruled,linesnumbered]{algorithm2e}
\DontPrintSemicolon
\newdimen\nodeDist
\usepackage[hyperindex,breaklinks]{hyperref}
\hypersetup{colorlinks=true,
	linkcolor=blue,       
	citecolor=blue,
	filecolor=magenta,
	urlcolor=cyan
}  

\usepackage[toc,page]{appendix}
\usepackage{threeparttable} 
\usepackage{placeins}

\usepackage[left = 1in, right = 1in, top = 1in, bottom = 1in]{geometry}
\AtBeginDocument{
  \setlength{\abovedisplayskip}{1pt}
  \setlength{\belowdisplayskip}{1pt}
  \setlength{\abovedisplayshortskip}{1pt}
  \setlength{\belowdisplayshortskip}{1pt}
}
\usepackage{titlesec}
\titleformat*{\section}{\large\bfseries}
\titleformat*{\subsection}{\normalsize\bfseries}
\titleformat*{\subsubsection}{\normalsize\bfseries}
\titleformat*{\paragraph}{\normalsize\bfseries}

\titlespacing{\section}{0pt}{*1.5}{*1.5}
\titlespacing{\subsection}{0pt}{*1.5}{*1.5}
\titlespacing{\subsubsection}{0pt}{*1.2}{*1.2}
\titlespacing{\paragraph}{0pt}{*1.5}{*1.5}
\newtheorem{lemma}{Lemma}
\newtheorem{theorem}{Theorem}
\newtheorem{proposition}{Proposition}
\newtheorem{assumption}{Assumption}
\theoremstyle{remark}
\newtheorem{remark}{Remark}

\newcommand{\MAX}{\text{MAX}}
\let\textORI\text
\renewcommand{\text}[1]{\textORI{\upshape #1}}

\newcommand{\utwi}[1]{\mbox{\boldmath $ #1$}}

\newcommand{\bB}{{\utwi{B}}}
\newcommand{\bC}{{\utwi{C}}}
\newcommand{\bD}{{\utwi{D}}}
\newcommand{\bE}{{\utwi{E}}}
\newcommand{\bF}{{\utwi{F}}}
\newcommand{\bG}{{\utwi{G}}}
\newcommand{\bH}{{\utwi{H}}}

\newcommand{\bL}{{\utwi{L}}}

\newcommand{\bR}{{\utwi{R}}}

\newcommand{\bU}{{\utwi{U}}}
\newcommand{\bV}{{\utwi{V}}}
\newcommand{\bW}{{\utwi{W}}}
\newcommand{\bX}{{\utwi{X}}}
\newcommand{\bY}{{\utwi{Y}}}
\newcommand{\bZ}{{\utwi{Z}}}

\newcommand{\hbU}{\widehat{\utwi{U}}}

\newcommand{\hbZ}{\widehat{\utwi{Z}}}

\newcommand{\hbC}{\widehat{\utwi{C}}}

\newcommand{\hbW}{\widehat{\utwi{W}}}

\newcommand{\bLambda}{{\utwi{\mathnormal\Lambda}}}

\newcommand{\bGamma}{{\utwi{\mathnormal\Gamma}}}

\newcommand{\cA}{{\cal A}}

\newcommand{\cC}{{\cal C}}

\newcommand{\cE}{{\cal E}}
\newcommand{\cF}{{\cal F}}

\newcommand{\cX}{{\cal X}}

\def\I{\text{I}}
\def\II{\text{II}}
\def\III{\text{III}}
\def\IV{\text{IV}}

\def\E{\mathbb{E}}
\def\P{\mathbb{P}}

\def\R{\mathbb{R}}
\def\mat{\hbox{\rm mat}}
\def\vec{\hbox{\rm vec}}

\title{\vspace{-1cm}\large{\bf High-Frequency Integrated Covariance Estimation with Weak Factors and Characteristics Tensor Time Series} \thanks{\scriptsize{
We thank Yingying Li and seminar and conference participants at City University of Hong Kong and the 3rd HKUST IAS-SBM Joint Workshop Financial Econometrics in the Big Data Era and the 3rd Annual Conference of the Greater Bay Econometrics Study Group for invaluable comments and discussions.
Cui (E-mail: \texttt{liyuan.cui@cityu.edu.hk}), Feng (E-mail: \texttt{gavin.feng@cityu.edu.hk}), and Li (E-mail: \texttt{jiayali6-c@my.cityu.edu.hk}) are at the City University of Hong Kong; Han (E-mail: \texttt{yuefeng.han@nd.edu}) is at the University of Notre Dame.
}}
}

\author{\normalsize{Liyuan Cui} \and \normalsize{Guanhao Feng} \and \normalsize{Yuefeng Han} \and \normalsize{Jiayan Li}}

\date{}

\begin{document}
	
\maketitle
\vspace{-1cm}

\begin{abstract}
\noindent
\onehalfspacing
We develop a high-dimensional integrated covariance estimator for noisy, asynchronously observed high-frequency asset returns with weak factors and unknown asset groups. Global factors and microstructure noise can mask group-specific signals. We learn the groups by modeling lower-frequency asset characteristics as a group-structured tensor time series. Group principal component analysis (GPCA) pools intraday returns within groups to reduce idiosyncratic noise and recover weak group factors of heterogeneous strength. Under group separation and regularity conditions, GPCA with the estimated groups attains the convergence rates of the oracle that knows the groups. When the average group size grows faster than the idiosyncratic sparsity, grouping reduces the error bound for weak group factors relative to direct PCA, even when the true global component is removed for the latter. An extension, GPCA-TSR, relaxes loading orthogonality and allows the loadings to vary within groups. In the baseline simulations, GPCA approaches oracle accuracy and has lower covariance estimation errors than return-based benchmarks. For S\&P~100 stocks over 2015--2024, GPCA-TSR delivers the lowest out-of-sample minimum-variance portfolio volatility at all nine gross-exposure bounds and the highest Sharpe ratio at six.
\end{abstract} 

\vspace{0.2cm}

{\small\setstretch{1}\noindent\textbf{Keywords:} Asynchronous trading; Continuous-time factor model; Group principal component analysis; Latent group structure; Market microstructure noise; Portfolio allocation.\par}

\newpage

\section{Introduction}

Estimating high-dimensional integrated covariance matrices from high-frequency returns is important for dynamic portfolio allocation (e.g., \citealt*{fan2012vast}; \citealt{cai2020high}), risk management, and the analysis of multi-asset derivatives \citep{ait2010high}.
Asynchronous trading, market microstructure noise, and high dimensionality complicate covariance estimation \citep{barndorff2011multivariate,jacod2009microstructure,zheng2011estimation}. 
While synchronization and pre-averaging address asynchronous trading and microstructure noise, high dimensionality is commonly handled through principal component analysis (PCA)-based factor models, which decompose the covariance matrix into a low-rank common component and a sparse idiosyncratic component \citep{ait2017using,fan2018robust,DaiLuXiu2019}.

However, conventional PCA relies on strong factors and has difficulty separating weak factors from noisy intraday returns alone. Weak factors are prevalent in financial markets and matter directly for covariance estimation, as factors affecting only subsets of assets still drive cross-sectional comovement \citep{giglio2025test}.  Existing work addresses weak factors either by regularizing factor extraction within a single panel \citep[e.g.,][]{cui2024regularized} or by borrowing strength from an auxiliary panel, as in target PCA \citep{duan2024target}. For high-frequency data, the auxiliary source should reveal which assets share exposures to the weak factors, a structure that strong global factors and microstructure noise can obscure in intraday returns alone.

Asset characteristics provide a natural auxiliary source of information about how asset returns move together \citep{zou2022inference}, and characteristic-based factor models use them to specify factor loadings \citep{connor2012efficient,kelly2019characteristics}. Traditional portfolio sorting groups stocks by a few prespecified characteristics to diversify idiosyncratic risk and construct common factors. More recently, \citet{cong2025sparse} use tree-based methods to group stocks by characteristics and identify group-specific uncommon factors.

In this paper, we propose a high-frequency group principal component analysis (GPCA) estimator of the integrated covariance matrix. It combines a discrete-time group tensor time series model for characteristics with a continuous-time factor model for the corresponding intraday prices. 
Unlike target PCA, which links two panels through shared common factors, GPCA links the two data sources through shared latent asset groups, allowing characteristics and returns to enter at different frequencies.
In the return model, assets within a group share the same group-factor loadings, and a group factor can affect several groups with different exposures. Global-factor loadings can vary across individual assets, including within groups. Under orthogonality conditions, the integrated covariance matrix is the sum of a group component, a global component, and a sparse idiosyncratic component. The groups are unknown, and we learn them from the lower-frequency characteristics, which form an asset-by-characteristic matrix/tensor time series.
We do not rely on fixed industry classifications or prespecified loading functions. Instead, we assume that the assets and the characteristics each fall into latent groups, so that, at every time point, the signal in the characteristics tensor is constant within each block of asset and characteristic groups. 
Jointly clustering assets and characteristics pools information across assets, characteristics, and time. When the grouping signal is sufficiently strong, we can recover the groups even from a short history of characteristics.

The estimation proceeds as follows. We first estimate the latent groups by a tensor time series clustering procedure.
We then synchronize and pre-average intraday prices to account for asynchronous trading and microstructure noise. When the memberships are recovered correctly, averaging returns within groups removes the global component and reduces idiosyncratic variation. GPCA therefore applies PCA to the group averages to estimate the weak group component, and then applies PCA to the residual returns, after the fitted group component is subtracted, to estimate the global component. GPCA can be extended by a time series regression (TSR) of the individual asset returns on the factors extracted from the group averages, which reconstructs asset-level loadings. This extension, GPCA-TSR, allows for within-group loading heterogeneity and relaxes the orthogonality restriction on the loading spaces.

Theoretical analysis shows how group information learned from characteristics time series improves weak-factor recovery and integrated covariance estimation. Under mild conditions, we recover the asset memberships exactly up to relabeling with probability tending to one. GPCA with the estimated groups therefore attains the same convergence rates as the oracle that knows the groups. Under orthogonality conditions, we establish convergence rates for the estimated factors, loadings, and covariance components as well as the integrated covariance matrix and its inverse. By exploiting the group structure, GPCA relaxes the factor-strength condition required for consistent weak-factor estimation relative to direct PCA. When the average group size grows faster than the idiosyncratic sparsity level, it also reduces the high-frequency sampling
error in the low-rank group covariance component relative to direct PCA, even when the true global component is removed for the latter. Under nonorthogonal loadings or within-group loading heterogeneity, GPCA-TSR removes the misspecification bias of group-constrained GPCA while retaining the relaxed factor-strength condition. 

In simulations with noisy and asynchronous observations, GPCA recovers the common component more accurately out of sample than return-only PCA or return-based grouping. The simulations also illustrate a bias--variance trade-off: GPCA is more accurate when the loadings are nearly homogeneous within groups, and GPCA-TSR is more accurate when they vary substantially within groups. In an application to S\&P~100 constituents over 2015--2024, we form monthly minimum-variance portfolios under gross-exposure constraints. The portfolio based on our method achieves the lowest out-of-sample volatility at all nine exposure bounds and the highest Sharpe ratio at six. It also improves on the same estimator with the Fama--French 12 industries as groups, which indicates that daily trading characteristics capture cross-industry comovement and help identify which stocks to pool when estimating integrated covariance.

\paragraph{Related work.}
Our paper relates to the literature on high-dimensional integrated covariance estimation from high-frequency data.
\citet{ait2017using} develop a PCA-based estimator for synchronous observations without microstructure noise, while \citet{DaiLuXiu2019} compare estimators under different assumptions about what is known about the factors and loadings, using noisy and asynchronous data.
\citet{chen2020trolls} use a two-scale estimator of spot covariance to conduct PCA with noisy, asynchronous returns.
\citet{fan2018robust} address heavy tails,
and \citet{kong2023discrepancy} examine the effects of time variation in the factor space.
We study integrated covariance estimation from noisy, asynchronous prices when the loadings also have an unknown group structure.

Our focus on weak factors connects this paper to work on factor recovery in large panels.
\citet{freyaldenhoven2022factor} and \citet{bai2023approximate} study weak factors in low-frequency settings.
\citet{lettau2020factors} add a pricing-error penalty to PCA, while \citet{giglio2026prediction} use supervised PCA to recover weak factors by screening predictors based on their correlations with the prediction target.
Using a single panel of high-frequency returns, \citet{cui2024regularized} develop a regularized covariance estimator that accommodates weak factors and is related to weighted group LASSO.
In contrast, our GPCA uses group information learned from characteristics to pool returns and reduce idiosyncratic variation.

Our loading specification also relates to grouped and constrained factor models and to the use of characteristics in factor estimation.
\citet{choi2023global} distinguish global factors from local factors confined to individual groups, and
\citet{zhang2026hierarchical} use characteristic-driven portfolio weights to estimate global and group-specific factors.
Other approaches impose prior loading restrictions \citep{tsai2010constrained, chen2020constrained} or infer groups from the financial panel itself \citep{ando2017clustering}.
Characteristics have also been used to specify loading functions \citep[e.g.,][]{connor2012efficient,kelly2019characteristics,chen2026unified}, to forecast stock correlations \citep{bollerslev2026forecasting}, and to partition stocks by panel trees \citep{cong2025growing}.
We use characteristics to learn a discrete restriction on high-frequency loadings. Assets in the same latent group share their group-factor exposures, and the same factor can have different loadings across groups.
For the grouping step, we build on tensor clustering and tensor time series analysis \citep{han2022exact,han2024tensor,han2024cp,han2022rank,chen2025modewise,chen2026estimation}.
Most closely related, \citet{han2022exact} establish exact recovery of group memberships in tensor block models, and \citet{cui2026estimation} estimate shared memberships in a coupled vector--tensor group factor model.
We use shared memberships to link a discrete-time group time series model for lower-frequency characteristics with a continuous-time factor model for noisy and asynchronously observed asset prices.

\paragraph{Organization.}
Section~\ref{sec:model} introduces the model and estimation procedure. Section~\ref{sec:theoretical} pre\-sents the assumptions and establishes the convergence rates. Section~\ref{sec:orthogonality-extensions} extends the framework to nonorthogonal loadings and within-group loading heterogeneity. Sections~\ref{sec:simulation} and~\ref{sec:empirical} report the simulation results and the empirical application to the S\&P~100, respectively. Section~\ref{sec:conclusion} concludes. The Supplementary Material contains the parameter selection details, the tensor clustering algorithms, additional simulations, the data processing and the list of characteristics, and the proofs.

\paragraph{Notation.}
For scalars $a$ and $b$, let $a\wedge b=\min\{a,b\}$. For positive sequences $a_n$ and $b_n$, we write $a_n\gg b_n$ if $b_n/a_n\to 0$, and $a_n\asymp b_n$ if $a_n/b_n$ is bounded above and away from zero; $\asymp_p$ is the analog in probability.
Let $d$ denote the order of the characteristics tensor at each time point, excluding the time mode. For dimensions $p_j$ and group numbers $m_j$, $j=1,\ldots,d$, define
$ p_{-j}=\prod_{k\ne j}p_k$, $m_{-j}=\prod_{k\ne j}m_k $,
$m_*=\prod_{j=1}^d m_j$,
and $\bar p=\max_{1\le j\le d}p_j$, $\bar m=\max_{1\le j\le d}m_j$.
For a tensor $\cA\in\mathbb R^{p_1\times\cdots\times p_d}$,
$\operatorname{mat}_j(\cA)\in\mathbb R^{p_j\times p_{-j}}$
denotes its mode-$j$ matricization, and $\cA\times_j U$ denotes the mode-$j$ tensor-matrix product.
We write $\cA\times_{j=1}^d U_j$ for successive products along all $d$ modes.
For a vector $v$, $\|v\|_2$ and $\|v\|_1$ denote its Euclidean and $\ell_1$ norms. For a matrix $A$, $\|A\|$, $\|A\|_F$, and $\|A\|_{\MAX}$ denote the spectral, Frobenius, and entrywise maximum norms, respectively, and $\lambda_j(A)$ and $\lambda_{\min}(A)$ denote the $j$th largest and the smallest eigenvalues of a symmetric $A$.
For a positive-definite matrix $\Sigma\in\mathbb R^{p_1\times p_1}$, define
$\|A\|_\Sigma=p_1^{-1/2}\|\Sigma^{-1/2}A\Sigma^{-1/2}\|_F$.

\section{High-Frequency Covariance Estimation with Unknown Groups} \label{sec:model}

This section introduces the partially grouped continuous-time factor model, the characteristics tensor time series used to recover latent group memberships, and the proposed GPCA integrated covariance estimator.

\subsection{A Continuous-Time Factor Model for High-Frequency Data} \label{sec:hf-estimator}

Let $\{Y_t: t \in [0,T]\}$ denote a $p_1$-dimensional log-price process modeled as a continuous It\^{o} semimartingale under the partially grouped continuous-time factor model
\begin{align}
Y_t
& = M_1 \beta^{G} G_t + \beta^{H} H_t + Z_t \in \mathbb{R}^{p_1}, \qquad t \in [0,T], \label{eq:partial_y} \\
\text{d}G_t
& = g_t \, \text{d}t + \eta^{G}_t \, \text{d}W^{G}_t, \quad
\text{d}H_t = h_t \, \text{d}t + \eta^{H}_t \, \text{d}W^{H}_t, \quad
\text{d}Z_t = \gamma_t \, \text{d}B_t, \label{eq:partial_GH}
\end{align}
where $M_1 \in \{0,1\}^{p_1 \times m_1}$ assigns each of the $p_1$ assets to one of $m_1$ latent groups, $\beta^{G} \in \mathbb{R}^{m_1 \times r_G}$ and $\beta^{H} \in \mathbb{R}^{p_1 \times r_H}$ are the group- and asset-level loading matrices with fixed factor numbers $r_G$ and $r_H$, and $G_t \in \mathbb{R}^{r_G}$, $H_t \in \mathbb{R}^{r_H}$, and $Z_t \in \mathbb{R}^{p_1}$ are continuous It\^{o} semimartingales representing the group factors, global factors, and idiosyncratic component, respectively, driven by standard Brownian motions $W^G$, $W^H$, and $B$. Thus, all assets in group $k$ load on the group factors through the same row $\beta^G_{k\cdot}$ of $\beta^G$, whereas their loadings on the global factors are unrestricted. The factor drift processes $g_t$ and $h_t$ are progressively measurable, while $\eta^G_t$, $\eta^H_t$, and $\gamma_t$ are c\`adl\`ag.\footnote{Following \citet{fan2018robust}, we omit the idiosyncratic drift in $Z_t$, as drift terms are typically negligible for integrated covariance estimation over a fixed horizon $T$.} Define
$
 E^G
 = T^{-1} \int_0^T \eta^G_t(\eta^G_t)^\top \, \text{d}t,
 E^H
 = T^{-1} \int_0^T \eta^H_t(\eta^H_t)^\top \, \text{d}t,
 \bGamma = T^{-1} \int_0^T \gamma_t \gamma_t^\top \, \text{d}t
$,
and assume that $e^G_t=\eta^G_t(\eta^G_t)^\top$, $e^H_t=\eta^H_t(\eta^H_t)^\top$, and $\gamma_t \gamma_t^\top$ are positive definite.

In high-frequency data, different assets are observed at different times, and the observed log prices are contaminated by microstructure noise. For asset $a$, the observed log price at
its $j$th observation time $t_{a,j}$ is
$Y_{a,t_{a,j}}^\star = Y_{a,t_{a,j}} + \varepsilon_{a,t_{a,j}}$, where $\varepsilon_{a,t_{a,j}}$ may exhibit serial dependence and may also be correlated with the latent factor process. Based on contaminated high-frequency observations $\{Y^{\star}_{a,t_{a,j}}\}$, our target is the integrated covariance matrix
$$
\Sigma = T^{-1} \int_0^T c_t \, \text{d}t,
$$
where $c_t$ is the instantaneous (or spot) covariance matrix of $Y_t$ and $T>0$ is typically fixed in the high-frequency literature. When $G$, $H$, and $Z$ have zero quadratic covariation with one another (Assumption~\ref{asmp:Orthogonal}),
\begin{equation}
\Sigma = M_1 \beta^{G} E^G (\beta^{G})^\top M_1^\top + \beta^{H} E^H (\beta^{H})^\top + \bGamma,
\label{eq:Sigma-decomp}
\end{equation}
which is the sum of a low-rank group component, a low-rank global component, and an idiosyncratic component. We assume that $\bGamma$ is sparse (Assumption~\ref{asmp:sparsity}).

The membership matrix $M_1$ is unknown. We learn it from lower-frequency characteristics of the assets, as described next.

\subsection{A Group Tensor Time Series Model for Characteristics} \label{sec:chars-tensor}

Characteristics are widely available at lower frequencies, including daily observations, and contain information about cross-sectional factor exposures \citep[e.g.,][]{kelly2019characteristics}.
We model the characteristics across assets jointly as a short matrix or tensor time series.
We impose latent group structures on the characteristics and assets, and pool information across different tensor modes to recover the memberships.
These memberships then guide high-dimensional integrated covariance estimation.

Specifically, let $\cX_s \in \mathbb R^{p_1\times\cdots\times p_d}$, $s = 1,\ldots,T_x$, denote the characteristics tensor at time $s$ and $T_x$ denote the number of characteristic snapshots used to estimate membership.\footnote{For example, within a one-month covariance-estimation window, we typically have $T_x \approx 21$ for daily characteristics.} We consider a group tensor time series model for $\cX_s$ as
\begin{align}
\cX_s
= \cC_s \times _{j=1}^{d} M_j
+
\cE_s.
\label{eq:char-tensor}
\end{align}
Here $\cC_s \in \mathbb R^{m_1\times\cdots\times m_d}$ is the latent core tensor, and $\cE_s \in \mathbb R^{p_1\times\cdots\times p_d}$ contains idiosyncratic errors. For each mode $j = 1,\ldots,d$, $M_j \in \{0,1\}^{p_j\times m_j}$ assigns the $p_j$ members of mode $j$ to $m_j$ groups, with exactly one unit entry in each row. The first mode indexes the $p_1$ assets and shares the membership matrix $M_1$ with the high-frequency return model \eqref{eq:partial_y}, while the remaining modes $j = 2,\ldots,d$ index the characteristic dimensions (for instance, $p_2$ characteristics when $d = 2$).
Stacking the observations and core tensors along time gives $\cX \in \mathbb R^{p_1\times\cdots\times p_d\times T_x}$ and $\cC \in \mathbb R^{m_1\times\cdots\times m_d\times T_x}$. Model~\eqref{eq:char-tensor} can be viewed as a tensor block model \citep{han2022exact} with a time-varying core and time-invariant memberships: entries of $\cX_s$ in the same block of groups share the same mean.

\subsection{The Group PCA (GPCA) Integrated Covariance Estimator} \label{sec:algorithms}

We first review the standard synchronization and pre-averaging steps for asynchronous and noisy data,
and then describe how the characteristics-based grouping enters the estimation of the factor model and the covariance construction.

\paragraph{Synchronization.}
We align asynchronous intraday observations using refresh-time synchronization \citep{barndorff2011multivariate}. Specifically, for each asset $a \in \{1,\ldots,p_1\}$, let $0 = t_{a,0} < t_{a,1} < \cdots < t_{a,N_a(T)} \le T$ denote its asynchronous observation times, where $N_a(t)$ counts its observations in $(0,t]$. Setting $t_0 = 0$, the first refresh time is $t_1 = \max_{1 \le a \le p_1} t_{a,1}$, and subsequent refresh times are constructed recursively as
\begin{align*}
t_{i+1}
= \max_{1 \le a \le p_1} \big\{ t_{a, N_a(t_i)+1} \big\},
\qquad i = 1, \ldots, n - 1,
\end{align*}
yielding $0 = t_0 < t_1 < \cdots < t_n \le T$ such that every asset has at least one observation in $(t_{i-1}, t_i]$ for $1 \le i \le n$. At each refresh time $t_i$, we retain the most recent observation of asset $a$ at or before $t_i$, occurring at $t_{a, N_a(t_i)} \in (t_{i-1}, t_i]$ for $i = 1, \ldots, n$ (with $t_{a, N_a(t_0)} = t_{a,0} = 0$). Collecting these synchronized observations at step $i = 0, \ldots, n$, define $Y_i^{\star} = (Y_{a, t_{a, N_a(t_i)}}^{\star})_{a=1}^{p_1}$, 
$\varepsilon_i = (\varepsilon_{a, t_{a, N_a(t_i)}})_{a=1}^{p_1}$, 
and the residual $Z_i^{\star} = Y_i^{\star} - (Y_{t_i} - Z_{t_i}) = Z_{t_i} + \varepsilon_i + (Y_{a, t_{a, N_a(t_i)}} - Y_{a, t_i})_{a=1}^{p_1}$, which collects the idiosyncratic process at $t_i$, the microstructure noise, and the asynchronous observation error.
Let $\bY^{\star} = (Y_0^{\star}, \ldots, Y_n^{\star})$.

\paragraph{Pre-averaging.}
After synchronization, we use the pre-averaging method of \citet{jacod2009microstructure} to reduce the effect of microstructure noise. Following \citet{DaiLuXiu2019}, we use overlapping blocks of size $k_n$ satisfying
\begin{align*}
\frac{k_n}{n^{1/2 + \delta}}
= \theta + o(n_{\delta}^{-1/2}),
\end{align*}
where $\theta>0$ and $0<\delta<1/2$. Define the effective sample size $n_\delta$ by $n_\delta^{-1/2} = n^{-1/4+\delta/2} + n^{-2\delta}$.
The two terms capture a bias--variance trade-off, where $n^{-1/4+\delta/2} \asymp (k_n/n)^{1/2}$ reflects the stochastic error of the estimator and $n^{-2\delta} \asymp n/k_n^2$ reflects the bias from microstructure noise.
We refer to errors of order $n_\delta^{-1/2}$, up to a logarithmic factor, as the \textbf{high-frequency sampling error}.
When $\delta = 1/10$, both terms are of order $n^{-1/5}$ and $n_\delta \asymp n/k_n$.

For a vector sequence $V=(V_i)_{i=0}^{n}$, define $\Delta_i^n V=V_i-V_{i-1}$ for $i=1,\ldots,n$, where $V_i\in\{G_{t_i},H_{t_i},Y_{t_i},Z_{t_i},Y_i^{\star},Z_i^{\star},\varepsilon_i\}$.
Let $K$ be a continuous, piecewise continuously differentiable weight function on $[0,1]$ with a piecewise Lipschitz derivative $K'$, and define $\psi_2=\int_0^1 K^2(s)\,\text{d}s$.\footnote{We require $K(0)=K(1)=0$ and $\psi_2>0$. A simple choice is $K(s)=s\wedge(1-s)$.}
The pre-averaged return vectors are
\begin{align}
\bar{V}_i
&= \sum_{j=1}^{k_n-1}
K\biggl(\frac{j}{k_n}\biggr)\Delta_{i+j}^n V,
\qquad i=0,\ldots,n-k_n+1.
\label{equ: pre-avg}
\end{align}
Let $N=n-k_n+2$ and collect these vectors as $\bar{\bV}=(\bar{V}_0,\ldots,\bar{V}_{N-1})$.
Then $\bar{\bY},\bar{\bY}^{\star}\in\mathbb R^{p_1\times N}$, $\bar{\bG}\in\mathbb R^{r_G\times N}$, and $\bar{\bH}\in\mathbb R^{r_H\times N}$, where $\bar{\bY}$ is constructed from the latent prices $Y_{t_i}$ and $\bar{\bY}^{\star}$ is constructed from the synchronized noisy observations $Y_i^{\star}$. Throughout, $w_n = \frac{n}{n - k_n + 2} \frac{1}{\psi_2 k_n T}$ denotes the normalizing constant of pre-averaging, so that $w_n \bar{\bY}^{\star} (\bar{\bY}^{\star})^\top$ is the pre-averaged estimator of $\Sigma$.

\paragraph{GPCA integrated covariance estimator.}
The membership matrix $M_1$ is the only link between the two data sources. The characteristics and the returns therefore enter at their own observation frequencies and need not be aligned in time.

The proposed GPCA estimator is motivated by the joint least squares problem:
\begin{equation}
\operatorname*{arg\,min}_{M_1,\ldots,M_d,\beta^G,\bar{\boldsymbol{G}},\beta^H,\bar{\boldsymbol{H}},\cC} \| \bar{\bY}^{\star} - M_1 \beta^G \bar{\bG} - \beta^H \bar{\bH} \|_F^2 + \lambda_{\cX} \| \cX - \cC \times_{j=1}^{d} M_j \|_F^2 ,
\label{eq:pre-avg loss}
\end{equation}
where $\lambda_{\cX}>0$ balances the two data sources. Minimizing \eqref{eq:pre-avg loss} jointly over the discrete memberships is computationally intractable, and the returns carry little information about $M_1$ when the group factors are weak. We therefore estimate the memberships from $\cX$ alone and then the factors and loadings from the returns, in three steps.

\emph{Step 1: Groups from characteristics.} We estimate $M_1,\ldots,M_d$ from $\cX_s$ by Tensor Time-Series Spectral Clustering (TTSC) followed by Tensor Time-Series Lloyd (TTLloyd), given in Algorithms~\ref{alg:TTSC} and~\ref{alg:TTLloyd} in the Supplementary Material. TTSC projects each mode of $\cX_s$ onto its leading singular subspace, estimated by pooling the $T_x$ dates, and applies $k$-means to the rows of the projected matricization. TTLloyd then alternates between averaging $\cX_s$ within the current groups to update the centroids and reassigning each row to its nearest centroid. Let $\widehat{M}_1$ denote the resulting estimate of $M_1$ and $\widehat{P}_1 = (\widehat{M}_1^\top \widehat{M}_1)^{-1} \widehat{M}_1^\top$ the corresponding group-averaging matrix.

\emph{Step 2: Group factors from group averages.} Let $P_1 = (M_1^\top M_1)^{-1} M_1^\top$. Since $P_1 M_1 = I_{m_1}$, and $P_1 \beta^H = 0$ under the orthogonality condition $M_1^\top \beta^H = 0$, model~\eqref{eq:partial_y} gives
$P_1 \bar{\bY}^{\star} = \beta^G \bar{\bG} + P_1 \bar{\bZ}^{\star}.$
Averaging within groups thus removes the global component and reduces the idiosyncratic and noise variation, while it retains the (possibly weak) group component. We apply PCA to the $m_1 \times N$ panel $\widehat{P}_1 \bar{\bY}^{\star}$: the rows of $w_n^{1/2} \widehat{\bar{\bG}}$ are its $r_G$ leading right singular vectors, so that $w_n \widehat{\bar{\bG}} \widehat{\bar{\bG}}^\top = I_{r_G}$, and $\widehat{\beta}^G = w_n \widehat{P}_1 \bar{\bY}^{\star} \widehat{\bar{\bG}}^\top$. 

\emph{Step 3: Global factors from residuals.} We apply PCA in the same way to the residual panel $\bar{\bY}^{\star} - \widehat{M}_1 \widehat{\beta}^G \widehat{\bar{\bG}}$ and obtain $(\widehat{\beta}^H, \widehat{\bar{\bH}})$ with $r_H$ factors.

Let $\widehat{\bar{\bY}} = \widehat{M}_1 \widehat{\beta}^G \widehat{\bar{\bG}} + \widehat{\beta}^H \widehat{\bar{\bH}}$ denote the fitted common component. We then construct the low-rank and raw idiosyncratic covariance estimators as
\begin{align}
\widehat{\bL}
= w_n \widehat{\bar{\bY}} \widehat{\bar{\bY}}^{\top},
\qquad
\widehat{\bGamma}
= w_n \bigl(\bar{\bY}^{\star} - \widehat{\bar{\bY}}\bigr)
\bigl(\bar{\bY}^{\star} - \widehat{\bar{\bY}}\bigr)^{\top}.
\label{eq:L-Gamma-hat}
\end{align}
We obtain the sparse idiosyncratic estimator $\widehat{\bGamma}^S$ by entrywise adaptive thresholding \citep{fan2013large, DaiLuXiu2019} on the off-diagonal entries of $\widehat{\bGamma}$,
\begin{align}
\widehat{\bGamma}_{ij}^S
= \begin{cases}
\widehat{\bGamma}_{ij}, & i = j, \\
s_{\lambda_{ij}}(\widehat{\bGamma}_{ij}), & i \neq j,
\end{cases}
\qquad
\lambda_{ij}
= \lambda_n \bigl(\widehat{\bGamma}_{ii} \widehat{\bGamma}_{jj}\bigr)^{1/2},
\label{eq:threshold}
\end{align}
where $s_{\lambda}$ is a general thresholding rule such as hard, soft, or SCAD thresholding \citep{fan2001variable}, and $\lambda_n \geq 0$ is chosen as the smallest threshold such that each row of $\widehat{\bGamma}^S$ has at most a prespecified number of nonzero entries, motivated by \citet{DaiLuXiu2019}. 
The GPCA integrated covariance estimator is then
\begin{align}
\widehat{\Sigma}_{\text{GPCA}}
= \widehat{\bL} + \widehat{\bGamma}^S.
\label{gpcacov}
\end{align}
Algorithm~\ref{alg:GPCA} summarizes the procedure. In practice, the group numbers are selected by BIC, the factor numbers by the criterion of \citet{ait2017using}, and the threshold $\lambda_n$ by a sparsity-based grid search; see Appendix~\ref{app: tuning}.

\begin{algorithm}[ht!]
\caption{High-Frequency Group Principal Component Analysis (GPCA)}
\label{alg:GPCA}
\KwIn{
Synchronized observed log-price matrix $\bY^{\star} \in \mathbb R^{p_1\times(n+1)}$,
characteristics tensor time series $\cX$, group numbers $m_1,\ldots,m_d$,
factor numbers $r_G,r_H$,
pre-averaging parameters $\theta$, $\delta$, $k_n$, $K(\cdot)$, and $\psi_2$,
and threshold $\lambda_n \geq 0$.
}
\KwOut{
Estimated membership $\widehat{M}_1$, loadings $\widehat{\beta}^G$ and $\widehat{\beta}^H$,
factors $\widehat{\bar{\bG}}$ and $\widehat{\bar{\bH}}$,
and integrated covariance estimator $\widehat{\Sigma}_{\text{GPCA}}$.
}
Apply TTSC initialization (Algorithm~\ref{alg:TTSC}) followed by TTLloyd (Algorithm~\ref{alg:TTLloyd}) to $\cX$ to obtain $\widehat{M}_1$, and set $\widehat{P}_1 = (\widehat{M}_1^\top \widehat{M}_1)^{-1} \widehat{M}_1^\top$.\;
Apply pre-averaging~\eqref{equ: pre-avg} to $\bY^{\star}$ to obtain $\bar{\bY}^{\star} \in \mathbb R^{p_1\times N}$ and set $w_n = \frac{n}{n - k_n + 2} \frac{1}{\psi_2 k_n T}$.\;
Apply PCA to the group-averaged panel $\widehat{P}_1 \bar{\bY}^{\star}$. Let the columns of $w_n^{1/2} \widehat{\bar{\bG}}^\top$ be its $r_G$ leading right singular vectors and set
$\widehat{\beta}^G = w_n \widehat{P}_1 \bar{\bY}^{\star} \widehat{\bar{\bG}}^\top$.\;
Apply PCA to the residual panel $\bar{\bY}^{\star} - \widehat{M}_1 \widehat{\beta}^G \widehat{\bar{\bG}}$
with $r_H$ factors and the normalization $w_n \widehat{\bar{\bH}} \widehat{\bar{\bH}}^\top = I_{r_H}$ to obtain $\widehat{\bar{\bH}}$ and $\widehat{\beta}^H$.\;
Compute the fitted common component $\widehat{\bar{\bY}} = \widehat{M}_1 \widehat{\beta}^G \widehat{\bar{\bG}} + \widehat{\beta}^H \widehat{\bar{\bH}}$, form $\widehat{\bL}$ and $\widehat{\bGamma}$ by \eqref{eq:L-Gamma-hat}, and threshold $\widehat{\bGamma}$ by \eqref{eq:threshold} to obtain $\widehat{\bGamma}^S$.\;
Return $\widehat{M}_1$, $\widehat{\beta}^G$, $\widehat{\bar{\bG}}$, $\widehat{\beta}^H$, $\widehat{\bar{\bH}}$, and $\widehat{\Sigma}_{\text{GPCA}} = \widehat{\bL} + \widehat{\bGamma}^S$.\;
\end{algorithm}

The estimator in equation~\eqref{gpcacov} requires the orthogonality condition $M_1^\top \beta^H=0$.
Section~\ref{sec:orthogonality-extensions} develops an extension of the GPCA integrated covariance estimator that relaxes this condition by allowing for nonorthogonal loading spaces and within-group loading heterogeneity.

\section{Theoretical Analysis}
\label{sec:theoretical}

This section establishes exact recovery of the group memberships and convergence rates for GPCA, and identifies when the learned group structure yields sharper group-covariance error bounds than return-only PCA. Throughout the theoretical analysis, the numbers of groups and factors are treated as known; Appendix~\ref{app: tuning} describes how they are selected in practice.

\subsection{Assumptions}

For the high-frequency factor model, we impose the following assumptions on the factor and idiosyncratic processes, microstructure noise, and asynchronous sampling.

\begin{assumption}[Local boundedness]
\label{asmp:bounded}
The loadings are uniformly bounded: $\|\beta^H\|_{\MAX} \leq C$ and $\|\beta^G\|_{\MAX} \leq C$ for some $C>0$. Moreover, there exists a process $V_t$, locally bounded uniformly in $p_1$, such that, for all $1 \leq i,j \leq r_G$, $1 \leq k,l \leq r_H$, and $1 \leq a,b \leq p_1$, $|g_{i,t}|$, $|h_{k,t}|$, $|\eta^G_{ij,t}|$, $|\eta^H_{kl,t}|$, $|\gamma_{ab,t}|$, $|e^G_{t,ij}|$, $|e^H_{t,kl}|$, and $|(\gamma_t \gamma_t^\top)_{ab}|$ are bounded by $V_t$ uniformly over $0 \leq t \leq T$.
\end{assumption}

\begin{assumption}[Orthogonality] \label{asmp:Orthogonal}
For any $1 \leq j \leq p_1$, $1 \leq k \leq r_G$, and $1 \leq l \leq r_H$, we have $[Z_{j,t},G_{k,t}] = 0$, $[Z_{j,t},H_{l,t}] = 0$, and $[G_{k,t},H_{l,t}] = 0$ for all $0 \leq t \leq T$, where $[ \cdot , \cdot ]$ denotes quadratic covariation. In addition, $M_1^\top \beta^H = 0$.

\end{assumption}

\begin{assumption}[Sampling times]
\label{asmp:sampling}
The observation times $\{t_{a,j}\}$ are independent of the latent processes $(G, H, Z)$ and the underlying noise processes in Assumption~\ref{asmp:micro-noise}. The synchronized refresh times $t_0,\ldots,t_n$ satisfy
$$
\max\Big\{\max_{1 \leq i \leq n} (t_i - t_{i-1}),\; T - t_n\Big\}
\leq \frac{C_\Delta T}{n},
$$
where $C_\Delta<\infty$ is a constant and $n$ is the number of refresh times. Assume $p_1 =O(n)$.
\end{assumption}

\begin{assumption}[Balanced groups] \label{asmp:clusters}
For each $j = 1,\ldots,d$, every row of $M_j \in \{0,1\}^{p_j\times m_j}$ contains one entry equal to one. There are constants $0<c_1 < c_2<\infty$ such that
$$
c_1 \frac{p_j}{m_j} \leq (M_j^\top M_j)_{aa} \leq c_2 \frac{p_j}{m_j},
\qquad a = 1,\ldots,m_j,\quad j = 1,\ldots,d.
$$
\end{assumption}

\begin{assumption}[Factor strength]
\label{asmp:factor strength}
Suppose $\lambda_{\min}(E^G)$ and $\lambda_{\min}(E^H)$ are bounded away from zero. Let $\bD = \text{diag}(p_1^{1-\vartheta_{1,1}},\ldots,p_1^{1-\vartheta_{1,r_G}})$ with $0 \leq \vartheta_0 = \vartheta_{1,1} \leq \cdots \leq \vartheta_{1,r_G} = \vartheta_1 < 1$. The eigenvalues of
$\frac{p_1}{m_1} \bD^{-1/2} (\beta^G)^\top \beta^G \bD^{-1/2}$ and $p_1^{-1} (\beta^H)^\top \beta^H$
are bounded away from zero and infinity as $p_1 \to \infty$.
\end{assumption}

\begin{assumption}[Sparsity]
\label{asmp:sparsity}
For some $q \in [0,1)$, assume that
\begin{align}
\max_{1 \leq i \leq p_1} \sum_{j=1}^{p_1} |\bGamma_{ij}|^q \leq \Psi_\sigma \varsigma_p,
\quad
\sup_{0 \leq t \leq T} \| \gamma_t \gamma_t^\top \| \leq \Psi_\sigma \varsigma_p,
\end{align}
where $\varsigma_p \geq 1$ is a deterministic sparsity level satisfying $\varsigma_p = o(p_1^{1-\vartheta_1})$ as $p_1 \to \infty$, and $\Psi_\sigma$ is a positive random variable satisfying $\E(\Psi_\sigma^2) \leq C$ for some constant $C > 0$. Moreover, $\lambda_{\min}(\bGamma)$ is bounded away from zero.

\end{assumption}

\begin{assumption}[Microstructure noise]
\label{asmp:micro-noise}
The microstructure noise has the decomposition
\begin{align*}
\varepsilon_{a,t_{a,j}}
= u_{a,t_{a,j}} + v_{a,t_{a,j}}.
\end{align*}
For each $1 \leq a \leq p_1, 0 \leq j \leq N_a(T)$, write $\Delta_{a,j} = t_{a,j} - t_{a,j-1}$, let $\{\cF_t\}$ denote the joint filtration generated by the latent processes and the Brownian motions $\{\widetilde{B}_a\}_{a=1}^{p_1}$ in part (2), and suppose:

(1) $u_{a,t_{a,j}} = \sum_{\ell=0}^{\infty} \rho_{a,\ell}(t_{a,j-\ell}) \xi_{a,t_{a,j-\ell}}$, where the processes $\rho_{a,\ell}(t)$ are adapted to $\{\cF_t\}$ with $\sup_{1 \leq a \leq p_1} \sum_{\ell=0}^{\infty} \sup_{t \leq T} |\rho_{a,\ell}(t)| \leq C$ a.s.\ for some constant $C<\infty$. The innovations $\xi_{a,t_{a,j}}$ are independent, have mean zero, are independent of $\{\cF_t\}$, and are sub-Gaussian with sub-Gaussian norms bounded by $\sigma_\xi$.\footnote{We can also allow for weak cross-sectional correlation in the innovations, for example when contemporaneous innovations are jointly Gaussian with mean zero, bounded variances, and covariance spectral norm $O(\varsigma_p)$; the convergence rates remain unchanged.}

(2) $v_{a,t_{a,j}} = \sum_{\ell=0}^{\infty} b_{a,\ell}(t_{a,j-\ell-1}) \Delta_{a,j-\ell}^{-1/4} ( \widetilde{B}_{a,t_{a,j-\ell}} - \widetilde{B}_{a,t_{a,j-\ell-1}} )$, 
where the $\widetilde{B}_a$ are standard $\{\cF_t\}$-Brownian motions that are mutually independent across $a$ and independent of $\{\xi_{a,t_{a,j}}\}$. They may be correlated with the Brownian motions $W^G$, $W^H$, and $B$ driving the latent factor and return processes. The processes $b_{a,\ell}(t)$ are adapted to $\{\cF_t\}$, with $\sup_{1 \leq a \leq p_1} \sum_{\ell=0}^{\infty} \sup_{t \leq T} |b_{a,\ell}(t)| \leq C$ a.s.
\end{assumption}

Assumption~\ref{asmp:bounded} imposes local boundedness conditions standard in the high-frequency literature \citep[e.g.,][]{fan2018robust,DaiLuXiu2019}.
Assumption~\ref{asmp:Orthogonal} separates the group and global components. Its first part gives $c_{t} = M_1 \beta^{G} e^{G}_{t} (\beta^{G})^{\top} M_1^{\top} + \beta^{H} e^{H}_{t} (\beta^{H})^\top + \gamma_{t} \gamma_{t}^{\top}$ for $0 \leq t \leq T$, and hence the decomposition~\eqref{eq:Sigma-decomp}. The condition $M_1^\top \beta^H = 0$ means that the global loadings average to zero within each group, so that group averaging removes the global component. It is similar to the loading-orthogonality condition commonly imposed for identification in factor models, and also appears in constrained and partially constrained factor models \citep{tsai2010constrained,chen2020constrained}. 
We relax this restriction in Section~\ref{sec:orthogonality-extensions}, where GPCA-TSR allows the loadings to have nonzero group averages and to vary within groups.
The sampling-interval condition in Assumption~\ref{asmp:sampling} follows \citet{fan2012vast} and \citet{zheng2011estimation}.

Assumption~\ref{asmp:clusters} imposes a ``balanced-group'' condition, ensuring that no group becomes too small for consistent recovery of its centroid (\citealp{han2022exact}; \citealp{cui2026estimation}). Following \citet{bai2023approximate}, Assumption~\ref{asmp:factor strength} allows the group factors to differ in strength and the exponents $\vartheta_{1,j}$ to coincide. Under Assumptions~\ref{asmp:clusters} and~\ref{asmp:factor strength}, the asset-level loadings $M_1 \beta^G_{\cdot j}$ of the $j$th group factor have squared norm of order $p_1^{1-\vartheta_{1,j}}$. Thus $\vartheta_{1,j} = 0$ is the pervasive case, and $\vartheta_0$ and $\vartheta_1$ are the exponents of the strongest and weakest group factors. The global factors are pervasive.

Assumptions~\ref{asmp:bounded} and~\ref{asmp:sparsity} imply
$\|\bGamma\| = O_p(\varsigma_p)$. Sparsity restrictions on $\bGamma$ are common in high-frequency factor models \citep[e.g.,][]{tao2013optimal,fan2018robust}. The condition $\varsigma_p = o(p_1^{1-\vartheta_1})$ ensures that the idiosyncratic covariance
is negligible relative to the weakest group factor, whose eigenvalue in the group component of~\eqref{eq:Sigma-decomp} is of order $p_1^{1-\vartheta_1}$.
Assumption~\ref{asmp:micro-noise} uses the decomposition of microstructure noise into exogenous and endogenous components in \citet{DaiLuXiu2019} and \citet{KIM2016}. The exogenous component, $u$, allows for serial dependence, as documented by \citet{jacod2017statistical}, and the endogenous component, $v$, can be correlated with latent returns.

Next, we state the assumptions on the characteristics tensor time series for group membership recovery.

\begin{assumption}[Sub-Gaussian noise]
\label{asmp:subgaussian}
Let $\cE$ denote the tensor obtained by stacking $\cE_1,\ldots,\cE_{T_x}$ along the time mode. Assume $\cE$ is independent of the entire core tensor time series $(\cC_s)_s$.
The entries of $\cE$ are mutually independent across all spatial and time indices, have mean zero, and are sub-Gaussian with sub-Gaussian norms bounded by $\sigma_x$:
\begin{equation}
\E \exp (u \cE_{j_1,\ldots,j_d,s} ) \leq e^{u^2 \sigma_x^2/2}, \quad \forall u \in \mathbb{R}.
\end{equation}
\end{assumption}

\begin{assumption}[Group separation]
\label{asmp:separation}
For each $j = 1,\ldots,d$, define
\begin{align}
(\Delta_j^{(\mathcal{X})})^2
= \min_{a\ne b} \mathbb{E}
\| \text{mat}_j(\cC_s)_{a:}
- \text{mat}_j(\cC_s)_{b:} \|_2^2.
\label{eq:characteristic-separation}
\end{align}
Suppose that, uniformly over $j = 1,\ldots,d$,
\begin{align}
\begin{aligned}
(\Delta_j^{(\mathcal{X})})^2 \frac{p_{-j}}{m_{-j}}
& \gg
\sigma_x^2
\bigg( \frac{\bar{m} m_*}{p_j} + \frac{\bar{p} \bar{m}^2 m_j}{p_j T_x} \bigg), \qquad
(\Delta_j^{(\mathcal{X})})^2 \frac{p_{-j}}{m_{-j}}
 \ge
C \sigma_x^2 \frac{\log \bar{p}}{T_x},
\end{aligned}
\label{eq:characteristic-snr}
\end{align}
where $C>0$ is a sufficiently large constant.
\end{assumption}

\begin{assumption}[Core tensor process]\label{asmp:factor}
Assume the core tensor time series $\cC_{s}$ is stationary and strong $\alpha$-mixing in $s$, with $\E \cC_{s} = 0$. For any $v \in \R^{m_*}$ with $\|v \|_2 = 1$, 
\begin{align}
& \P \big( \big| v^\top \vec(\cC_{s}) \big|
\ge x \big) \le c_1 \exp \big( -c_2 x^{\gamma_4} \big), \qquad
 c_3
\le \E (v^\top \vec(\cC_{s}))^2 \le c_4, \label{cond4}
\end{align}
where $c_1,c_2,c_3,c_4>0$ are constants and $0<\gamma_4 \le 2$. In addition, the mixing coefficient satisfies
\begin{align}
\varpi'(k)
\le \exp \big( - c_0 k^{\gamma_3} \big) \label{cond3}
\end{align}
for some constant $c_0>0$ and $\gamma_3>0$, where
\begin{align*}
\varpi'(k)
= \sup_t \Big\{\Big|\P(A \cap B) - \P(A) \P(B) \Big|:
A \in \sigma(\cC_{s}, s
\le t), B \in \sigma(\cC_{s}, s \ge t + k) \Big\}.
\end{align*}
\end{assumption}

Assumptions~\ref{asmp:subgaussian}--\ref{asmp:factor} impose regularity and separation conditions on the characteristics tensor time series $\cX_s$.
Assumption~\ref{asmp:subgaussian} requires independent sub-Gaussian errors across tensor entries and time. We impose it for technical convenience and to ensure fast statistical error rates; it could, in principle, be relaxed to accommodate sub-Gaussian noise with mode-wise additive covariance or Gaussian noise with general cross-sectional dependence.
Assumption~\ref{asmp:separation} characterizes the minimum squared distance between distinct mode-$j$ group centroids in the core tensor $\cC_s$. The first part of condition~\eqref{eq:characteristic-snr} ensures a sufficient signal-to-noise ratio for the spectral initialization, and the second part ensures exact recovery in the refinement step. The two parts are not nested in general; the second is implied by the first when $\bar{p} \bar{m}^2 m_j / p_j$ is at least of order $\log \bar{p}$.
Assumption~\ref{asmp:factor} imposes standard stationarity, strong $\alpha$-mixing, and exponential-tail conditions on $\cC_s$, accommodating a broad class of time series processes.

\subsection{Exact Recovery of Group Memberships and Convergence Rates}

The following proposition shows that, under certain conditions, TTSC followed by TTLloyd (Algorithms~\ref{alg:TTSC} and~\ref{alg:TTLloyd}) recovers the group memberships exactly.

\begin{proposition}\label{prop:exact-recovery}
Suppose Assumptions~\ref{asmp:clusters} and~\ref{asmp:subgaussian}--\ref{asmp:factor} hold. Let $d$ be fixed and $\min_{1\le j\le d} p_j \to \infty$, with $m_* + \log T_x = o(T_x^{\gamma^{*}})$, where $1/\gamma^{*} = 1/\gamma_3 + 2/\gamma_4$. Let $\widehat{M}_1$ denote the membership matrix estimated by TTSC initialization followed by $K_{\max}$ TTLloyd iterations. When $K_{\max} \ge C \log \bar{p}$, where $C>0$ is a constant, there exists a permutation matrix $\Phi_1 \in \{0,1\}^{m_1 \times m_1}$ such that
\begin{align}
\P( \widehat{M}_1
= M_1 \Phi_1 ) \longrightarrow 1.
\end{align}
\end{proposition}

Group labels are identifiable only up to a permutation.\footnote{We align the estimated group labels with the true labels when evaluating group-level estimation errors.} GPCA uses $\widehat{M}_1$ only through the group-averaging matrix $\widehat{P}_1$ and the product $\widehat{M}_1 \widehat{\beta}^G$. Relabeling the groups permutes the rows of $\widehat{P}_1$ and $\widehat{\beta}^G$ in the same way, and leaves the fitted group component $\widehat{M}_1 \widehat{\beta}^G \widehat{\bar{\bG}}$, and hence $\widehat{\Sigma}_{\text{GPCA}}$, unchanged. Therefore, on the event $\{\widehat{M}_1 = M_1 \Phi_1\}$, which has probability tending to one, GPCA with the estimated groups coincides with the oracle GPCA that uses the true $M_1$. This argument requires no independence between the characteristics and the return processes. 

\begin{remark}\label{rem:single-tensor}
We consider a joint asymptotic framework in which $n$, $T_x$, and the cross-sectional dimensions diverge while $T$, $r_G$, and $r_H$ are fixed.
In particular, $n$ can increase through finer sampling even when $T$ is fixed, and $T_x$ may be relatively small but can be increased by using longer historical samples or characteristics observed at higher frequencies. Although Proposition~\ref{prop:exact-recovery} assumes an increasing $T_x$, our simulations suggest that a relatively short characteristic panel works well. Section~\ref{sec:simulation} shows that GPCA achieves near-oracle performance with $T_x=21$. The additional simulations in Appendix~\ref{app:simulation-clustering} show that exact group recovery is attainable even with $T_x=5$ when the signal is not too weak, while increasing $T_x$ facilitates recovery under weaker signals.

\end{remark}

Proposition~\ref{prop:exact-recovery} recovers $M_1$ from the tensor time series $\cX_s$ rather than from intraday returns. Learning the groups from high-frequency returns alone is difficult for two reasons. First, in the returns the groups differ only through the rows $\beta^G_{k\cdot}$ of $\beta^G$. Under Assumption~\ref{asmp:factor strength}, $m_1^{-1} \|\beta^G\|_F^2 \asymp p_1^{-\vartheta_0}$, so the squared distances between these rows are at most of order $p_1^{-\vartheta_0}$ on average, and they vanish when all group factors are weak. At the same time, the idiosyncratic variance does not vanish, and pre-averaging lowers the effective sample size to $n_\delta$. Second, the strong global factors have asset-specific loadings $\beta^H$ that vary within groups, and they should be removed before any return-based grouping.
By contrast, grouping from $\cX_s$ pools across characteristics and time and is unaffected by $\vartheta_0$, $\beta^H$, or microstructure noise.

We next study how accurately GPCA estimates the group and global factors and their loadings when we learn the groups from the characteristics tensor time series. We use the resulting error bounds to analyze the estimates of the group and global covariance components and to derive convergence rates for the covariance and precision matrix estimators.
Define
$$
\bL^{\widetilde{G}} = \beta^G E^G (\beta^G)^\top,\quad
\bL^G = M_1 \bL^{\widetilde{G}} M_1^\top,\quad
\bL^H = \beta^H E^H (\beta^H)^\top.
$$
Here, $\bL^{\widetilde{G}}$ represents the group-factor covariance component in the reduced group space, $\bL^G$ is its counterpart in the original asset space, and $\bL^H$ represents the global-factor covariance component. By \eqref{eq:Sigma-decomp}, $\Sigma = \bL + \bGamma$ with $\bL = \bL^G + \bL^H$.

For the estimates in Algorithm~\ref{alg:GPCA}, define
\begin{align*}
\widehat{\bL}^{\widetilde{G}}
= & w_n \widehat{\beta}^G \widehat{\bar{\bG}} (\widehat{\bar{\bG}})^\top (\widehat{\beta}^G)^\top, \qquad
\widehat{\bL}^H
=  w_n \widehat{\beta}^H \widehat{\bar{\bH}} (\widehat{\bar{\bH}})^\top (\widehat{\beta}^H)^\top.
\end{align*}
Recall that $w_n$ is the normalizing constant of pre-averaging defined in Section~\ref{sec:algorithms}.
The asset-level group component is $\widehat{\bL}^G = \widehat{M}_1 \widehat{\bL}^{\widetilde{G}} \widehat{M}_1^\top$. We use the subscript GPCA for these estimators when comparing methods.

\begin{theorem}[Error bounds for the estimated factors and loadings]\label{thm:factor loading}
Suppose the conditions of Proposition~\ref{prop:exact-recovery} and Assumptions~\ref{asmp:bounded}--\ref{asmp:micro-noise} hold, together with the rate conditions $n_\delta^{-1/2} \sqrt{\log p_1} = o(1)$ and $p_1^{\vartheta_1} n_\delta^{-1/2} \sqrt{\log p_1} (\frac{m_1 \varsigma_p}{p_1} \wedge 1) = o(1)$. 
Let $\widehat{\beta}^G$, $\widehat{\bar{\bG}}$, $\widehat{\beta}^H$, and $\widehat{\bar{\bH}}$ be the estimators in Algorithm~\ref{alg:GPCA}. Then there exist invertible matrices $\bR^G \in \mathbb{R}^{r_G \times r_G}$ and $\bR^H \in \mathbb{R}^{r_H \times r_H}$, with $\|\bR^G\|$, $\|(\bR^G)^{-1}\|$, $\|\bR^H\|$, and $\|(\bR^H)^{-1}\|$ all of order $O_p(1)$, such that
\begin{align}
\| \widehat{\beta}^G - \beta^G \bR^G \|_{\text{MAX} }
= & O_p\Bigg( n_\delta^{-1/2} \sqrt{\log p_1} \bigg(\sqrt{\frac{m_1 \varsigma_p}{p_1}} \wedge 1\bigg)
+ p_1^{\vartheta_1 - 1} \varsigma_p\Bigg), \label{eq:thm betaG}\\
w_n^{1/2} \| \widehat{\bar{\bG}} - (\bR^G)^{-1} \bar{\bG} \|
= & O_p\Bigg( p_1^{\vartheta_1} n_\delta^{-1/2} \sqrt{\log p_1} \bigg(\frac{m_1 \varsigma_p}{p_1} \wedge 1\bigg) 
+ p_1^{(\vartheta_1 - 1)/2} \varsigma_p^{1/2}\Bigg), \label{eq:thm G}\\
\| \widehat{\beta}^H - \beta^H \bR^H \|_{\MAX}
= & O_p\big(n_\delta^{-1/2} \sqrt{\log p_1} + p_1^{\vartheta_1 - 1} \varsigma_p\big),\\
w_n^{1/2} \| \widehat{\bar{\bH}} - (\bR^H)^{-1} \bar{\bH} \|
= & O_p\big(n_\delta^{-1/2} \sqrt{\log p_1} + p_1^{-1/2} \varsigma_p^{1/2} + p_1^{\vartheta_1 - 1} \varsigma_p\big).
\end{align}
\end{theorem}

Theorem~\ref{thm:factor loading} bounds the errors of the estimated factors and loadings up to invertible transformations. Each bound has two parts. The first part is the high-frequency sampling error $n_\delta^{-1/2} \sqrt{\log p_1}$ of pre-averaging. For the group loadings in \eqref{eq:thm betaG}, it is multiplied by $\sqrt{m_1 \varsigma_p / p_1} \wedge 1$, because the idiosyncratic and noise variance of an average over a group of about $p_1/m_1$ assets is at most of order $(m_1 \varsigma_p / p_1) \wedge 1$. The second part is driven by $p_1^{\vartheta_1 - 1} \varsigma_p$, the ratio of the idiosyncratic covariance level $\varsigma_p$ to the strength $p_1^{1-\vartheta_1}$ of the weakest group factor. This ratio does not depend on $n$. It is the cost of identifying latent factors from a finite cross-section, and we call it the cross-sectional error.
Group averaging scales the idiosyncratic covariance and the group-factor strength by the same factor $m_1/p_1$, and so leaves this error unchanged. A similar term enters the bounds for the global factors and loadings, because the PCA in Step~3 is applied to residuals that carry the estimation error of the fitted group component. Finally, the second rate condition requires the weakest group factor to dominate the sampling error of the group averages. Remark~\ref{rem:direct-pca} compares it with the corresponding condition for direct PCA.

Building on the factor and loading error bounds in Theorem~\ref{thm:factor loading}, we next establish entrywise MAX-norm convergence rates for the estimated low-rank covariance components. 

\begin{theorem}[Entrywise error bounds for the low-rank components]
\label{thm:L MAX erorr}
Suppose the conditions of Theorem~\ref{thm:factor loading} hold. Then
\begin{align}
\| \widehat{\bL}^{\widetilde{G}} - \bL^{\widetilde{G}} \|_{\MAX}
= & O_p\Bigg(n_\delta^{-1/2}
+ n_\delta^{-1/2} \sqrt{\log p_1} \bigg(\sqrt{\frac{m_1 \varsigma_p}{p_1}} \wedge 1\bigg)
+ p_1^{\vartheta_1 - 1} \varsigma_p\Bigg).
\label{eq: LG MAX norm}
\end{align}
For the global component and the full low-rank component $\bL = \bL^G + \bL^H$,
\begin{align}
\| \widehat{\bL}^{H} - \bL^{H} \|_{\MAX}
= & O_p(n_\delta^{-1/2} \sqrt{\log p_1} + p_1^{\vartheta_1 - 1} \varsigma_p ), \label{eq: LH MAX norm} \\
\| \widehat{\bL} - \bL \|_{\MAX}
= & O_p(n_\delta^{-1/2} \sqrt{\log p_1} + p_1^{\vartheta_1 - 1} \varsigma_p).
\label{eq: L MAX norm}
\end{align}
\end{theorem} 

In \eqref{eq: LG MAX norm}, $n_\delta^{-1/2}$ is the sampling error in estimating the $r_G \times r_G$ integrated factor covariance matrix $E^G$, and the other two terms are inherited from the loadings in \eqref{eq:thm betaG}.
On the exact-recovery event of Proposition~\ref{prop:exact-recovery}, the entries of the asset-level group component $\widehat{\bL}^G = \widehat{M}_1 \widehat{\bL}^{\widetilde{G}} \widehat{M}_1^{\top}$ repeat those of $\widehat{\bL}^{\widetilde{G}}$. Hence $\|\widehat{\bL}^{G} - \bL^G \|_{\MAX} = \| \widehat{\bL}^{\widetilde{G}} - \bL^{\widetilde{G}} \|_{\MAX}$,
and the bound~\eqref{eq: LG MAX norm} also holds for $\widehat{\bL}^G$. The bounds for $\widehat{\bL}^H$ and $\widehat{\bL}$ in \eqref{eq: LH MAX norm} carry no reduction factor, since the global loadings are asset-specific and are not averaged within groups.

\begin{remark}[Comparison with direct PCA for the group component]\label{rem:direct-pca}
To isolate the benefit of group information learned from the tensor time series, consider an infeasible benchmark that favors PCA, in which $\beta^H \bar{\bH}$ is known and removed exactly, leaving $\bar{\bY}^{\star} - \beta^H \bar{\bH} = M_1 \beta^G \bar{\bG} + \bar{\bZ}^{\star}$. Let $\widehat{\bL}^G_{\text{PCA}}$ denote the low-rank estimator obtained by applying PCA directly to $\bar{\bY}^{\star} - \beta^H \bar{\bH}$ with the true $r_G$. Under $p_1^{\vartheta_1} n_\delta^{-1/2} \sqrt{\log p_1} = o(1)$, PCA attains
\begin{align*}
\| \widehat{\bL}^{G}_{\text{PCA}} - \bL^{G} \|_{\MAX}
= O_p\big(n_\delta^{-1/2} \sqrt{\log p_1} + p_1^{\vartheta_1 - 1} \varsigma_p\big).
\end{align*}

Group information improves the estimation of weak factors in two respects. First, the consistency condition is weaker. GPCA requires $p_1^{\vartheta_1} n_\delta^{-1/2} \sqrt{\log p_1} \big(\frac{m_1 \varsigma_p}{p_1} \wedge 1\big) = o(1)$ instead of $p_1^{\vartheta_1} n_\delta^{-1/2} \sqrt{\log p_1} = o(1)$. It therefore allows for weaker group factors when $\frac{m_1 \varsigma_p}{p_1} = o(1)$, that is, when the average group size grows faster than the idiosyncratic sparsity level. Second, when both conditions hold, the two bounds share the cross-sectional error $p_1^{\vartheta_1 - 1} \varsigma_p$, while the sampling part is reduced from $n_\delta^{-1/2} \sqrt{\log p_1}$ for PCA to $n_\delta^{-1/2} + n_\delta^{-1/2} \sqrt{\log p_1} \big(\sqrt{\frac{m_1 \varsigma_p}{p_1}} \wedge 1\big)$ in \eqref{eq: LG MAX norm}. The reduction factor applies to the loading error in \eqref{eq:thm betaG}; the term $n_\delta^{-1/2}$ comes from $E^G$ and is common to both methods.
The simulations in Appendix~\ref{app:simulation-vartheta} compare the two estimators across different factor strengths.
\end{remark}

Combining Theorem~\ref{thm:L MAX erorr} with the error bounds for the thresholded idiosyncratic estimator $\widehat{\bGamma}^S$ in Appendix~\ref{app:proof}, we establish the convergence rates for $\widehat{\Sigma}_{\text{GPCA}}$ and its inverse.
Define
$
\phi_n = n_\delta^{-1/2} \sqrt{\log p_1} + p_1^{\vartheta_1 - 1} \varsigma_p
$
and
$
\phi_{G,n} = p_1^{\vartheta_1} n_\delta^{-1/2} \sqrt{\log p_1} (\frac{m_1 \varsigma_p}{p_1} \wedge 1)
$.
Here $\phi_n$ combines the high-frequency sampling and
cross-sectional errors, while $\phi_{G,n} = o(1)$ corresponds
to the second rate condition in Theorem~\ref{thm:factor loading}. When $\vartheta_1 = 0$, $\phi_n$ reduces to the estimation error rate under strong factors, $n_\delta^{-1/2} \sqrt{\log p_1} + p_1^{-1} \varsigma_p$. In \eqref{eq:threshold}, we restrict each row of $\widehat{\bGamma}^S$ to have at most $C \varsigma_p \phi_n^{-q}$ nonzero entries for some constant $C \geq 1$. When $q = 0$, we further assume that each row of $\bGamma$ has at most $C \varsigma_p$ nonzero entries with probability tending to one.

\begin{theorem}[Error bounds for the covariance estimator]\label{thm:COV hat}
Suppose the conditions of Theorem~\ref{thm:factor loading} hold.
Then
\begin{align}
\| \widehat{\Sigma}_{\text{GPCA}} - \Sigma \|_{\text{MAX}} 
 & = O_p(\phi_n), \label{Sigma MAX norm} \\
\|\widehat{\Sigma}_{\text{GPCA}} - \Sigma \|_{\Sigma} 
 & = O_p \Big(
p_1^{1/2} \phi_n^2 + \varsigma_p^{1/2} \phi_n^{1-q/2}
\Big). \label{Sigma Sigma norm} 
\end{align}
If, in addition, $\varsigma_p \phi_n^{1-q} = o(1)$, then $\lambda_{\min} (\widehat{\Sigma}_{\text{GPCA}})$ is bounded away from zero with probability approaching one and
\begin{align}
\| \widehat{\Sigma}_{\text{GPCA}}^{-1} - \Sigma^{-1} \| 
 & = O_p\Big(\varsigma_p \phi_n^{1-q} + \varsigma_p^{1/2} \phi_n^{1/2} \phi_{G,n}^{1/2}\Big). \label{Sigma inverse norm}
\end{align}
\end{theorem}

Under a gross-exposure constraint $\|w\|_1\leq\gamma$, the portfolio variance estimation error is bounded by $\gamma^2\|\widehat{\Sigma}_{\text{GPCA}}-\Sigma\|_{\MAX}$, as shown by \citet{fan2012vast}. The $\Sigma$ norm measures covariance estimation error relative to the population covariance matrix \citep{fan2008high,fan2018robust}. Consistent estimation of the precision matrix
is also important for portfolio optimization, since optimal weights depend on $\Sigma^{-1}$.

In Theorem~\ref{thm:COV hat}, the entrywise MAX-norm error in equation~\eqref{Sigma MAX norm} combines the low-rank estimation error from Theorem~\ref{thm:L MAX erorr} with the error from adaptive thresholding of $\widehat{\bGamma}$. Because the global and idiosyncratic components are not averaged within groups, the overall rate is governed by $\phi_n$ rather than the group-reduced rate in equation~\eqref{eq: LG MAX norm}. For the full matrix, the gain from grouping is that the rate $\phi_n$ holds under the weaker condition $\phi_{G,n} = o(1)$. In the relative covariance bound \eqref{Sigma Sigma norm}, $p_1^{1/2} \phi_n^2$ arises from estimating the factor loadings and $\varsigma_p^{1/2} \phi_n^{1-q/2}$ arises from the sparse idiosyncratic covariance. 
When $\vartheta_1 = 0$, $\phi_{G,n} \leq \phi_n = n_\delta^{-1/2} \sqrt{\log p_1} + p_1^{-1} \varsigma_p$, and the bound in 
\eqref{Sigma inverse norm} reduces to 
$O_p(\varsigma_p \phi_n^{1-q})$. For weak factors, the additional term in \eqref{Sigma inverse norm} involves $\phi_{G,n}$, which is reduced by the group averaging.

\section{Nonorthogonal Loadings and Within-Group Heterogeneity}\label{sec:orthogonality-extensions}

Model~\eqref{eq:partial_y} requires the loadings on the group factors to be constant within groups and the global loadings to satisfy $M_1^\top \beta^H = 0$. This section relaxes both restrictions by adding a block of factors whose loadings are unrestricted with respect to $M_1$:
\begin{align*}
Y_t
& = M_1\beta^G G_t + \beta^H H_t
+ \beta^{\text{mix}} f_t^{\text{mix}}
+ Z_t, \\
\text{d}f_t^{\text{mix}}
& = \mu_t^{\text{mix}} \, \text{d}t + \eta_t^{\text{mix}} \, \text{d}W_t^{\text{mix}},
\end{align*}
where $G_t$, $H_t$, and $Z_t$ are as in \eqref{eq:partial_GH}, $\beta^{\text{mix}} \in \mathbb{R}^{p_1 \times r_{\text{mix}}}$ is the loading matrix for a fixed number $r_{\text{mix}}$ of mixed factors, and $f_t^{\text{mix}} \in \mathbb{R}^{ r_{\text{mix}}}$ is a continuous It\^{o} semimartingale driven by a standard Brownian motion $W^{\text{mix}}$. The drift $\mu_t^{\text{mix}}$ is progressively measurable, while $\eta_t^{\text{mix}}$ is c\`adl\`ag. We extend the boundedness conditions in Assumption~\ref{asmp:bounded} to the mixed factors and their loadings and include $f^{\text{mix}}$ among the latent processes in Assumptions~\ref{asmp:sampling} and~\ref{asmp:micro-noise}. We assume that $G$, $H$, $f^{\text{mix}}$, and $Z$ have zero quadratic covariation with one another. The observation scheme is that of Section~\ref{sec:hf-estimator}.

As in Assumption~\ref{asmp:Orthogonal}, $H_t$ collects factors with $M_1^\top \beta^H = 0$, while the mixed factors $f_t^{\text{mix}}$ have loadings that satisfy $M_1^\top \beta^{\text{mix}} \neq 0$ and vary within groups.
Consequently, the group averages also contain the mixed factors. To see why Algorithm~\ref{alg:GPCA} cannot be applied directly, recall $P_1 = (M_1^\top M_1)^{-1} M_1^\top$. Let $Q_1 = M_1 P_1$, $Q_{1,\perp} = I_{p_1} - Q_1$, and $\beta^{\text{mix},P_1} = P_1 \beta^{\text{mix}}$, and decompose
\begin{align*}
\beta^{\text{mix}} f_t^{\text{mix}}
= M_1 \beta^{\text{mix},P_1} f_t^{\text{mix}}
+ Q_{1,\perp} \beta^{\text{mix}} f_t^{\text{mix}}.
\end{align*}
Here $Q_1$ is the projection onto the column space of $M_1$, which we call the group space. The first term reflects the group averages of the loadings, and the second captures the asset-specific deviations from these averages.\footnote{Recovering $M_1$ from high-frequency returns alone becomes more difficult because assets in the same group no longer share identical factor loadings. By contrast, the characteristics tensor $\cX$ still identifies $M_1$ under Proposition~\ref{prop:exact-recovery}.} The mixed factors thus accommodate both departures from model~\eqref{eq:partial_y}: factors whose asset-specific loadings have nonzero group averages (nonorthogonal loadings), and group factors whose loadings vary within groups (within-group heterogeneity). 

With $M_1$ recovered from $\cX$, averaging returns within groups eliminates both $\beta^H \bar{\bH}$ and $Q_{1,\perp} \beta^{\text{mix}} \bar{f}^{\text{mix}}$ since $P_1 \beta^H = 0$ and $P_1 Q_{1,\perp} = 0$, and we have
\begin{align*}
P_1 \bar{\bY}^{\star}
= (\beta^G, \beta^{\text{mix},P_1}) \bar{\bG}^{\text{mix}} + P_1 \bar{\bZ}^{\star},
\end{align*}
where $\bar{f}^{\text{mix}}$ denotes the pre-averaged mixed factors and $\bar{\bG}^{\text{mix}} = (\bar{\bG}^\top, (\bar{f}^{\text{mix}})^\top)^\top$. Thus, the PCA on the group averages (Step~2) can still identify the factor space of $\bar{\bG}^{\text{mix}}$. However, GPCA imposes group-constrained loadings and therefore omits $Q_{1,\perp} \beta^{\text{mix}} f_t^{\text{mix}}$, leaving it in the residuals. If $Q_{1,\perp} \beta^{\text{mix}} f_t^{\text{mix}}$ is strong, the PCA on the residuals (Step~3) may extract it again so that the same factor $f_t^{\text{mix}}$ appears in both steps; if it is weak, Step~3 may fail to recover it, leaving a common component in the idiosyncratic residuals that violates the sparsity of $\bGamma$ in Assumption~\ref{asmp:sparsity}.

To recover $Q_{1,\perp} \beta^{\text{mix}} f_t^{\text{mix}}$, we retain the group-first ordering of GPCA and use TSR on the full return panel to reconstruct unrestricted asset-level loadings. As in Step~2, we apply PCA to $\widehat{P}_1 \bar{\bY}^{\star}$, now with $r_G + r_{\text{mix}}$ factors, and obtain $\widehat{\bar{\bG}}^{\text{mix}}$ with $w_n \widehat{\bar{\bG}}^{\text{mix}} (\widehat{\bar{\bG}}^{\text{mix}})^\top = I_{r_G + r_{\text{mix}}}$. We then regress the pre-averaged returns of each asset on these factors, as in the TSR estimator of \citet{DaiLuXiu2019} for observable factors. Under the above normalization, the least squares loadings and the corresponding low-rank covariance estimator are
\begin{align*}
\widehat{\bB}_{\text{mix},\text{TSR}}
= w_n \bar{\bY}^{\star} (\widehat{\bar{\bG}}^{\text{mix}})^\top,
\qquad
\widehat{\bL}^{\text{mix}}
= \widehat{\bB}_{\text{mix},\text{TSR}} \widehat{\bB}_{\text{mix},\text{TSR}}^\top.
\end{align*}
Finally, we apply PCA to the residual panel $\bar{\bY}^{\star} - \widehat{\bB}_{\text{mix},\text{TSR}} \widehat{\bar{\bG}}^{\text{mix}}$, as in Step~3, to obtain $(\widehat{\beta}^H, \widehat{\bar{\bH}})$ and $\widehat{\bL}^H = \widehat{\beta}^H (\widehat{\beta}^H)^\top$. The covariance estimator $\widehat{\Sigma}_{\text{GPCA-TSR}}$ is constructed from the fitted common component $\widehat{\bB}_{\text{mix},\text{TSR}} \widehat{\bar{\bG}}^{\text{mix}} + \widehat{\beta}^H \widehat{\bar{\bH}}$ as in \eqref{eq:L-Gamma-hat}--\eqref{gpcacov}. Since the residual panel is orthogonal to $\widehat{\bar{\bG}}^{\text{mix}}$, the low-rank part of $\widehat{\Sigma}_{\text{GPCA-TSR}}$ is $\widehat{\bL} = \widehat{\bL}^{\text{mix}} + \widehat{\bL}^H$.
Algorithm~\ref{alg:gpca-tsr} in Appendix~\ref{app:gpca-tsr} summarizes the full GPCA-TSR procedure. A related idea appears in \citet{giglio2026prediction}, who regress all predictors on a factor extracted from a selected subset of predictors.

To establish the error bounds for GPCA-TSR, we extend Assumption~\ref{asmp:factor strength} as follows.

\begingroup
\renewcommand{\theassumption}{\getrefnumber{asmp:factor strength}$'$}
\renewcommand{\theHassumption}{group-mix}
\begin{assumption}\label{asmp:group-mix}
Write $\beta^{G,\text{mix}} = (M_1 \beta^G,\beta^{\text{mix}})$ and $\beta^{G,\text{mix},P_1} = P_1 \beta^{G,\text{mix}} = (\beta^G,\beta^{\text{mix},P_1})$, and let $E^{\text{mix}}$ denote the integrated covariance matrix of $(G_t^\top,(f_t^{\text{mix}})^\top)^\top$. Suppose $\lambda_{\min}(E^{\text{mix}})$ and $\lambda_{\min}(E^H)$ are bounded away from zero. Define $\bD_{\text{mix}} = \text{diag}(p_1^{1-\vartheta_{1,1}},\ldots,p_1^{1-\vartheta_{1,r_G+r_{\text{mix}}}})$ with $\vartheta_{1,j} \in [0,1)$ for $1 \leq j \leq r_G + r_{\text{mix}}$, and set $\vartheta_1 = \max_{1 \leq j \leq r_G + r_{\text{mix}}} \vartheta_{1,j}$. 
The eigenvalues of
$\frac{p_1}{m_1} \bD_{\text{mix}}^{-1/2} (\beta^{G,\text{mix},P_1})^\top \beta^{G,\text{mix},P_1} \bD_{\text{mix}}^{-1/2}$ and $
p_1^{-1} (\beta^H)^\top \beta^H$ are bounded away from zero and infinity as $p_1 \to \infty$.
For $1 \leq j \leq r_G + r_{\text{mix}}$, suppose
$
\alpha_{P_1,j}
= \frac{\| Q_1 \beta^{G,\text{mix}}_{\cdot j} \|_2^2}{\| \beta^{G,\text{mix}}_{\cdot j} \|_2^2}
\in (0,1]
$
is a constant independent of $p_1$, $m_1$, and $n$.
\end{assumption}
\addtocounter{assumption}{-1}
\endgroup

Here $\alpha_{P_1,j}$ is the fraction of the squared loading norm retained in the group space; it equals one for a pure group factor and lies in $(0,1)$ for a mixed factor. Under Assumptions~\ref{asmp:clusters} and~\ref{asmp:group-mix}, within-group averaging preserves the order of factor strength:
\begin{align*}
\lambda_j\big((\beta^{G,\text{mix}})^\top \beta^{G,\text{mix}}\big)
\asymp \lambda_j\big((\beta^{G,\text{mix}})^\top Q_1 \beta^{G,\text{mix}}\big)
\asymp \lambda_j(\bD_{\text{mix}}),
\qquad 1 \leq j \leq r_G + r_{\text{mix}}.
\end{align*}
Write $\bL^{\text{mix}} = \beta^{G,\text{mix}} E^{\text{mix}} (\beta^{G,\text{mix}})^\top$, so that $\Sigma = \bL^{\text{mix}} + \bL^H + \bGamma$,  and use $\phi_n$, $\phi_{G,n}$, and the thresholding bound of Section~\ref{sec:theoretical} with $\vartheta_1$ as in Assumption~\ref{asmp:group-mix}.
    
\begin{theorem}[Error bounds for GPCA-TSR]
\label{thm:group-first-tsr}
Suppose the conditions of Proposition~\ref{prop:exact-recovery} and Assumptions~\ref{asmp:bounded}--\ref{asmp:clusters}, \ref{asmp:group-mix}, \ref{asmp:sparsity}, and~\ref{asmp:micro-noise} hold, together with the rate conditions in Theorem~\ref{thm:factor loading}.
The low-rank covariance estimators in Algorithm~\ref{alg:gpca-tsr} satisfy
\begin{align}
\|\widehat{\bL}^{\text{mix}} - \bL^{\text{mix}} \|_{\text{MAX}}
= & O_p(\phi_n),
\label{eq:mix-covariance-rate}\\
\|\widehat{\bL}^H - \bL^H \|_{\text{MAX}}
= & O_p(\phi_n).
\label{eq:tsr-global-covariance-rate}
\end{align}
The full covariance estimator $\widehat{\Sigma}_{\text{GPCA-TSR}}$ satisfies
\begin{align}
\|\widehat{\Sigma}_{\text{GPCA-TSR}} - \Sigma \|_{\text{MAX}}
& = O_p(\phi_n),
\label{eq:tsr-covariance-max}\\
\|\widehat{\Sigma}_{\text{GPCA-TSR}} - \Sigma \|_\Sigma
& = O_p \Big(p_1^{1/2} \phi_n^2 + \varsigma_p^{1/2} \phi_n^{1-q/2} \Big).
\label{eq:tsr-covariance-relative}
\end{align}
\end{theorem}

Theorem~\ref{thm:group-first-tsr} shows that GPCA-TSR attains the rates \eqref{Sigma MAX norm} and \eqref{Sigma Sigma norm} of Theorem~\ref{thm:COV hat} without requiring factor loadings to be either constant within groups or orthogonal to the group space. The rate conditions are those of Theorem~\ref{thm:factor loading}: the weak factors are still extracted from the group averages, so the relaxed factor-strength condition is retained.

For the factors extracted from the group averages, GPCA restricts the loadings to be constant within groups, whereas GPCA-TSR leaves them unrestricted.
This leads to a bias--variance trade-off. When $r_{\text{mix}} = 0$, the restriction is correct. Write $\widehat{\bL}^G_{\text{TSR}}$ for the GPCA-TSR estimator $\widehat{\bL}^{\text{mix}}$ of $\bL^G$ in this case. Appendix~\ref{app:gpca-tsr} shows that, on the exact-recovery event, $\widehat{\bL}^G_{\text{GPCA}}$ is obtained from $\widehat{\bL}^G_{\text{TSR}}$ by averaging its rows and columns within groups, so that $\|\widehat{\bL}^G_{\text{GPCA}} - \bL^G\|_{\MAX} \leq \|\widehat{\bL}^G_{\text{TSR}} - \bL^G\|_{\MAX}$ in finite samples. Comparing \eqref{eq: LG MAX norm} with \eqref{eq:mix-covariance-rate} shows that this averaging also reduces the sampling part of the error bound. When $\alpha_{P_1,j} < 1$ for some $j$, the group-constrained loadings of GPCA cannot capture the deviations $Q_{1,\perp} \beta^{G,\text{mix}}_{\cdot j}$. Appendix~\ref{app:gpca-tsr} shows that the MAX-norm error of the group component fitted by GPCA, as an estimator of $\bL^{\text{mix}}$, is then at least of order $(1 - \alpha_{P_1,j}) p_1^{-\vartheta_{1,j}}$, a bias that does not decrease with $n$. GPCA-TSR avoids this bias at the cost of potentially larger high-frequency sampling error.
Section~\ref{sec:simulation} and Appendices~\ref{app:simulation-vartheta}, \ref{app:simulation-hetero}, and~\ref{app:simulation-Non-orthogonal} illustrate this trade-off.

\section{Simulation Studies} \label{sec:simulation}

We first examine covariance estimation and factor-space recovery in the presence of both global and group factors, and then examine how within-group loading heterogeneity affects GPCA, GPCA-TSR, and direct PCA. Appendix~\ref{app: tuning} describes the choice of tuning parameters, and Appendix~\ref{app:additional-results} collects additional simulations on group recovery, varying group-factor strength, strong-factor heterogeneity, and nonorthogonal loadings.

\subsection{Covariance and Factor-Space Estimation} \label{sec:simulation-baseline}

The efficient log-price process follows model~\eqref{eq:partial_y} with $p_1 = 100$ assets independently assigned to $m_1 = 5$ groups with equal probability, $r_H = 2$ strong global factors, and $r_G = 3$ group factors with $\vartheta_1 = 0.3$. For the group loadings, we draw $\beta^G \in \mathbb{R}^{m_1 \times r_G}$ with independent $N(0,0.5^2)$ entries, equalize its singular values via singular value decomposition, and rescale $\beta^G$ to have Frobenius norm $\sqrt{r_G m_1 p_1^{-\vartheta_1}}$. We leave the first group factor loading unchanged, and multiply the others by $0.9$ to simulate strength heterogeneity. For the global loadings, we draw the first column from $\mathrm{Uniform}(0.25,1.75)$ and the second from $N(0,0.5^2)$, project onto the orthogonal complement of the column space of $M_1$, and multiply both columns by $1.2$.

The spot variances of the factors and idiosyncratic components follow independent Cox--Ingersoll--Ross processes, $\text{d}\sigma_t^2 = \tilde{\kappa}(\tilde{\theta} - \sigma_t^2)\,\text{d}t + \tilde{\eta} \sigma_t\,\text{d}W_t$, with $(\tilde{\kappa}, \tilde{\theta}, \tilde{\eta}) = (3, 0.09, 0.3)$ for the first global factor, $(4, 0.06, 0.4)$ for the remaining global and group factors, and $(3, 0.15, 0.3)$ for the idiosyncratic components. The global and group factors have constant drifts $(0.05, 0.03)^\top$ and $(0.01, 0.01, 0.01)^\top$, respectively, while the idiosyncratic drift is zero. The idiosyncratic innovations have a block-diagonal $\mathrm{AR}(1)$ correlation matrix consisting of $10$ blocks of size $10$ with entries $0.3^{|i-j|}$, inducing a sparse idiosyncratic covariance matrix $\bGamma$.
The characteristics tensor $\cX \in \mathbb{R}^{100 \times 100 \times 21}$ follows model~\eqref{eq:char-tensor} with a $5 \times 5 \times 21$ core, two $100 \times 5$ membership matrices (the first equal to $M_1$), and signal level $\Delta_x = ((T_x + p_1)(p_1 p_2)^{-\delta_x})^{1/2}$ with $T_x = 21$ and $\delta_x = 0.3$, where $\Delta_x$ is the minimum distance between distinct rows of the core unfoldings (Appendix~\ref{app:simulation-clustering}).

We simulate five-minute returns over 42 trading days with 78 increments per day, using the first 21 days for estimation and the remaining 21 days for out-of-sample evaluation. In the noiseless design, all prices are observed synchronously. Under the noisy asynchronous design, observed log prices include MA(1) microstructure noise with coefficient $-0.5$ and asset-specific standard deviations in $[0.005, 0.01]$, each asset is observed independently with probability $0.999$ at each sampling time, and returns are synchronized by refresh time and pre-averaged with $k_n = \theta n^{1/2+\delta}$, $\theta = 0.5$, and $\delta = 0.1$.

We compare GPCA and GPCA-TSR with four benchmarks across 100 replications. PCA\_AX applies return-only PCA with the number of factors selected by the criterion of \citet{ait2017using} (AX; Appendix~\ref{app:factor-number}), PCA\_G applies $k$-means to the residuals of PCA\_AX before estimating group factors, PCA\_INF uses PCA with the true total number of factors $r_H + r_G = 5$, and Oracle applies GPCA with the true memberships and factor numbers. Covariance accuracy is evaluated in entrywise maximum, spectral, and normalized Frobenius norms for $\Sigma$, $\bL$, and $\bGamma$. To assess factor-space recovery, for $s \in \{\mathrm{INS},\mathrm{OOS}\}$ let $\widehat{\bar{\bY}}^s = \widehat{B}(\widehat{B}^\top \widehat{B})^{-1}\widehat{B}^\top \bar{\bY}^{\star,s}$ be the projection onto the estimated loading matrix $\widehat{B}$, and let $\bar{\bC}^s = \beta^H \bar{\bH}^s + M_1 \beta^G \bar{\bG}^s$ be the true common component. We report
\begin{align*}
R_{Y,s}^2
= 1 - \|\bar{\bY}^{\star,s} - \widehat{\bar{\bY}}^s\|_F^2/\|\bar{\bY}^{\star,s}\|_F^2,
\qquad
R_{C,s}^2
= 1 - \|\bar{\bC}^s - \widehat{\bar{\bY}}^s\|_F^2/\|\bar{\bC}^s\|_F^2.
\end{align*}

\begin{table}[ht!]
\centering
\caption{Covariance estimation errors}
\label{tab:cov-error-simulation}

\begin{adjustbox}{max width=0.85\textwidth}
\begin{tabular}{lcccccc}
\toprule
& \multicolumn{4}{c}{Feasible estimators}
& \multicolumn{2}{c}{Infeasible} \\
\cmidrule(lr){2-5} \cmidrule(lr){6-7}
Metric & GPCA & GPCA-TSR & PCA\_AX & PCA\_G
& PCA\_INF & Oracle \\
\midrule
\multicolumn{7}{l}{\textit{Panel A: Noiseless}} \\

$\|\widehat{\Sigma} - \Sigma\|_{\MAX}$
& \textbf{0.03} (0.01) & \textbf{0.03} (0.00)
& 0.04 (0.02) & 0.05 (0.02)
& 0.03 (0.00) & 0.03 (0.01) \\

$\|\widehat{\Sigma} - \Sigma\|$
& \textbf{0.33} (0.04) & 0.35 (0.04)
& 0.58 (0.42) & 0.49 (0.27)
& 0.36 (0.04) & 0.33 (0.04) \\

$\|\widehat{\Sigma} - \Sigma\|_F / \sqrt{p_1}$
& \textbf{0.06} (0.00) & \textbf{0.06} (0.00)
& 0.10 (0.07) & 0.09 (0.04)
& 0.07 (0.00) & 0.06 (0.00) \\

$\|\widehat{\bL} - \bL\|_{\MAX}$
& \textbf{0.03} (0.01) & 0.04 (0.01)
& 0.06 (0.04) & 0.10 (0.03)
& 0.04 (0.01) & 0.03 (0.01) \\

$\|\widehat{\bL} - \bL\|$
& \textbf{0.36} (0.04) & 0.39 (0.04)
& 0.61 (0.43) & 0.54 (0.27)
& 0.39 (0.04) & 0.36 (0.04) \\

$\|\widehat{\bL} - \bL\|_F / \sqrt{p_1}$
& \textbf{0.06} (0.00) & \textbf{0.06} (0.00)
& 0.10 (0.07) & 0.10 (0.03)
& 0.07 (0.00) & 0.06 (0.00) \\

$\|\widehat{\bGamma}^S - \bGamma\|_{\MAX}$
& \textbf{0.03} (0.01) & \textbf{0.03} (0.01)
& 0.05 (0.04) & 0.11 (0.03)
& 0.03 (0.01) & 0.03 (0.01) \\

$\|\widehat{\bGamma}^S - \bGamma\|$
& \textbf{0.08} (0.01) & \textbf{0.08} (0.01)
& 0.11 (0.05) & 0.23 (0.06)
& 0.08 (0.01) & 0.08 (0.01) \\

$\|\widehat{\bGamma}^S - \bGamma\|_F / \sqrt{p_1}$
& \textbf{0.03} (0.00) & \textbf{0.03} (0.00)
& 0.04 (0.02) & 0.05 (0.01)
& 0.03 (0.00) & 0.03 (0.00) \\

\midrule
\multicolumn{7}{l}{\textit{Panel B: Noise + asy}} \\

$\|\widehat{\Sigma} - \Sigma\|_{\MAX}$
& \textbf{0.12} (0.03) & 0.13 (0.03)
& 0.15 (0.03) & 0.15 (0.03)
& 0.14 (0.03) & 0.12 (0.03) \\

$\|\widehat{\Sigma} - \Sigma\|$
& \textbf{1.37} (0.36) & 1.44 (0.35)
& 1.81 (0.31) & 1.65 (0.32)
& 1.46 (0.34) & 1.36 (0.36) \\

$\|\widehat{\Sigma} - \Sigma\|_F / \sqrt{p_1}$
& \textbf{0.21} (0.03) & 0.25 (0.03)
& 0.32 (0.04) & 0.29 (0.03)
& 0.26 (0.03) & 0.21 (0.03) \\

$\|\widehat{\bL} - \bL\|_{\MAX}$
& \textbf{0.12} (0.04) & 0.14 (0.04)
& 0.17 (0.05) & 0.16 (0.04)
& 0.15 (0.04) & 0.12 (0.04) \\

$\|\widehat{\bL} - \bL\|$
& \textbf{1.39} (0.36) & 1.47 (0.35)
& 1.86 (0.32) & 1.68 (0.32)
& 1.50 (0.34) & 1.38 (0.36) \\

$\|\widehat{\bL} - \bL\|_F / \sqrt{p_1}$
& \textbf{0.20} (0.03) & 0.24 (0.03)
& 0.32 (0.04) & 0.29 (0.03)
& 0.26 (0.03) & 0.20 (0.03) \\

$\|\widehat{\bGamma}^S - \bGamma\|_{\MAX}$
& \textbf{0.07} (0.01) & 0.08 (0.01)
& 0.16 (0.05) & 0.09 (0.02)
& 0.08 (0.01) & 0.07 (0.01) \\

$\|\widehat{\bGamma}^S - \bGamma\|$
& \textbf{0.15} (0.01) & 0.16 (0.01)
& 0.21 (0.05) & 0.16 (0.03)
& 0.16 (0.01) & 0.15 (0.01) \\

$\|\widehat{\bGamma}^S - \bGamma\|_F / \sqrt{p_1}$
& \textbf{0.06} (0.00) & \textbf{0.06} (0.00)
& 0.08 (0.01) & 0.07 (0.00)
& 0.07 (0.00) & 0.06 (0.00) \\

\bottomrule
\end{tabular}
\end{adjustbox}

\par\smallskip\noindent
\begin{minipage}{\textwidth}\footnotesize\onehalfspacing
\textbf{\underline{Notes}:} \textit{Noise + asy} denotes noisy, asynchronously observed returns.  Entries are means over 100 replications (standard deviations in parentheses). Bold marks the lowest mean error among feasible estimators.
\end{minipage}
\end{table}

Table~\ref{tab:cov-error-simulation} reports the covariance estimation errors, and three findings emerge. First, GPCA is nearly indistinguishable from Oracle in every norm and in both designs. Under noisy asynchronous observations, the spectral-norm error of $\widehat{\Sigma}$ is $1.37$ for GPCA, compared with $1.36$ for Oracle and $1.46$ for PCA\_INF. This is consistent with Proposition~\ref{prop:exact-recovery}: little is lost by estimating the groups from 21 days of characteristics. Second, GPCA has the smallest errors among the feasible estimators. It is also at least as accurate as PCA\_INF in every case and more accurate under noisy asynchronous observations. Since PCA\_INF is given the true number of factors, the gains come from the group information rather than from the selection of the number of factors. 
Third, grouping on returns does not deliver these gains: PCA\_G is less accurate than GPCA in every case, in line with the discussion following Proposition~\ref{prop:exact-recovery}. GPCA-TSR is slightly less accurate than GPCA, because the group restriction on the loadings holds in this design, but it is at least as accurate as PCA\_INF.

\begin{table}[ht!]
\centering
\caption{In-sample and out-of-sample fit}
\label{tab:r2-simulation}

\begin{adjustbox}{max width=0.75\textwidth}
\begin{tabular}{lcccccccc}
\toprule
& \multicolumn{4}{c}{In-sample} & \multicolumn{4}{c}{Out-of-sample} \\
\cmidrule(lr){2-5} \cmidrule(lr){6-9}
& \multicolumn{2}{c}{Noiseless} & \multicolumn{2}{c}{Noise + asy}
& \multicolumn{2}{c}{Noiseless} & \multicolumn{2}{c}{Noise + asy} \\
\cmidrule(lr){2-3} \cmidrule(lr){4-5}
\cmidrule(lr){6-7} \cmidrule(lr){8-9}
Method
& $R_Y^2$ & $R_C^2$
& $R_Y^2$ & $R_C^2$
& $R_Y^2$ & $R_C^2$
& $R_Y^2$ & $R_C^2$ \\
\midrule

GPCA
& 0.381 & \textbf{0.893} & 0.394 & \textbf{0.815}
& 0.379 & \textbf{0.892} & \textbf{0.353} & \textbf{0.828} \\
& (0.023) & (0.013) & (0.034) & (0.034)
& (0.039) & (0.020) & (0.044) & (0.040) \\

GPCA-TSR
& 0.383 & 0.888 & \textbf{0.420} & 0.735
& 0.378 & 0.886 & 0.332 & 0.763 \\
& (0.023) & (0.013) & (0.032) & (0.044)
& (0.039) & (0.021) & (0.043) & (0.044) \\

PCA\_AX
& 0.336 & 0.779 & 0.209 & 0.407
& 0.332 & 0.777 & 0.150 & 0.357 \\
& (0.108) & (0.222) & (0.102) & (0.177)
& (0.112) & (0.224) & (0.089) & (0.193) \\

PCA\_G
& \textbf{0.401} & 0.765 & 0.367 & 0.562
& \textbf{0.397} & 0.765 & 0.299 & 0.599 \\
& (0.056) & (0.047) & (0.063) & (0.083)
& (0.062) & (0.055) & (0.058) & (0.092) \\

\midrule

PCA\_INF
& 0.383 & 0.884 & 0.428 & 0.683
& 0.378 & 0.884 & 0.325 & 0.738 \\
& (0.023) & (0.014) & (0.029) & (0.054)
& (0.039) & (0.021) & (0.041) & (0.042) \\

Oracle
& 0.381 & 0.893 & 0.396 & 0.816
& 0.379 & 0.892 & 0.354 & 0.831 \\
& (0.023) & (0.013) & (0.030) & (0.032)
& (0.039) & (0.020) & (0.043) & (0.033) \\

\bottomrule
\end{tabular}
\end{adjustbox}
\par\smallskip\noindent
\begin{minipage}{\textwidth}\footnotesize\onehalfspacing
\textbf{\underline{Notes}:} Entries are means over 100 replications (standard deviations in parentheses). Bold marks the highest mean $R^2$ among feasible estimators.
\end{minipage}
\end{table}

Table~\ref{tab:r2-simulation} gives the same message for the common component. Under noisy asynchronous observations, GPCA attains an out-of-sample $R_C^2$ of $0.83$, the same as Oracle up to rounding, compared with $0.74$ for PCA\_INF and $0.60$ for PCA\_G. Although PCA\_INF yields a higher in-sample $R_Y^2$, both GPCA and GPCA-TSR recover the true common component more accurately out of sample, showing that group information adds accuracy beyond knowing the true number of factors.

\subsection{Within-Group Loading Heterogeneity} \label{sec:simulation-group}

To isolate the role of group information and evaluate the bias--variance trade-off between GPCA and GPCA-TSR, we consider three group factors with $\vartheta_1 = 0.3$ and no global factors, using noisy asynchronous five-minute observations over 21 trading days. GPCA, GPCA-TSR, and direct PCA all use the true number of factors, which favors direct PCA since it need not distinguish group factors from global factors.

Let $B^G \in \mathbb{R}^{p_1 \times r_G}$ denote the asset-level loadings on the group factors, which equal $M_1 \beta^G$ under model~\eqref{eq:partial_y}. We decompose them as $B^G = Q_1 B^G + Q_{1,\perp} B^G$ and set $Q_1 B^G = \alpha_{P_1}^{1/2} M_1 \beta^G$, where each column of $\beta^G$ is rescaled to have norm $0.7 m_1^{1/2} p_1^{-\vartheta_1/2}$. To construct $Q_{1,\perp} B^G$, we draw independent $N(0,1)$ entries, multiply each row by an independent log-normal variable (log mean $0$, log standard deviation $0.7$), project onto the orthogonal complement of $M_1$, and rescale so that $(Q_{1,\perp} B^G)^\top Q_{1,\perp} B^G = (1 - \alpha_{P_1}) (M_1 \beta^G)^\top M_1 \beta^G$. The share of loading strength retained in the group space is $\alpha_{P_1} = \frac{\| Q_1 B^G \|_F^2}{\| B^G \|_F^2}$, and varying $\alpha_{P_1}$ leaves $(B^G)^\top B^G$ unchanged. We vary $\alpha_{P_1}$ from $0.30$ to $1$ in increments of $0.05$ and evaluate the entrywise MAX-norm group-covariance error $\|\widehat{\bL}^G - \bL^G\|_{\MAX}$, where $\bL^G = B^G E^G (B^G)^\top$.

\begin{figure}[!htb]
    \centering
    \caption{Group covariance estimation under within-group loading heterogeneity ($\vartheta_1 = 0.3$)}
    \label{fig:heterogeneity-03}
    \includegraphics[width=0.55\linewidth]{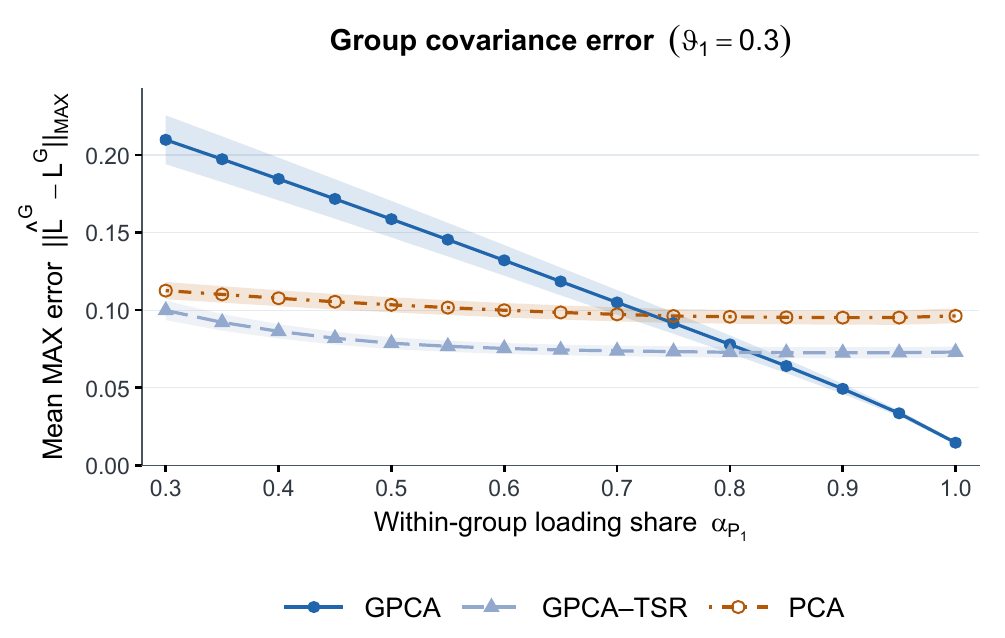}
    \par\smallskip\noindent
    \begin{minipage}{\textwidth}\footnotesize\onehalfspacing
    \textbf{\underline{Notes}:} The curves report the mean of $\|\widehat{\bL}^G - \bL^G\|_{\MAX}$ over 100 replications. Shaded areas indicate pointwise 95\% Monte Carlo confidence intervals for the means.
    \end{minipage}
\end{figure}

Figure~\ref{fig:heterogeneity-03} illustrates the bias--variance trade-off between GPCA and GPCA-TSR. When the loadings are homogeneous within groups ($\alpha_{P_1} = 1$), GPCA has by far the smallest error, since it averages the loadings within groups. As $\alpha_{P_1}$ decreases, the error of GPCA increases almost linearly because of the misspecification bias, and it exceeds that of GPCA-TSR once $\alpha_{P_1}$ falls below about $0.8$. The error of GPCA-TSR varies much less with $\alpha_{P_1}$ and stays below that of direct PCA over the whole range.
Extracting the weak factors from the group averages thus remains beneficial when the loadings are estimated asset by asset.
Appendices~\ref{app:simulation-vartheta}--\ref{app:simulation-Non-orthogonal} report additional results for varying factor strength $\vartheta_1$, strong group factors ($\vartheta_1 = 0$), and nonorthogonal loadings with global factors.

\section{Minimum-Variance Portfolios for S\&P~100 Stocks} \label{sec:empirical}
When market-wide movements dominate intraday returns, it can be hard to tell which stocks share other sources of risk. We ask whether grouping S\&P~100 stocks by daily trading characteristics reduces portfolio risk over 2015--2024. Minimum-variance portfolios let us compare covariance estimates under the same investment constraints without estimating expected returns \citep[e.g.,][]{fan2012vast,DaiLuXiu2019}.

At each month-end, we group stocks using that month's observations on 70 daily trading characteristics.\footnote{The daily characteristics from WRDS measure volatility, spreads, price impact and depth, trading activity and order flow, and retail and institutional trades (Table~\ref{tab:empirical-characteristics} in the Supplementary Material). We rank-normalize each characteristic across stocks each day before forming the tensor $\mathcal X$.} We select the numbers of stock and characteristic groups by BIC each month, averaging $5.97$ and $4.91$, respectively, over 119 windows. Intraday five-minute prices are constructed from WRDS TAQ quote midpoints during regular trading hours, synchronized via refresh-time sampling, jump-truncated, and pre-averaged with $\theta=0.5$ and $\delta=0.1$; detailed data screening and TAQ cleaning rules are provided in Appendix~\ref{app:empirical-characteristics}.
Following Section~\ref{sec:orthogonality-extensions}, we use TSR to estimate stock-specific loadings on the factors extracted from the group averages and then apply PCA to the residual returns to estimate the global factors.
The AX criterion selects an average of $5.27$ group factors and $1.41$ global factors (Appendix~\ref{app:factor-number}). We combine the fitted common component with a sparse estimate of residual covariance to obtain the stock covariance matrix.

We use each month's covariance estimate $\widehat{\Sigma}$ to choose portfolio weights $w$ by solving
\begin{equation}
\min_{w} \quad w^\top \widehat{\Sigma} w,
\qquad
\text{subject to} \quad
w^\top \mathbf{1} = 1,\qquad
\|w \|_1 \leq \gamma.
\label{eq:empirical-portfolio}
\end{equation}
The portfolio is long only at $\gamma=1$ and may hold short positions at larger bounds. We hold each portfolio over the following month. With the true matrix unobserved, lower out-of-sample volatility at a given bound provides indirect evidence that the estimate captures the comovement that matters for portfolio risk. We report annualized volatility and the Sharpe ratio, which measures return per unit of risk.

To assess the role of grouping, we compare two GPCA-TSR portfolios. GPCA-TSR groups stocks by daily trading characteristics and GPCA-TSR (FF12) by the 12 Fama--French industries. The other benchmarks are PCA\_AX, the sample covariance matrix (sample COV), and the equally weighted portfolio (EW).

\begin{figure}[ht!]
    \centering
    \caption{Out-of-sample portfolio performance}
    \label{fig:sp100-oos-scad}
    \includegraphics[width=0.9\linewidth]{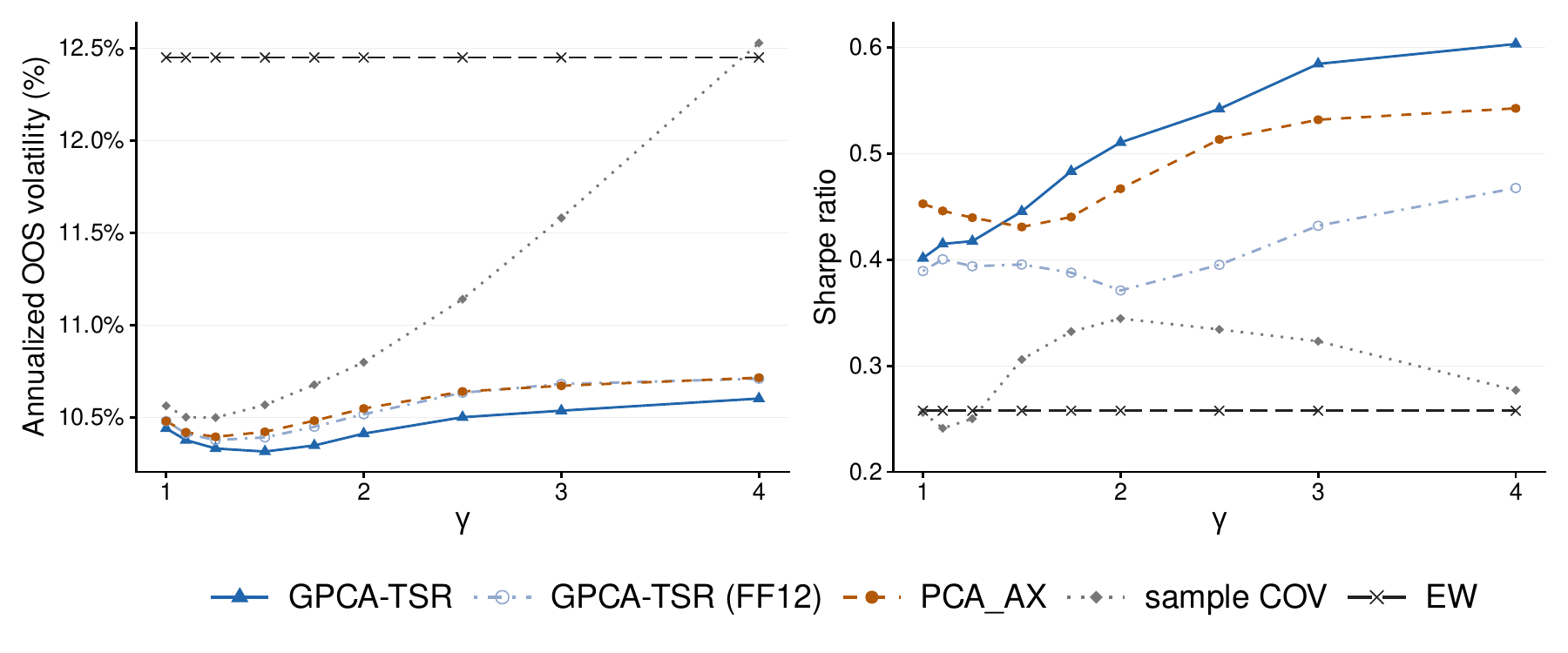}
    \par\smallskip\noindent
    \begin{minipage}{\textwidth}\footnotesize\onehalfspacing
    \textbf{\underline{Notes}:} The panels show annualized out-of-sample volatility in percent (left) and annualized Sharpe ratios based on daily returns (right). 
    \end{minipage}
\end{figure}

Annualized out-of-sample volatility for GPCA-TSR ranges from $10.32\%$ to $10.60\%$ and is the lowest at all nine exposure bounds (Figure~\ref{fig:sp100-oos-scad}). GPCA-TSR reaches its minimum of $10.315\%$ at $\gamma=1.5$, while GPCA-TSR (FF12) and PCA\_AX attain their respective minima of $10.377\%$ and $10.395\%$ at $\gamma=1.25$. The sample covariance portfolio is more sensitive to the exposure bound. Its volatility rises from $10.56\%$ at $\gamma=1$ to $12.53\%$ at $\gamma=4$. The equally weighted portfolio has a volatility of $12.45\%$. 

GPCA-TSR also has the highest out-of-sample Sharpe ratio at six of the nine exposure bounds, namely all bounds with $\gamma\geq 1.5$. At $\gamma=4$, its Sharpe ratio is $0.603$, compared with $0.468$ for GPCA-TSR (FF12), $0.543$ for PCA\_AX, $0.277$ for the sample covariance portfolio, and $0.258$ for the equally weighted portfolio. The comparison with industry grouping suggests that daily trading characteristics help identify which stocks to pool when estimating risk for the next month's portfolio.

\section{Discussion} \label{sec:conclusion}

This paper shows that lower-frequency characteristics can reveal which assets share exposures to weak factors when strong global factors and microstructure noise mask them in intraday returns. GPCA learns the groups from a characteristics tensor time series and pools intraday returns within the groups. It attains the convergence rates of the oracle with known groups, relaxes the factor-strength condition of direct PCA, and sharpens the error bound for the group covariance component when the groups are large relative to the idiosyncratic sparsity. GPCA-TSR retains the weaker factor-strength condition and the convergence rates for the full covariance matrix under nonorthogonal loadings and within-group loading heterogeneity. In the S\&P~100 application, groups learned from trading characteristics give lower out-of-sample portfolio volatility than industry groups.

Our theory relies on exact recovery of the memberships. Future work could quantify how imperfect membership recovery affects the gains from group averaging, and extend the theory to price processes with jumps.

{
\singlespacing
\bibliographystyle{apalike}
\bibliography{ref}

@article{ait2010high,
  author  = {A{\"\i}t-Sahalia, Yacine and Fan, Jianqing and Xiu, Dacheng},
  title   = {High-Frequency Covariance Estimates With Noisy and Asynchronous Financial Data},
  journal = {Journal of the American Statistical Association},
  year    = {2010},
  volume  = {105},
  number  = {492},
  pages   = {1504--1517},
  doi     = {10.1198/jasa.2010.tm10163}
}

@article{ait2017using,
  author  = {A{\"\i}t-Sahalia, Yacine and Xiu, Dacheng},
  title   = {Using Principal Component Analysis to Estimate a High Dimensional Factor Model With High-Frequency Data},
  journal = {Journal of Econometrics},
  year    = {2017},
  volume  = {201},
  number  = {2},
  pages   = {384--399},
  doi     = {10.1016/j.jeconom.2017.08.015}
}

@article{ait2025continuous,
  author  = {A{\"\i}t-Sahalia, Yacine and Jacod, Jean and Xiu, Dacheng},
  title   = {Continuous-Time {Fama-MacBeth} Regressions},
  journal = {The Review of Financial Studies},
  year    = {2025},
  volume  = {38},
  number  = {12},
  pages   = {3542--3579},
  doi     = {10.1093/rfs/hhaf072}
}

@article{ando2017clustering,
  author  = {Ando, Tomohiro and Bai, Jushan},
  title   = {Clustering Huge Number of Financial Time Series: A Panel Data Approach With High-Dimensional Predictors and Factor Structures},
  journal = {Journal of the American Statistical Association},
  year    = {2017},
  volume  = {112},
  number  = {519},
  pages   = {1182--1198},
  doi     = {10.1080/01621459.2016.1195743}
}

@article{bai2023approximate,
  author  = {Bai, Jushan and Ng, Serena},
  title   = {Approximate Factor Models With Weaker Loadings},
  journal = {Journal of Econometrics},
  year    = {2023},
  volume  = {235},
  number  = {2},
  pages   = {1893--1916},
  doi     = {10.1016/j.jeconom.2023.01.027}
}

@article{barndorff2011multivariate,
  author  = {Barndorff-Nielsen, Ole E. and Hansen, Peter Reinhard and Lunde, Asger and Shephard, Neil},
  title   = {Multivariate Realised Kernels: Consistent Positive Semi-Definite Estimators of the Covariation of Equity Prices With Noise and Non-Synchronous Trading},
  journal = {Journal of Econometrics},
  year    = {2011},
  volume  = {162},
  number  = {2},
  pages   = {149--169},
  doi     = {10.1016/j.jeconom.2010.07.009}
}

@article{bollerslev2026forecasting,
  author  = {Bollerslev, Tim and Li, Sophia Zhengzi and Tang, Yushan},
  title   = {Forecasting and Managing Correlation Risks},
  journal = {Management Science},
  year    = {2026},
  volume  = {72},
  number  = {12},
  pages   = {10684--10709},
  doi     = {10.1287/mnsc.2024.08294}
}

@article{cai2011adaptive,
  author  = {Cai, Tony and Liu, Weidong},
  title   = {Adaptive Thresholding for Sparse Covariance Matrix Estimation},
  journal = {Journal of the American Statistical Association},
  year    = {2011},
  volume  = {106},
  number  = {494},
  pages   = {672--684},
  doi     = {10.1198/jasa.2011.tm10560}
}

@article{cai2020high,
  author  = {Cai, T. Tony and Hu, Jianchang and Li, Yingying and Zheng, Xinghua},
  title   = {High-Dimensional Minimum Variance Portfolio Estimation Based on High-Frequency Data},
  journal = {Journal of Econometrics},
  year    = {2020},
  volume  = {214},
  number  = {2},
  pages   = {482--494},
  doi     = {10.1016/j.jeconom.2019.04.039}
}

@article{chen2020constrained,
  author  = {Chen, Elynn Y. and Tsay, Ruey S. and Chen, Rong},
  title   = {Constrained Factor Models for High-Dimensional Matrix-Variate Time Series},
  journal = {Journal of the American Statistical Association},
  year    = {2020},
  volume  = {115},
  number  = {530},
  pages   = {775--793},
  doi     = {10.1080/01621459.2019.1584899}
}

@article{chen2020trolls,
  author  = {Chen, Dachuan and Mykland, Per A. and Zhang, Lan},
  title   = {The Five Trolls Under the Bridge: Principal Component Analysis With Asynchronous and Noisy High Frequency Data},
  journal = {Journal of the American Statistical Association},
  year    = {2020},
  volume  = {115},
  number  = {532},
  pages   = {1960--1977},
  doi     = {10.1080/01621459.2019.1672555}
}

@unpublished{chen2025modewise,
  author = {Chen, Elynn and Han, Yuefeng and Li, Jiayu and Xu, Ke},
  title  = {Modewise Additive Factor Model for Matrix Time Series},
  year   = {2025},
  note   = {{arXiv}:2512.25025}
}

@article{chen2026estimation,
  author  = {Chen, Bin and Han, Yuefeng and Yu, Qiyang},
  title   = {Estimation and Inference for {CP} Tensor Factor Models},
  journal = {Journal of Econometrics},
  year    = {2026},
  volume  = {253},
  pages   = {106167},
  doi     = {10.1016/j.jeconom.2025.106167}
}

@article{chen2026unified,
  author  = {Chen, Qihui},
  title   = {A Unified Framework for Estimation of High-Dimensional Conditional Factor Models},
  journal = {Journal of the American Statistical Association},
  year    = {2026},
  volume  = {121},
  number  = {554},
  pages   = {1206--1218},
  doi     = {10.1080/01621459.2025.2591269}
}

@article{choi2023global,
  author  = {Choi, Sung Hoon and Kim, Donggyu},
  title   = {Large Volatility Matrix Analysis Using Global and National Factor Models},
  journal = {Journal of Econometrics},
  year    = {2023},
  volume  = {235},
  number  = {2},
  pages   = {1917--1933},
  doi     = {10.1016/j.jeconom.2023.02.004}
}

@article{cong2025growing,
  author  = {Cong, Lin William and Feng, Guanhao and He, Jingyu and He, Xin},
  title   = {Growing the Efficient Frontier on Panel Trees},
  journal = {Journal of Financial Economics},
  year    = {2025},
  volume  = {167},
  pages   = {104024},
  doi     = {10.1016/j.jfineco.2025.104024}
}

@unpublished{cong2025sparse,
  author = {Cong, Lin William and Feng, Guanhao and He, Jingyu and Li, Junye},
  title  = {Sparse Modeling Under Grouped Heterogeneity With Applications to Asset Pricing},
  year   = {2025},
  note   = {{Working Paper}, SSRN 4511953}
}

@article{connor2012efficient,
  author  = {Connor, Gregory and Hagmann, Matthias and Linton, Oliver},
  title   = {Efficient Semiparametric Estimation of the {Fama--French} Model and Extensions},
  journal = {Econometrica},
  year    = {2012},
  volume  = {80},
  number  = {2},
  pages   = {713--754},
  doi     = {10.3982/ECTA7432}
}

@article{cui2024regularized,
  author  = {Cui, Liyuan and Hong, Yongmiao and Li, Yingxing and Wang, Junhui},
  title   = {A Regularized High-Dimensional Positive Definite Covariance Estimator With High-Frequency Data},
  journal = {Management Science},
  year    = {2024},
  volume  = {70},
  number  = {10},
  pages   = {7242--7264},
  doi     = {10.1287/mnsc.2022.04138}
}

@unpublished{cui2026estimation,
  author = {Cui, Liyuan and Feng, Guanhao and Han, Yuefeng and Li, Jiayan},
  title  = {Estimation of Coupled Vector-Tensor Group Factor Model},
  year   = {2026},
  note   = {{Working Paper}, SSRN 5984015}
}

@article{DaiLuXiu2019,
  author  = {Dai, Chaoxing and Lu, Kun and Xiu, Dacheng},
  title   = {Knowing Factors or Factor Loadings, or Neither? {E}valuating Estimators of Large Covariance Matrices With Noisy and Asynchronous Data},
  journal = {Journal of Econometrics},
  year    = {2019},
  volume  = {208},
  number  = {1},
  pages   = {43--79},
  doi     = {10.1016/j.jeconom.2018.09.005}
}

@article{duan2024target,
  author  = {Duan, Junting and Pelger, Markus and Xiong, Ruoxuan},
  title   = {Target {PCA}: Transfer Learning Large Dimensional Panel Data},
  journal = {Journal of Econometrics},
  year    = {2024},
  volume  = {244},
  number  = {2},
  pages   = {105521},
  doi     = {10.1016/j.jeconom.2023.105521}
}

@article{fan2001variable,
  author  = {Fan, Jianqing and Li, Runze},
  title   = {Variable Selection via Nonconcave Penalized Likelihood and Its Oracle Properties},
  journal = {Journal of the American Statistical Association},
  year    = {2001},
  volume  = {96},
  number  = {456},
  pages   = {1348--1360},
  doi     = {10.1198/016214501753382273}
}

@article{fan2008high,
  author  = {Fan, Jianqing and Fan, Yingying and Lv, Jinchi},
  title   = {High Dimensional Covariance Matrix Estimation Using a Factor Model},
  journal = {Journal of Econometrics},
  year    = {2008},
  volume  = {147},
  number  = {1},
  pages   = {186--197},
  doi     = {10.1016/j.jeconom.2008.09.017}
}

@article{fan2012vast,
  author  = {Fan, Jianqing and Li, Yingying and Yu, Ke},
  title   = {Vast Volatility Matrix Estimation Using High-Frequency Data for Portfolio Selection},
  journal = {Journal of the American Statistical Association},
  year    = {2012},
  volume  = {107},
  number  = {497},
  pages   = {412--428},
  doi     = {10.1080/01621459.2012.656041}
}

@article{fan2013large,
  author  = {Fan, Jianqing and Liao, Yuan and Mincheva, Martina},
  title   = {Large Covariance Estimation by Thresholding Principal Orthogonal Complements},
  journal = {Journal of the Royal Statistical Society, Series B},
  year    = {2013},
  volume  = {75},
  number  = {4},
  pages   = {603--680},
  doi     = {10.1111/rssb.12016}
}

@article{fan2018robust,
  author  = {Fan, Jianqing and Kim, Donggyu},
  title   = {Robust High-Dimensional Volatility Matrix Estimation for High-Frequency Factor Model},
  journal = {Journal of the American Statistical Association},
  year    = {2018},
  volume  = {113},
  number  = {523},
  pages   = {1268--1283},
  doi     = {10.1080/01621459.2017.1340888}
}

@article{fleming2003economic,
  author  = {Fleming, Jeff and Kirby, Chris and Ostdiek, Barbara},
  title   = {The Economic Value of Volatility Timing Using ``Realized'' Volatility},
  journal = {Journal of Financial Economics},
  year    = {2003},
  volume  = {67},
  number  = {3},
  pages   = {473--509},
  doi     = {10.1016/S0304-405X(02)00259-3}
}

@article{freyaldenhoven2022factor,
  author  = {Freyaldenhoven, Simon},
  title   = {Factor Models With Local Factors---Determining the Number of Relevant Factors},
  journal = {Journal of Econometrics},
  year    = {2022},
  volume  = {229},
  number  = {1},
  pages   = {80--102},
  doi     = {10.1016/j.jeconom.2021.04.006}
}

@article{giglio2025test,
  author  = {Giglio, Stefano and Xiu, Dacheng and Zhang, Dake},
  title   = {Test Assets and Weak Factors},
  journal = {The Journal of Finance},
  year    = {2025},
  volume  = {80},
  number  = {1},
  pages   = {259--319},
  doi     = {10.1111/jofi.13415}
}

@article{giglio2026prediction,
  author  = {Giglio, Stefano and Xiu, Dacheng and Zhang, Dake},
  title   = {Prediction When Factors Are Weak},
  journal = {Journal of the American Statistical Association},
  year    = {2026},
  note    = {{DOI}: 10.1080/01621459.2026.2721776}
}

@article{han2022exact,
  author  = {Han, Rungang and Luo, Yuetian and Wang, Miaoyan and Zhang, Anru R.},
  title   = {Exact Clustering in Tensor Block Model: Statistical Optimality and Computational Limit},
  journal = {Journal of the Royal Statistical Society, Series B},
  year    = {2022},
  volume  = {84},
  number  = {5},
  pages   = {1666--1698},
  doi     = {10.1111/rssb.12547}
}

@article{han2022rank,
  author  = {Han, Yuefeng and Chen, Rong and Zhang, Cun-Hui},
  title   = {Rank Determination in Tensor Factor Model},
  journal = {Electronic Journal of Statistics},
  year    = {2022},
  volume  = {16},
  number  = {1},
  pages   = {1726--1803},
  doi     = {10.1214/22-EJS1991}
}

@article{han2024cp,
  author  = {Han, Yuefeng and Yang, Dan and Zhang, Cun-Hui and Chen, Rong},
  title   = {{CP} Factor Model for Dynamic Tensors},
  journal = {Journal of the Royal Statistical Society, Series B},
  year    = {2024},
  volume  = {86},
  number  = {5},
  pages   = {1383--1413},
  doi     = {10.1093/jrsssb/qkae036}
}

@article{han2024tensor,
  author  = {Han, Yuefeng and Chen, Rong and Yang, Dan and Zhang, Cun-Hui},
  title   = {Tensor Factor Model Estimation by Iterative Projection},
  journal = {The Annals of Statistics},
  year    = {2024},
  volume  = {52},
  number  = {6},
  pages   = {2641--2667},
  doi     = {10.1214/24-AOS2412}
}

@article{holden2014liquidity,
  author  = {Holden, Craig W. and Jacobsen, Stacey},
  title   = {Liquidity Measurement Problems in Fast, Competitive Markets: Expensive and Cheap Solutions},
  journal = {The Journal of Finance},
  year    = {2014},
  volume  = {69},
  number  = {4},
  pages   = {1747--1785},
  doi     = {10.1111/jofi.12127}
}

@article{hsu2012tail,
  author  = {Hsu, Daniel and Kakade, Sham M. and Zhang, Tong},
  title   = {A Tail Inequality for Quadratic Forms of Subgaussian Random Vectors},
  journal = {Electronic Communications in Probability},
  year    = {2012},
  volume  = {17},
  number  = {52},
  pages   = {1--6},
  doi     = {10.1214/ECP.v17-2079}
}

@article{jacod2009microstructure,
  author  = {Jacod, Jean and Li, Yingying and Mykland, Per A. and Podolskij, Mark and Vetter, Mathias},
  title   = {Microstructure Noise in the Continuous Case: The Pre-Averaging Approach},
  journal = {Stochastic Processes and their Applications},
  year    = {2009},
  volume  = {119},
  number  = {7},
  pages   = {2249--2276},
  doi     = {10.1016/j.spa.2008.11.004}
}

@article{jacod2017statistical,
  author  = {Jacod, Jean and Li, Yingying and Zheng, Xinghua},
  title   = {Statistical Properties of Microstructure Noise},
  journal = {Econometrica},
  year    = {2017},
  volume  = {85},
  number  = {4},
  pages   = {1133--1174},
  doi     = {10.3982/ECTA13085}
}

@article{kelly2019characteristics,
  author  = {Kelly, Bryan T. and Pruitt, Seth and Su, Yinan},
  title   = {Characteristics Are Covariances: A Unified Model of Risk and Return},
  journal = {Journal of Financial Economics},
  year    = {2019},
  volume  = {134},
  number  = {3},
  pages   = {501--524},
  doi     = {10.1016/j.jfineco.2019.05.001}
}

@article{KIM2016,
  author  = {Kim, Donggyu and Wang, Yazhen and Zou, Jian},
  title   = {Asymptotic Theory for Large Volatility Matrix Estimation Based on High-Frequency Financial Data},
  journal = {Stochastic Processes and their Applications},
  year    = {2016},
  volume  = {126},
  number  = {11},
  pages   = {3527--3577},
  doi     = {10.1016/j.spa.2016.05.004}
}

@article{kong2023discrepancy,
  author  = {Kong, Xin-Bing and Lin, Jin-Guan and Liu, Cheng and Liu, Guang-Ying},
  title   = {Discrepancy Between Global and Local Principal Component Analysis on Large-Panel High-Frequency Data},
  journal = {Journal of the American Statistical Association},
  year    = {2023},
  volume  = {118},
  number  = {542},
  pages   = {1333--1344},
  doi     = {10.1080/01621459.2021.1996376}
}

@article{lam2012factor,
  author  = {Lam, Clifford and Yao, Qiwei},
  title   = {Factor Modeling for High-Dimensional Time Series: Inference for the Number of Factors},
  journal = {The Annals of Statistics},
  year    = {2012},
  volume  = {40},
  number  = {2},
  pages   = {694--726},
  doi     = {10.1214/12-AOS970}
}

@article{lettau2020factors,
  author  = {Lettau, Martin and Pelger, Markus},
  title   = {Factors That Fit the Time Series and Cross-Section of Stock Returns},
  journal = {The Review of Financial Studies},
  year    = {2020},
  volume  = {33},
  number  = {5},
  pages   = {2274--2325},
  doi     = {10.1093/rfs/hhaa020}
}

@article{li2017identifying,
  author  = {Li, Zeng and Wang, Qinwen and Yao, Jianfeng},
  title   = {Identifying the Number of Factors From Singular Values of a Large Sample Auto-Covariance Matrix},
  journal = {The Annals of Statistics},
  year    = {2017},
  volume  = {45},
  number  = {1},
  pages   = {257--288},
  doi     = {10.1214/16-AOS1452}
}

@article{pelger2019large,
  author  = {Pelger, Markus},
  title   = {Large-Dimensional Factor Modeling Based on High-Frequency Observations},
  journal = {Journal of Econometrics},
  year    = {2019},
  volume  = {208},
  number  = {1},
  pages   = {23--42},
  doi     = {10.1016/j.jeconom.2018.09.004}
}

@article{pelger2020systematic,
  author  = {Pelger, Markus},
  title   = {Understanding Systematic Risk: A High-Frequency Approach},
  journal = {The Journal of Finance},
  year    = {2020},
  volume  = {75},
  number  = {4},
  pages   = {2179--2220},
  doi     = {10.1111/jofi.12898}
}

@article{tao2013optimal,
  author  = {Tao, Minjing and Wang, Yazhen and Zhou, Harrison H.},
  title   = {Optimal Sparse Volatility Matrix Estimation for High-Dimensional {I}t\^{o} Processes With Measurement Errors},
  journal = {The Annals of Statistics},
  year    = {2013},
  volume  = {41},
  number  = {4},
  pages   = {1816--1864},
  doi     = {10.1214/13-AOS1128}
}

@article{tsai2010constrained,
  author  = {Tsai, Henghsiu and Tsay, Ruey S.},
  title   = {Constrained Factor Models},
  journal = {Journal of the American Statistical Association},
  year    = {2010},
  volume  = {105},
  number  = {492},
  pages   = {1593--1605},
  doi     = {10.1198/jasa.2010.tm09123}
}

@unpublished{zhang2026hierarchical,
  author = {Zhang, Jun and Wu, Yongqiang and Pu, Dan and Lan, Wei and Feng, Guanhao},
  title  = {A Hierarchical Group Factor Model With Characteristic-Driven Global and Local Factors},
  year   = {2026},
  note   = {{arXiv}:2611.19412}
}

@article{zheng2011estimation,
  author  = {Zheng, Xinghua and Li, Yingying},
  title   = {On the Estimation of Integrated Covariance Matrices of High Dimensional Diffusion Processes},
  journal = {The Annals of Statistics},
  year    = {2011},
  volume  = {39},
  number  = {6},
  pages   = {3121--3151},
  doi     = {10.1214/11-AOS939}
}

@article{zou2022inference,
  author  = {Zou, Tao and Lan, Wei and Li, Runze and Tsai, Chih-Ling},
  title   = {Inference on Covariance-Mean Regression},
  journal = {Journal of Econometrics},
  year    = {2022},
  volume  = {230},
  number  = {2},
  pages   = {318--338},
  doi     = {10.1016/j.jeconom.2021.05.004}
}
}

\clearpage

\begin{center}
{\Large\bfseries Supplementary Material for
``High-Frequency Integrated Covariance Estimation with Weak Factors and Characteristics Tensor Time Series''}

\vspace{1.2em}
{\normalsize Liyuan Cui \quad Guanhao Feng \quad Yuefeng Han \quad Jiayan Li}
\end{center}
\vspace{1.5em}

\appendix
\setcounter{figure}{0}\setcounter{table}{0}
\renewcommand{\thefigure}{\thesection.\arabic{figure}}
\renewcommand{\thetable}{\thesection.\arabic{table}}
\renewcommand{\theequation}{\thesection.\arabic{equation}}\setcounter{equation}{0}
\makeatletter\@addtoreset{figure}{section}\@addtoreset{table}{section}\@addtoreset{equation}{section}\makeatother
\renewcommand{\thepage}{S-\arabic{page}}
\setcounter{page}{1}

The Supplementary Material is organized as follows.
Appendix~\ref{app: tuning} discusses parameter selection and implementation details.
Appendix~\ref{app:tensor-algorithms} presents the algorithms for tensor time series grouping.
Appendix~\ref{app:additional-results} reports additional simulations on group recovery, varying group-factor strengths, within-group loading heterogeneity, and nonorthogonal loadings, together with empirical results under alternative factor-number criteria.
Appendix~\ref{app:empirical-characteristics} describes the data processing and lists the characteristics used in the empirical analysis.
Appendix~\ref{app:proof-exact-recovery} provides the proof of Proposition~\ref{prop:exact-recovery}, while Appendix~\ref{app:proof} collects the preliminary lemmas and proofs of the main results.
Appendix~\ref{app:gpca-tsr} presents the algorithm and theoretical results for GPCA with TSR reconstruction.

\paragraph{Additional notation.}
For scalars $a$ and $b$, let $a\vee b=\max\{a,b\}$. For positive sequences $a_n$ and $b_n$, we write $a_n\lesssim b_n$ if $a_n\le C b_n$ for a constant $C>0$, and $a_n\gtrsim b_n$ if $b_n\lesssim a_n$. For a positive integer $m$, let $[m]=\{1,\ldots,m\}$. For a matrix $A$, $\|A\|_1$ and $\|A\|_\infty$ denote the maximum absolute column and row sums. Let $A=U\Lambda V^\top$ denote its singular value decomposition, with $U_r$ containing the $r$ leading left singular vectors, and let $\sigma_j(A)$ denote its $j$th largest singular value. We define $\operatorname{LSVD}_r(A)=U_r$, where $U_r^\top U_r=I_r$.

\section{Parameter Selection and Implementation Details}
\label{app: tuning}

\subsection{Factor and Group Numbers}\label{app:factor-number}
Let $\widehat{\Sigma}$ denote the high-frequency covariance estimator of a $J$-dimensional return panel. We adapt the AX factor-number criterion of \citet{ait2017using} and its extension to noisy, asynchronous prices by \citet{DaiLuXiu2019}:
\begin{align*}
\widehat{r}
& = \bigg[\operatorname*{argmin}_{r_{\min}+1\leq j\leq r_{\max}} \bigg(J^{-1} \lambda_j(\widehat{\Sigma}) + j g(n_{\delta},J)\bigg)\bigg] - 1, \\
g(n_{\delta},J)
& = \mu \operatorname{median}\{\lambda_1(\widehat{\Sigma}),\ldots,\lambda_J(\widehat{\Sigma})\} \bigg((n_{\delta}^{-1} \log J)^{1/2} + J^{-1} \varsigma_J\bigg)^{\kappa},
\qquad 0<\kappa<1,
\end{align*}
where $\varsigma_J$ is the sparsity level in Assumption~\ref{asmp:sparsity}, $n_{\delta}$ is the effective sample size defined in Section~\ref{sec:algorithms}, $\mu$ is a tuning constant, and $r_{\min}$ and $r_{\max}$ are lower and upper bounds. In the noiseless design, we replace $n_\delta^{-1/2}$ by $n^{-1/2}$. We set $\kappa=1/2$ and replace the unknown $\varsigma_J$ by $10$ in the implementation.

We apply this criterion to the full return panel for PCA\_AX and separately to the group and residual return panels for GPCA and GPCA-TSR. We use $J=m_1$ and $\mu=0.025$ in the group step. For the full and residual panels, we use $J=p_1$ and $\mu=0.07$ in the simulations and the empirical application. We set $r_{\min}=0$ for the residual panel and $r_{\min}=1$ otherwise. We take $r_{\max}=20$ for $J>20$ and $r_{\max}=J+1$ otherwise, appending $\lambda_{J+1}=0$ in the latter case.

Alternatively, one may use an eigenvalue ratio based on lagged autocovariances \citep{lam2012factor}, singular-value-based methods for large sample auto-covariance matrices \citep{li2017identifying}, or the perturbed eigenvalue-ratio (ERP) criterion of \citet{pelger2019large} for high-frequency returns:
\begin{align*}
\widehat{r}_{\text{ERP}}
= \max \bigg\{ 1 \leq j \leq \min(r_{\max}, J - 1) :
\frac{\lambda_j(\widehat{\Sigma}) + a_J}
{\lambda_{j+1}(\widehat{\Sigma}) + a_J} > c_{\text{ERP}} \bigg\},
\end{align*}
where $a_J > 0$ is a perturbation parameter and $c_{\text{ERP}} > 1$ is a threshold. Following \citet{pelger2019large}, we set $c_{\text{ERP}} = 1.2$ and 
$a_J^{\text{ERP1}} =\sqrt{J} \cdot \operatorname{median}\{\lambda_1(\widehat{\Sigma}),\ldots,\lambda_J(\widehat{\Sigma})\}  $
and $ a_J^{\text{ERP2}} = \log J \cdot \operatorname{median}\{\lambda_1(\widehat{\Sigma}),\ldots,\lambda_J(\widehat{\Sigma})\} $.
Appendix~\ref{app:empirical-erp} reports how many factors each criterion selects on average, and Figure~\ref{fig:sp100-erp} compares portfolio performance.

For the characteristics tensor time series, we select $(m_1,m_2)\in\{3,\ldots,6\}^2$ each month by minimizing the block-model BIC of \citet{han2022exact} adapted to daily block means.

\subsection{Thresholding}

Motivated by the sparsity-based grid search of \citet{DaiLuXiu2019}, we apply a general thresholding rule (such as hard, soft, or SCAD thresholding) in \eqref{eq:threshold}, increasing $\lambda_n$ over a grid to select the smallest value such that each row of $\widehat{\bGamma}^S$ has at most a prespecified number of nonzero entries, including the diagonal. In the simulations and the empirical analysis, we use SCAD thresholding with shape parameter $3.7$ and search over $[10^{-4},1]$ with at most $10$ nonzero entries per row for all factor-based estimators.

Alternatively, $\lambda_n$ can be selected by a validation criterion. \citet{cai2011adaptive} use split-sample covariance loss for independent observations, while \citet{fan2018robust} minimize the one-day-ahead squared Frobenius prediction error of the sparse covariance estimator under stationarity of the daily sparse covariance matrices.

\subsection{Jump Truncation}

We use a volatility-scaled cutoff for jump truncation \citep{pelger2020systematic,ait2025continuous}. For asset $a$ on day $b$, a synchronized return $\Delta_i^n Y_a^{\star}$ is set to zero if
$$
|\Delta_i^n Y_a^{\star}|
> 3 (t_{a, N_a(t_i)} - t_{a, N_a(t_{i-1})})^{0.47}
\bigg(\widehat{\mathrm{RV}}_{a,b} \widehat{\mathrm{TOD}}_{a,i}\bigg)^{1/2},
$$
where $\widehat{\mathrm{RV}}_{a,b}$ is the annualized daily realized variance, and $\widehat{\mathrm{TOD}}_{a,i}$ is the estimated time-of-day variance. In this paper, we set the truncation exponent and multiplier at $0.47$ and $3$ following \citet{ait2025continuous}.

\FloatBarrier
\section{Algorithms}\label{app:tensor-algorithms}
Algorithms~\ref{alg:TIPUP}--\ref{alg:TTLloyd} give the tensor time series grouping procedure used in Step~1 of GPCA (Algorithm~\ref{alg:GPCA}). TTSC (Algorithm~\ref{alg:TTSC}) uses the iTIPUP procedure of \citet{han2024tensor} with lag zero (Algorithm~\ref{alg:TIPUP}) for the subspace projection, and TTLloyd (Algorithm~\ref{alg:TTLloyd}) uses the nearest-neighbor step in Algorithm~\ref{NNS}.

\begin{algorithm}[ht!]
\caption{Iterative Time Series Inner-Product Unfolding Procedure (iTIPUP)}\label{alg:TIPUP}
\KwIn{ Tensor time series $\cX_s \in \mathbb{R}^{p_1 \times \cdots \times p_d } $, for $s = 1,\cdots,T_x$, group numbers $(m_1, \cdots,m_d)$, maximum iteration number $K_{\max}$, tolerance parameter $\epsilon>0$.}
\KwOut{Orthogonal matrices $ \hbU_i = \hbU_i^{(k)}, i = 1,\cdots,d$.}
Define $\bX_{(i),s} = \mat_i(\cX_s)$. Compute $\hbU_i^{(0)} = {\rm LSVD}_{m_i} (T_x^{-1} \sum_{s=1}^{T_x} \bX_{(i),s} \bX_{(i),s}^\top)$, for all $i = 1,\cdots,d$.

\For{iterations $k = 1$ \KwTo $K_{\max}$}{

\For{$ i = 1$ \KwTo $d$}{
Define $\bX_{(i),s}^{(k)} = \mat_i( \cX_s \times _{j=1}^{i-1} \hbU_j^{(k)\top} \times _{j=i+1}^d \hbU_{j}^{(k-1)\top}).$
Compute $\hbU_i^{(k)} = {\rm LSVD}_{m_i} (T_x^{-1} \sum_{s=1}^{T_x} \bX_{(i),s}^{(k)} \bX_{(i),s}^{(k)\top}) $.
}
\textbf{break if} $\max_{1\le i\le d} \| \hbU_i^{(k)} \hbU_i^{(k)\top} - \hbU_i^{(k-1)} \hbU_i^{(k-1)\top} \|^2 \leq \epsilon $.
}
\end{algorithm}

\begin{algorithm}[ht!]
\caption{Tensor Time-Series Spectral Clustering (TTSC)}\label{alg:TTSC}
\KwIn{Tensor $\cX \in \mathbb{R}^{p_1 \times \cdots \times p_d \times T_x}$, group numbers $m_1,\cdots, m_d$, relaxation parameter $C_{sc}>1$.}
\KwOut{Membership matrices $\widehat{M}_1^{(0)}, \cdots, \widehat{M}_d^{(0)}$.
}
Apply iTIPUP (Algorithm~\ref{alg:TIPUP}) to $\cX$ to obtain the orthogonal matrices $\hbU_1, \cdots, \hbU_d$.

Calculate $$
\hbZ_i = \hbU_i \hbU_i^{\top} \mat_i(\cX \times _{j\neq i}^{d} \hbU_j^{\top} ) \in \R^{p_i\times m_{-i} T_x}. $$
\For{$i = 1$ \KwTo $d$}{
Find $ g_i^{(0)} \in [m_i]^{p_i}$ and centroids $ \widehat{s}_1, \ldots, \widehat{s}_{m_i} $ such that
$$
\sum_{j=1}^{p_i} \| ( \hbZ_i )_{j:}^\top - \widehat{s}_{(g_i^{(0)})_j} \|_2^2 \leq C_{sc} \min_{\substack{s_1, \ldots, s_{m_i} \\ g_i \in [m_i]^{p_i}}} \sum_{j=1}^{p_i} \| ( \hbZ_i )_{j:}^\top - s_{( g_i)_j} \|_2^2.
$$
}
Construct membership matrix $\widehat{M}_i^{(0)}$ according to $g_i^{ (0)} \in [m_i]^{p_i}$ for all $i = 1,\cdots,d$.
\end{algorithm}

\begin{algorithm}[ht!]
\caption{Nearest Neighbor Searching}
\label{NNS}
\KwIn{ Matrix $\hbZ_i^{(k)} $, centroid matrix $\hbC_i^{(k)} $. }
\KwOut{Membership matrix $\widehat{M}_i^{(k)}$. 
}
\BlankLine
\For{ j = 1 \KwTo $p_i$ }{Calculate
$
(g_i^{(k)})_j = \arg \min_{a\in [m_i]} \| ( \hbZ_i^{(k)} )_{j:} - ( \hbC_i^{(k)} )_{a:} \|_2^2.
$
}
Construct $\widehat{M}^{(k)}_i$ based on $g_i^{(k)} $ by setting $(\widehat{M}_i^{(k)})_{j,a} = 1$ if and only if $(g_i^{(k)})_j = a$.
\end{algorithm}

\begin{algorithm}[ht!]
\caption{Tensor Time-Series Lloyd Algorithm (TTLloyd)}\label{alg:TTLloyd}
\KwIn{ Tensor $\cX \in \mathbb{R}^{p_1 \times \cdots\times p_d \times T_x} $, initial estimates of the membership matrices $\widehat{M}_1^{(0)},\cdots, \widehat{M}_d^{(0)}$,  maximum iteration number $K_{\max}$.}
\KwOut{Membership matrices $\widehat{M}_i = \widehat{M}_i^{(k)}$, $i = 1,\cdots,d$.
}
\For{  $k = 1 $ \KwTo $K_{\max}$}{Compute the mode-$i$ group-averaging operator $\widehat{P}_i^{(k-1)} = (\widehat{M}_i^{(k-1)\top} \widehat{M}_i^{(k-1)} )^{-1} \widehat{M}_i^{(k-1)\top}$, and let $\widehat{\bW}_i^{(k-1)}$ be the left singular matrix containing the normalized columns of $\widehat{M}_i^{(k-1)}$, $i = 1,\cdots,d$.

Compute $\widehat{\cC}_i^{(k)} = \cX \times _i \widehat{P}_i^{(k-1)} \times _{j\neq i}^d \widehat{\bW}_j^{(k-1)\top}$, $i = 1,\cdots,d$.

\For{$i = 1$ \KwTo $d$}{
Calculate
$\hbC_i^{(k)} = \mat_i(\widehat{\cC}_i^{(k)}), \
\hbZ_i^{(k)} = \mat_i(\cX \times _{j=1}^{i-1} \hbW_j^{(k-1)\top} \times _{j=i+1}^d \hbW_j^{(k-1)\top}).$

Apply Algorithm \ref{NNS} $(\hbZ_i^{(k)}, \hbC_i^{(k)})$ to get $\widehat{M}_i^{(k)}$.
}
}
\end{algorithm}

\section{Additional Results}\label{app:additional-results}

We first examine group recovery and the estimation of group loadings and covariances. We then allow for nonorthogonal loadings. The last subsection reports the empirical results under alternative factor-number criteria.

\subsection{Tensor Time-Series Grouping} \label{app:simulation-clustering}

In this subsection, we examine how the length of the characteristics tensor time series and the signal strength affect the accuracy of group membership recovery.

\begin{figure}[ht!]
    \centering
    \caption{Clustering error rates}
    \includegraphics[width=0.9\linewidth]{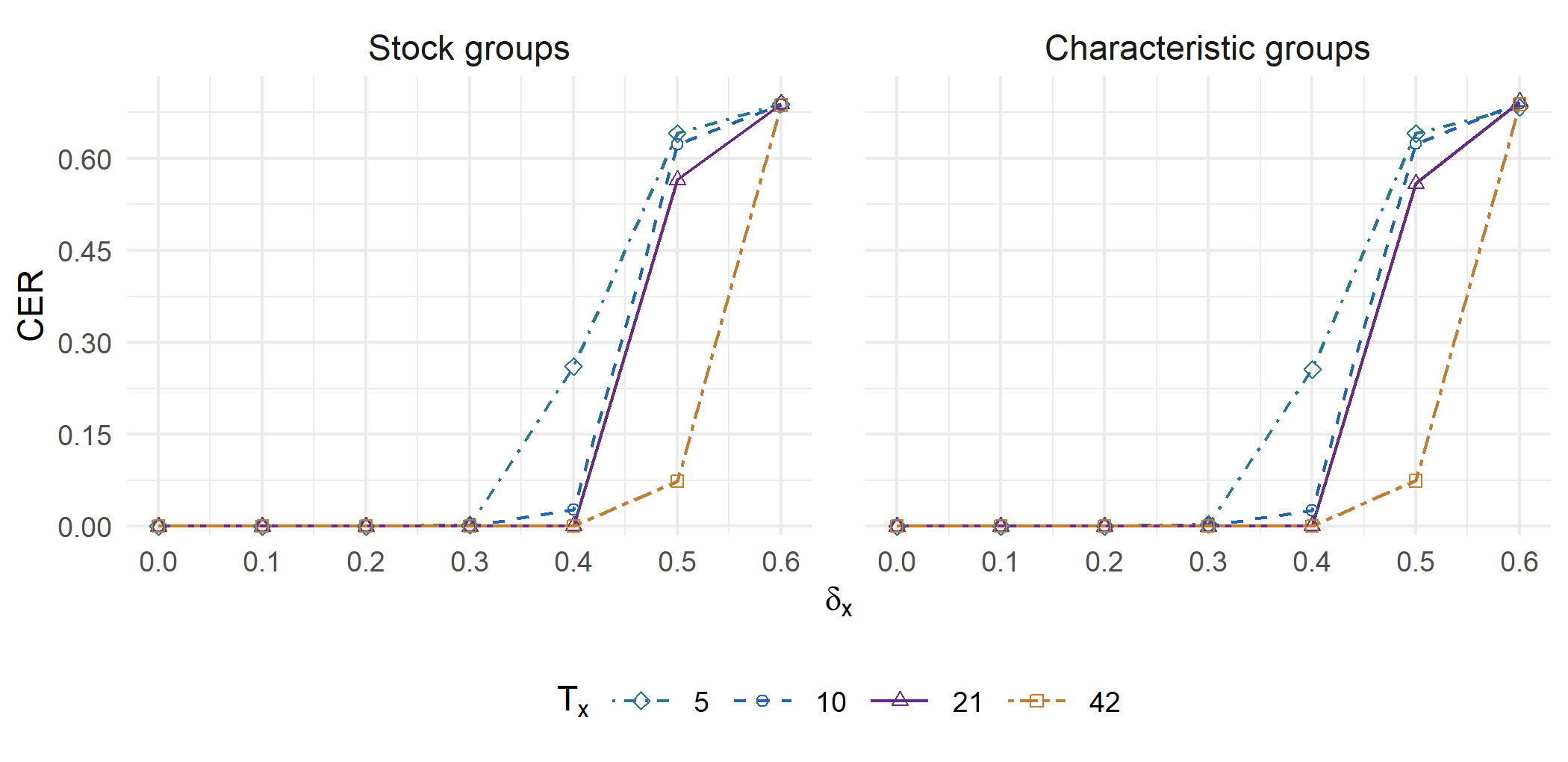}

    \label{fig:clustering-cer}
    \par\smallskip\noindent
    \begin{minipage}{\textwidth}\footnotesize\onehalfspacing
    \textbf{\underline{Notes}:} The panels show the mean clustering error rate (CER) for 100 assets (left) and 100 characteristics (right) over 100 replications, with five groups in each panel. The curves differ in sample length $T_x$. A larger $\delta_x$ indicates a weaker signal. A CER of zero means that all groups are recovered up to relabeling.
    \end{minipage}
\end{figure}

We generate the characteristics tensor time series as
$$
\cX
= \cC \times_1 M_1 \times_2 M_2 + \cE,
$$
where $\cC \in \mathbb{R}^{m_1 \times m_2 \times T_x}$ and $M_j \in \mathbb{R}^{p_j \times m_j}$ for $j = 1,2$. The raw core and noise tensors have mutually independent $N(0,1)$ entries. We set $p_1 = p_2 = 100$ and $m_1 = m_2 = 5$, allowing unequal group sizes. The core is rescaled so that the minimum distance between distinct rows of its two cross-sectional mode unfoldings equals
$$
\Delta_x(T_x)
= \bigg((T_0 + p_1) (p_1 p_2)^{-\delta_x}\bigg)^{1/2} \bigg(\frac{T_x}{T_0}\bigg)^{1/2}, \qquad T_0 = 21.
$$
We consider $T_x \in \{5,10,21,42\}$ and $\delta_x \in \{0,0.1,\ldots,0.6\}$. The calibration keeps $\Delta_x^2(T_x)/T_x$ fixed across sample lengths and agrees with the design of Section~\ref{sec:simulation-baseline} at $T_x = 21$. We estimate memberships by TTSC initialization followed by TTLloyd updates (Algorithms~\ref{alg:TTSC} and~\ref{alg:TTLloyd}).

Figure~\ref{fig:clustering-cer} shows that our algorithms achieve exact recovery of both modes for $T_x = 5,10$ when $\delta_x \leq 0.3$, and for $T_x = 21,42$ when $\delta_x \leq 0.4$. Thus, exact recovery is possible even with a short characteristic sample. A longer sample allows recovery under weaker signals: at $\delta_x = 0.4$, the clustering error rate is zero for $T_x = 21$ and $42$ but not for $T_x = 5$ and $10$. This is already a weak-signal setting, with squared core separation only about $2.5\%$ of that at $\delta_x = 0$ for the same $T_x$.

\subsection{Varying Group-Factor Strength} \label{app:simulation-vartheta}

We examine how group-factor strength affects the estimation of both $B^G$ and $\bL^G$ under homogeneous group loadings. We use the design in Section~\ref{sec:simulation-group} with $\alpha_{P_1} = 1$, and vary $\vartheta_1$ from $0$ to $0.9$ in increments of $0.1$. Because the absolute magnitude $\|\bL^G\|_{\MAX} \asymp_p p_1^{-\vartheta_1}$ shrinks as $\vartheta_1$ increases, we also report an aligned asset-level loading error alongside $\|\widehat{\bL}^G - \bL^G\|_{\MAX}$. Let $E^{\bar{G}} = w_n \bar{\bG} \bar{\bG}^\top$ and $\widehat{E}^{\bar{G}} = w_n \widehat{\bar{\bG}} \widehat{\bar{\bG}}^\top$, so that each estimator satisfies $\widehat{\bL}^G = \widehat{B}^G \widehat{E}^{\bar{G}} (\widehat{B}^G)^\top$, and define
\begin{align*}
\widehat{R}
= \arg\min_{R^\top R = I_{r_G}}
\Big\| (\widehat{E}^{\bar{G}})^{-1/2} \widehat{\bar{\bG}} - R (E^{\bar{G}})^{-1/2} \bar{\bG} \Big\|_F,
\qquad
\widehat{B}^G_{\mathrm{aligned}}
= \widehat{B}^G (\widehat{E}^{\bar{G}})^{1/2} \widehat{R} (E^{\bar{G}})^{-1/2}.
\end{align*}
By construction, $\widehat{B}^G_{\mathrm{aligned}}$ is invariant to invertible rescalings or rotations of $(\widehat{B}^G, \widehat{\bar{\bG}})$, preserves the true factor-strength scale of $B^G$, and satisfies $\widehat{B}^G_{\mathrm{aligned}} E^{\bar{G}} (\widehat{B}^G_{\mathrm{aligned}})^\top = \widehat{\bL}^G$.

\begin{figure}[!htb]
    \centering
    \caption{Estimation under varying group-factor strength}
    \label{fig:vartheta}
    \includegraphics[width=\linewidth]{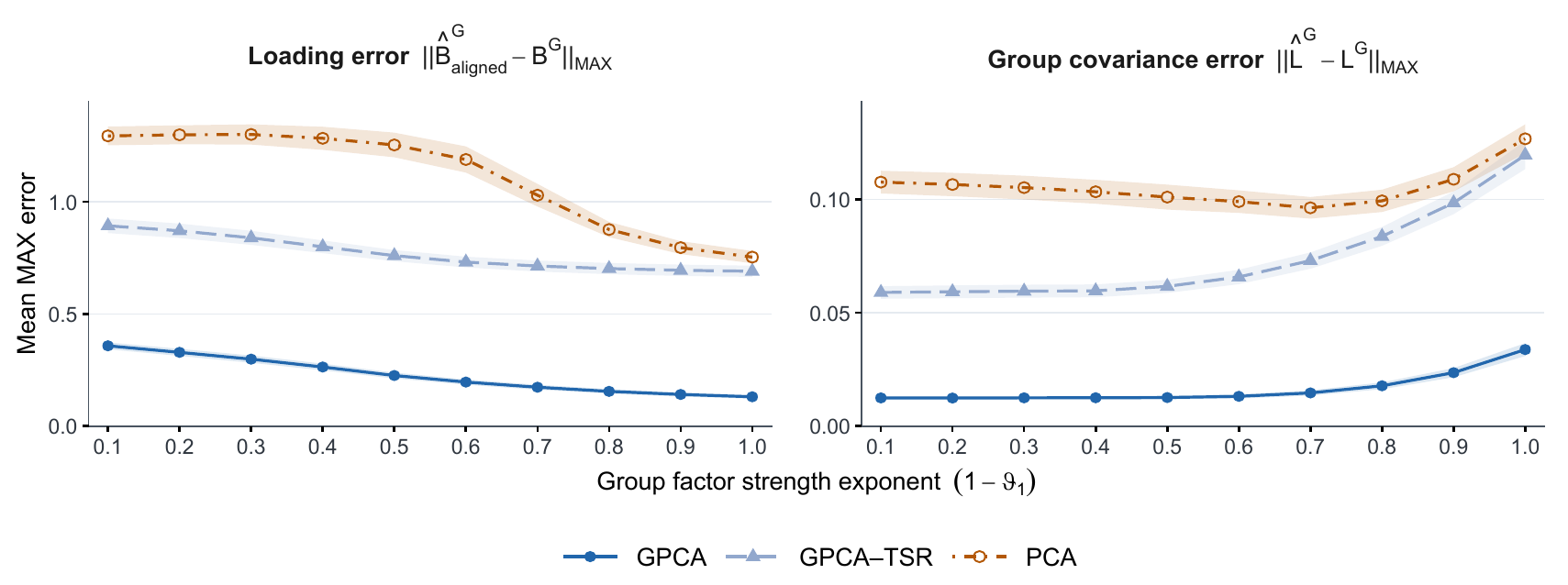}
    \par\smallskip\noindent
    \begin{minipage}{\textwidth}\footnotesize\onehalfspacing
    \textbf{\underline{Notes}:}  Larger $1-\vartheta_1$ indicates stronger group factors. The left and right panels report the means of $\| \widehat{B}^G_{\mathrm{aligned}} - B^G \|_{\MAX}$ and $\| \widehat{\bL}^G - \bL^G \|_{\MAX}$, respectively, over 100 replications. Shaded areas indicate pointwise 95\% Monte Carlo confidence intervals for the means.
    \end{minipage}
\end{figure}

Figure~\ref{fig:vartheta} shows that GPCA has the smallest loading and covariance errors across all factor strengths. The loading errors of all three estimators increase as the group factors weaken, most sharply for direct PCA.
The decline in the absolute covariance error as the factors weaken reflects the smaller magnitude of $\bL^G$, since $\| \bL^G \|_{\MAX} \asymp_p p_1^{-\vartheta_1}$ in this design. Both GPCA and GPCA-TSR maintain a wider margin over direct PCA as $\vartheta_1$ increases: at $\vartheta_1 = 0.9$, the covariance error is $0.012$ for GPCA and $0.059$ for GPCA-TSR, compared with $0.108$ for direct PCA.

\subsection{Within-Group Loading Heterogeneity Under Strong Factors} \label{app:simulation-hetero}

To complement the weak-factor results in Section~\ref{sec:simulation-group}, we repeat the within-group heterogeneity experiment with strong group factors ($\vartheta_1 = 0$), varying $\alpha_{P_1}$ from $0.30$ to $1$ in increments of $0.05$.

\begin{figure}[!htb]
    \centering
    \caption{Group covariance estimation under within-group loading heterogeneity ($\vartheta_1 = 0$)}
    \label{fig:heterogeneity-00}
    \includegraphics[width=0.68\linewidth]{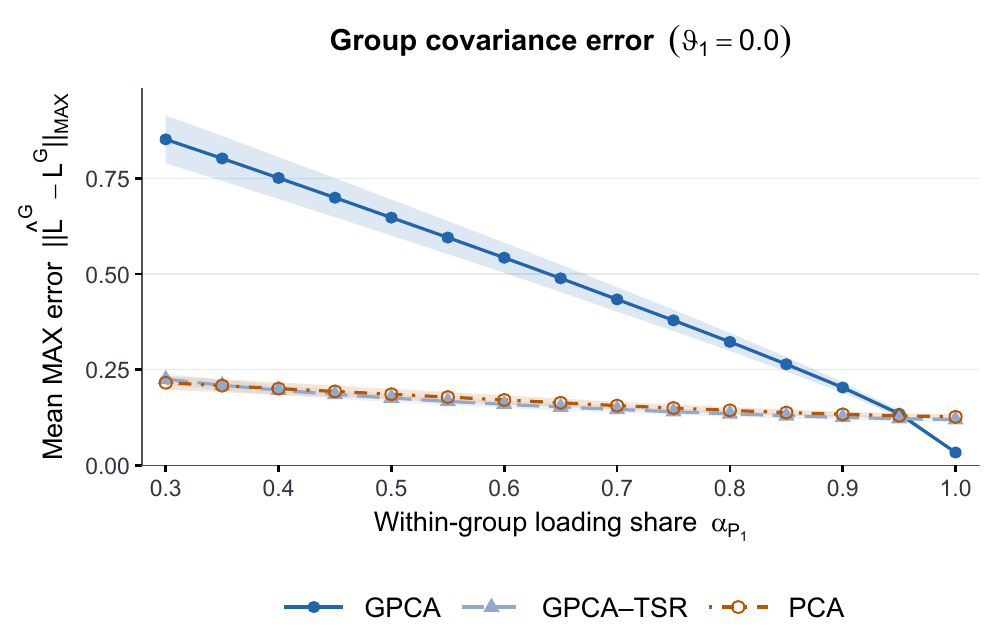}
    \par\smallskip\noindent
    \begin{minipage}{\textwidth}\footnotesize\onehalfspacing
    \textbf{\underline{Notes}:} The curves report the mean of $\| \widehat{\bL}^G - \bL^G \|_{\MAX}$ over 100 replications. Shaded areas indicate pointwise 95\% Monte Carlo confidence intervals for the means.
    \end{minipage}
\end{figure}

Figure~\ref{fig:heterogeneity-00} shows that GPCA still achieves the smallest covariance error when $\alpha_{P_1} = 1$, but its misspecification bias grows rapidly once $\alpha_{P_1}$ drops below $1$. Because the factors are strong, direct PCA already estimates the factor space accurately, so GPCA-TSR and direct PCA exhibit similar covariance errors across $\alpha_{P_1}$.

\subsection{Covariance and Factor-Space Estimation Under Nonorthogonal Loadings} \label{app:simulation-Non-orthogonal}

In this subsection, we consider one mixed factor $f_t^{\mathrm{mix}}$, one global factor $H_t$, and three group factors. The mixed-factor loading $\beta^{\mathrm{mix}}$ is drawn from $\mathrm{Uniform}(0.25,1.75)$ without projection onto the orthogonal complement of $M_1$ and multiplied by $0.8$, so that $M_1^\top\beta^{\mathrm{mix}}\ne 0$. The global loading $\beta^H$ is drawn from $N(0,0.5^2)$, projected onto the orthogonal complement of the column space of $M_1$, and multiplied by $1.2$. For the group loadings $\beta^G$, we first project the Gaussian draws onto the orthogonal complement of the vector of group means of the mixed-factor loading. After equalizing the singular values and rescaling as in Section~\ref{sec:simulation-baseline}, we multiply all three columns by $0.9$. All other settings, including the dimensions, latent processes, characteristics tensor time series, and observation schemes, follow Section~\ref{sec:simulation-baseline}. We additionally report Oracle\_TSR, which applies GPCA-TSR (Algorithm~\ref{alg:gpca-tsr}) with the true groups and factor numbers. Oracle and Oracle\_TSR both use the true groups and four group-step factors, with two and one residual factors, respectively.

\begin{table}[ht!]
\centering
\caption{Covariance estimation errors under nonorthogonal loadings}
\label{tab:cov-error-nonorth}

\begin{adjustbox}{max width=0.95\textwidth}
\begin{tabular}{lccccccc}
\toprule
& \multicolumn{4}{c}{Feasible estimators}
& \multicolumn{3}{c}{Infeasible} \\
\cmidrule(lr){2-5} \cmidrule(lr){6-8}
Metric & GPCA & GPCA-TSR & PCA\_AX & PCA\_G
& PCA\_INF & Oracle & Oracle\_TSR \\
\midrule
\multicolumn{8}{l}{\textit{Panel A: Noiseless}} \\

$\|\widehat\Sigma - \Sigma\|_{\MAX}$
& 0.04 (0.01) & \textbf{0.03} (0.01)
& 0.05 (0.02) & 0.06 (0.02)
& 0.04 (0.01) & 0.04 (0.01) & 0.03 (0.01) \\

$\|\widehat\Sigma - \Sigma\|$
& 0.50 (0.12) & \textbf{0.46} (0.12)
& 0.80 (0.41) & 0.66 (0.34)
& 0.46 (0.13) & 0.50 (0.12) & 0.46 (0.12) \\

$\|\widehat\Sigma - \Sigma\|_F / \sqrt{p_1}$
& 0.08 (0.01) & \textbf{0.07} (0.01)
& 0.13 (0.07) & 0.11 (0.04)
& 0.08 (0.01) & 0.08 (0.01) & 0.07 (0.01) \\

$\|\widehat{\bL} - \bL\|_{\MAX}$
& \textbf{0.04} (0.01) & \textbf{0.04} (0.01)
& 0.07 (0.04) & 0.10 (0.03)
& 0.04 (0.01) & 0.04 (0.01) & 0.04 (0.01) \\

$\|\widehat{\bL} - \bL\|$
& 0.54 (0.13) & \textbf{0.49} (0.13)
& 0.85 (0.43) & 0.71 (0.34)
& 0.50 (0.13) & 0.54 (0.13) & 0.49 (0.13) \\

$\|\widehat{\bL} - \bL\|_F / \sqrt{p_1}$
& \textbf{0.07} (0.01) & \textbf{0.07} (0.01)
& 0.13 (0.07) & 0.11 (0.04)
& 0.07 (0.01) & 0.07 (0.01) & 0.07 (0.01) \\

$\|\widehat{\bGamma}^S - \bGamma\|_{\MAX}$
& \textbf{0.04} (0.00) & \textbf{0.04} (0.00)
& 0.07 (0.04) & 0.10 (0.04)
& 0.04 (0.01) & 0.04 (0.00) & 0.04 (0.00) \\

$\|\widehat{\bGamma}^S - \bGamma\|$
& 0.10 (0.01) & \textbf{0.09} (0.01)
& 0.12 (0.04) & 0.21 (0.07)
& 0.10 (0.01) & 0.10 (0.01) & 0.09 (0.01) \\

$\|\widehat{\bGamma}^S - \bGamma\|_F / \sqrt{p_1}$
& \textbf{0.03} (0.00) & \textbf{0.03} (0.00)
& 0.05 (0.02) & 0.05 (0.01)
& 0.03 (0.00) & 0.03 (0.00) & 0.03 (0.00) \\

\midrule
\multicolumn{8}{l}{\textit{Panel B: Noise + asy}} \\

$\|\widehat\Sigma - \Sigma\|_{\MAX}$
& 0.16 (0.04) & \textbf{0.15} (0.04)
& 0.17 (0.04) & 0.16 (0.04)
& 0.16 (0.04) & 0.15 (0.04) & 0.15 (0.04) \\

$\|\widehat\Sigma - \Sigma\|$
& 2.58 (0.71) & \textbf{2.10} (0.68)
& 2.25 (0.62) & 2.17 (0.66)
& 2.13 (0.68) & 2.21 (0.67) & 2.09 (0.68) \\

$\|\widehat\Sigma - \Sigma\|_F / \sqrt{p_1}$
& 0.33 (0.06) & \textbf{0.30} (0.05)
& 0.35 (0.05) & 0.33 (0.05)
& 0.32 (0.05) & 0.29 (0.05) & 0.30 (0.05) \\

$\|\widehat{\bL} - \bL\|_{\MAX}$
& 0.17 (0.05) & \textbf{0.16} (0.05)
& 0.17 (0.04) & 0.17 (0.05)
& 0.17 (0.05) & 0.15 (0.05) & 0.16 (0.05) \\

$\|\widehat{\bL} - \bL\|$
& 2.61 (0.71) & \textbf{2.12} (0.70)
& 2.28 (0.63) & 2.19 (0.67)
& 2.16 (0.70) & 2.24 (0.69) & 2.12 (0.70) \\

$\|\widehat{\bL} - \bL\|_F / \sqrt{p_1}$
& 0.33 (0.06) & \textbf{0.30} (0.05)
& 0.35 (0.05) & 0.32 (0.05)
& 0.32 (0.05) & 0.29 (0.05) & 0.30 (0.05) \\

$\|\widehat{\bGamma}^S - \bGamma\|_{\MAX}$
& 0.08 (0.02) & \textbf{0.07} (0.01)
& 0.14 (0.04) & 0.09 (0.02)
& 0.08 (0.01) & 0.07 (0.01) & 0.07 (0.01) \\

$\|\widehat{\bGamma}^S - \bGamma\|$
& \textbf{0.15} (0.01) & 0.16 (0.01)
& 0.19 (0.04) & 0.16 (0.02)
& 0.16 (0.01) & 0.15 (0.01) & 0.16 (0.01) \\

$\|\widehat{\bGamma}^S - \bGamma\|_F / \sqrt{p_1}$
& 0.07 (0.00) & \textbf{0.06} (0.00)
& 0.08 (0.01) & 0.07 (0.00)
& 0.07 (0.00) & 0.06 (0.00) & 0.06 (0.00) \\

\bottomrule
\end{tabular}
\end{adjustbox}

\par\smallskip\noindent
\begin{minipage}{\textwidth}\footnotesize\onehalfspacing
\textbf{\underline{Notes}:} GPCA-TSR estimates asset-level loadings by time series regression. Oracle\_TSR uses the same reconstruction with the true groups and factor counts. Entries are means over 100 replications (standard deviations in parentheses). Bold marks the lowest mean error among feasible estimators.
\end{minipage}
\end{table}

Table~\ref{tab:cov-error-nonorth} shows that GPCA-TSR reduces the spectral-norm covariance error relative to GPCA from $0.50$ to $0.46$ in the noiseless design and from $2.58$ to $2.10$ under noisy asynchronous observations. In the latter design, GPCA-TSR is close to Oracle\_TSR and more accurate than the return-based benchmarks. The MAX-norm errors of GPCA and GPCA-TSR are close.

\begin{table}[ht!]
\centering
\caption{In-sample and out-of-sample fit under nonorthogonal loadings}
\label{tab:r2-nonorth}

\begin{adjustbox}{max width=0.8\textwidth}
\begin{tabular}{lcccccccc}
\toprule
& \multicolumn{4}{c}{In-sample} & \multicolumn{4}{c}{Out-of-sample} \\
\cmidrule(lr){2-5} \cmidrule(lr){6-9}
& \multicolumn{2}{c}{Noiseless} & \multicolumn{2}{c}{Noise + asy}
& \multicolumn{2}{c}{Noiseless} & \multicolumn{2}{c}{Noise + asy} \\
\cmidrule(lr){2-3} \cmidrule(lr){4-5}
\cmidrule(lr){6-7} \cmidrule(lr){8-9}
Method
& $R_Y^2$ & $R_C^2$ & $R_Y^2$ & $R_C^2$
& $R_Y^2$ & $R_C^2$ & $R_Y^2$ & $R_C^2$ \\
\midrule

GPCA
& \textbf{0.476} & 0.912 & 0.463 & \textbf{0.840}
& \textbf{0.472} & 0.911 & \textbf{0.434} & \textbf{0.845} \\
& (0.027) & (0.011) & (0.062) & (0.045)
& (0.042) & (0.016) & (0.054) & (0.051) \\

GPCA-TSR
& 0.470 & \textbf{0.919} & \textbf{0.500} & 0.823
& 0.465 & \textbf{0.921} & 0.426 & 0.841 \\
& (0.028) & (0.010) & (0.039) & (0.032)
& (0.043) & (0.014) & (0.047) & (0.033) \\

PCA\_AX
& 0.401 & 0.800 & 0.351 & 0.648
& 0.395 & 0.796 & 0.301 & 0.624 \\
& (0.099) & (0.159) & (0.086) & (0.106)
& (0.109) & (0.169) & (0.079) & (0.127) \\

PCA\_G
& 0.473 & 0.846 & 0.469 & 0.748
& 0.469 & 0.845 & 0.408 & 0.764 \\
& (0.053) & (0.041) & (0.060) & (0.064)
& (0.064) & (0.047) & (0.059) & (0.071) \\

\midrule

PCA\_INF
& 0.471 & 0.921 & 0.508 & 0.783
& 0.465 & 0.920 & 0.418 & 0.818 \\
& (0.027) & (0.010) & (0.037) & (0.040)
& (0.043) & (0.015) & (0.045) & (0.033) \\

Oracle
& 0.476 & 0.912 & 0.487 & 0.851
& 0.472 & 0.911 & 0.450 & 0.869 \\
& (0.027) & (0.011) & (0.038) & (0.032)
& (0.042) & (0.016) & (0.044) & (0.026) \\

Oracle\_TSR
& 0.470 & 0.919 & 0.501 & 0.824
& 0.465 & 0.921 & 0.427 & 0.843 \\
& (0.028) & (0.010) & (0.038) & (0.030)
& (0.043) & (0.014) & (0.045) & (0.028) \\

\bottomrule
\end{tabular}
\end{adjustbox}

\par\smallskip\noindent
\begin{minipage}{\textwidth}\footnotesize\onehalfspacing
\textbf{\underline{Notes}:} For TSR, see Table~\ref{tab:cov-error-nonorth}. $R_Y^2$ measures fit to observed returns and $R_C^2$ fit to their true common component. We use the first 21 trading days for estimation and the next 21 for out-of-sample evaluation. Entries are means over 100 replications (standard deviations in parentheses). Bold marks the highest mean $R^2$ among feasible estimators.
\end{minipage}
\end{table}

In Table~\ref{tab:r2-nonorth}, GPCA-TSR closely tracks Oracle\_TSR and outperforms both the feasible return-based methods (PCA\_AX and PCA\_G) and the infeasible PCA\_INF benchmark out of sample under noisy asynchronous observations, with $R_C^2 = 0.841$ versus $0.818$ for PCA\_INF and $0.624$ for PCA\_AX. Relative to GPCA, TSR raises in-sample $R_Y^2$ from $0.463$ to $0.500$, while GPCA retains a higher out-of-sample $R_C^2$ ($0.845$ versus $0.841$). The same pattern appears between the two oracle benchmarks, where Oracle attains a higher out-of-sample $R_C^2$ ($0.869$ versus $0.843$) whereas Oracle\_TSR achieves a lower spectral covariance error ($2.09$ versus $2.21$).

GPCA remains competitive in $R^2$ because its group PCA step captures the group-projected mixed component $M_1 P_1 \beta^{\mathrm{mix}} f_t^{\mathrm{mix}}$ while its residual PCA step can also absorb the remaining component $Q_{1,\perp}\beta^{\mathrm{mix}} f_t^{\mathrm{mix}}$ in the orthogonal complement of the group space. Since $R^2$ depends on the combined estimated loading space rather than on separating the mixed and group components, it does not penalize GPCA for splitting the mixed factor between the two steps. Retaining the group-loading restriction then reduces estimation variance, at the cost of a misspecification bias in noisy covariance estimation. Together, Tables~\ref{tab:cov-error-nonorth} and~\ref{tab:r2-nonorth} illustrate the bias--variance trade-off discussed after Theorem~\ref{thm:group-first-tsr}.

\subsection{Empirical Study under Alternative Factor-Number Criteria}
\label{app:empirical-erp}

In this subsection, we use the two perturbed eigenvalue-ratio criteria of \citet{pelger2019large}, ERP1 and ERP2, described in Appendix~\ref{app:factor-number}, to select the number of factors for direct PCA.

\begin{figure}[ht!]
    \centering
    \caption{Out-of-sample portfolio performance with alternative factor-number criteria}
    \label{fig:sp100-erp}
    \includegraphics[width=0.9\linewidth]{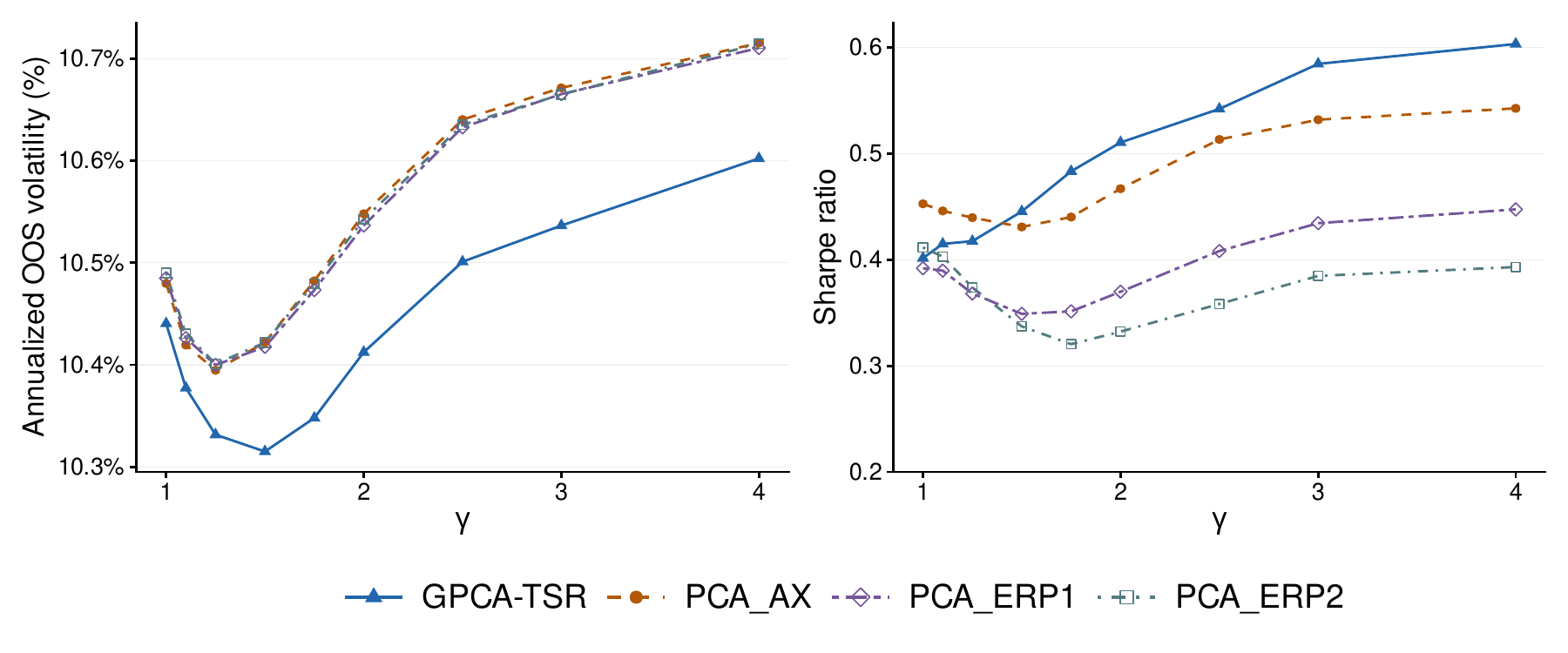}
    \par\smallskip\noindent
    \begin{minipage}{\textwidth}\footnotesize\onehalfspacing
    \textbf{\underline{Notes}:} The panels show annualized out-of-sample volatility in percent (left) and annualized Sharpe ratios based on daily returns (right). 
    \end{minipage}
\end{figure}

ERP1 and ERP2 select $3.43$ and $4.22$ factors on average, respectively, compared with $2.86$ for AX. Although retaining more factors than PCA\_AX, PCA\_ERP1 and PCA\_ERP2 yield similar out-of-sample volatility and lower Sharpe ratios. As shown in Figure~\ref{fig:sp100-erp}, GPCA-TSR continues to achieve the lowest volatility across all gross-exposure bounds.

\section{Empirical Data Processing and Characteristics}\label{app:empirical-characteristics}
\subsection{Intraday Data Construction and Portfolio Evaluation}

We identify S\&P~100 constituents at the beginning of each month. Adapting the liquidity screen of \citet{DaiLuXiu2019}, we require at least one valid quote on every full trading day and exclude up to the bottom $5\%$ of stocks by five-minute quote coverage, retaining ties across the cutoff and stocks with complete coverage. We retain stocks with CRSP share codes 10 or 11 that satisfy these criteria in both the estimation and holding months. This screen uses ex post quote availability. Stocks are matched to the Trade and Quote (TAQ) database using the ticker valid on each trading date.

We construct five-minute prices from the NBBOM and CQM quote files in WRDS TAQ, following the screening and merging procedures of \citet{holden2014liquidity}. Prices are measured by the midpoint of the best bid and ask using the last valid quote within each five-minute interval between 9:30 a.m. and 4:00 p.m. Overnight returns and shortened trading days are excluded. We synchronize the observations within each trading day using refresh-time sampling and apply the volatility-scaled truncation rule in Appendix~\ref{app: tuning} to remove jumps \citep[e.g.,][]{pelger2020systematic,ait2025continuous}. For covariance estimation, we pre-average the jump-truncated returns with $\theta=0.5$ and $\delta=0.1$ to mitigate microstructure noise.

For out-of-sample evaluation, we compute annualized portfolio volatility from synchronized, jump-truncated five-minute portfolio returns without pre-averaging. Following \citet{fleming2003economic}, we compute daily portfolio Sharpe ratios. We pool all out-of-sample days and annualize both measures using 252 trading days.

\newpage
\subsection{Daily Characteristics Used in the Empirical Study}

Table~\ref{tab:empirical-characteristics} lists the 70 daily trading characteristics from WRDS used in Section~\ref{sec:empirical}. Each characteristic is rank-normalized across stocks on each trading day before forming the characteristics tensor $\cX$.

\begin{table}[!ht]
\centering
\caption{Daily trading characteristics}
\label{tab:empirical-characteristics}
\footnotesize
\singlespacing
\setlength{\tabcolsep}{3pt}
\renewcommand{\arraystretch}{0.85}
\begin{tabular*}{\linewidth}{@{\extracolsep{\fill}} >{\enspace}l *{2}{>{\ttfamily\fontsize{8.5}{10.2}\selectfont}l} @{}}
\toprule
\multicolumn{1}{@{}l}{Characteristic} & \multicolumn{2}{l@{}}{WRDS variables} \\
\midrule
\multicolumn{3}{@{}l}{\textit{Volatility} (7)} \\
Trade price and quote midpoint & ivol\_t & ivol\_q \\
Variance ratios at five horizons & \multicolumn{2}{l@{}}{\ttfamily\fontsize{8.5}{10.2}\selectfont var\_ratio1, var\_ratio2, var\_ratio3, var\_ratio4, var\_ratio5} \\
\addlinespace[3pt]
\multicolumn{3}{@{}l}{\textit{Spreads} (12)} \\
Time-weighted quoted spread & quotedspread\_dollar\_tw & quotedspread\_percent\_tw \\
Average effective spread & effectivespread\_dollar\_ave & effectivespread\_percent\_ave \\
Dollar-weighted effective spread & effectivespread\_dollar\_dw & effectivespread\_percent\_dw \\
Average realized spread & dollarrealizedspread\_lr\_ave & percentrealizedspread\_lr\_ave \\
Share-weighted realized spread & dollarrealizedspread\_lr\_sw & percentrealizedspread\_lr\_sw \\
Dollar-weighted realized spread & dollarrealizedspread\_lr\_dw & percentrealizedspread\_lr\_dw \\
\addlinespace[3pt]
\multicolumn{3}{@{}l}{\textit{Price impact and depth} (10)} \\
Average price impact & dollarpriceimpact\_lr\_ave & percentpriceimpact\_lr\_ave \\
Share-weighted price impact & dollarpriceimpact\_lr\_sw & percentpriceimpact\_lr\_sw \\
Dollar-weighted price impact & dollarpriceimpact\_lr\_dw & percentpriceimpact\_lr\_dw \\
Time-weighted depth in dollars & bestbiddepth\_dollar\_tw & bestofrdepth\_dollar\_tw \\
Time-weighted depth in shares & bestbiddepth\_share\_tw & bestofrdepth\_share\_tw \\
\addlinespace[3pt]
\multicolumn{3}{@{}l}{\textit{Trading activity and order flow} (26)} \\
Number of trades & total\_trade & total\_n\_trades\_m \\
Share volume & total\_vol & total\_vol\_m \\
Dollar volume & total\_dv\_lr & \\
Trades outside the NBBO & n\_outside\_nbbo\_trade & \\
Odd-lot volume & oddlot\_vol & \\
Intermarket sweep order volume & iso\_vol & \\
Signed square-root dollar volume & tsignsqrtdvol1 & tsignsqrtdvol2 \\
Buy--sell ratios (volume, count) & bs\_ratio\_vol & bs\_ratio\_num \\
Trade count by classification & total\_trade\_tick & total\_trade\_wrds \\
Share volume by classification & total\_vol\_tick & total\_vol\_wrds \\
Dollar volume by classification & total\_dv\_tick & total\_dv\_wrds \\
Buyer-initiated share volume & buyvol\_tick & buyvol\_wrds \\
Seller-initiated share volume & sellvol\_tick & sellvol\_wrds \\
Buyer-initiated dollar volume & buy\_dv\_tick & buy\_dv\_wrds \\
Seller-initiated dollar volume & sell\_dv\_tick & sell\_dv\_wrds \\
\addlinespace[3pt]
\multicolumn{3}{@{}l}{\textit{Retail and institutional trades} (15)} \\
Retail trade count and volume & \multicolumn{2}{l@{}}{\ttfamily\fontsize{8.5}{10.2}\selectfont total\_trade\_retail, total\_vol\_retail, total\_dv\_retail} \\
Retail buy and sell volume & buyvol\_retail & sellvol\_retail \\
Institutional trades (\$20k) & \multicolumn{2}{l@{}}{\ttfamily\fontsize{8.5}{10.2}\selectfont total\_trade\_inst20k, total\_vol\_inst20k, total\_dv\_inst20k} \\
Institutional buy/sell (\$20k) & buyvol\_inst20k & sellvol\_inst20k \\
Institutional trades (\$50k) & \multicolumn{2}{l@{}}{\ttfamily\fontsize{8.5}{10.2}\selectfont total\_trade\_inst50k, total\_vol\_inst50k, total\_dv\_inst50k} \\
Institutional buy/sell (\$50k) & buyvol\_inst50k & sellvol\_inst50k \\
\bottomrule
\end{tabular*}
\par\smallskip\noindent
\begin{minipage}{\textwidth}\footnotesize\onehalfspacing
\textbf{\underline{Notes}:} In the variable names, NBBO denotes the national best bid and offer, \texttt{lr} denotes the Lee--Ready classification, \texttt{tick} and \texttt{wrds} denote the tick-rule and WRDS trade-direction classifications, and \texttt{tw}, \texttt{ave}, \texttt{sw}, and \texttt{dw} denote time-weighted, simple, share-weighted, and dollar-weighted averages, respectively. The final block follows the WRDS retail and institutional (\texttt{inst20k}, \texttt{inst50k}) trade categories.
\end{minipage}
\end{table}

\section{Proof of Proposition~\ref{prop:exact-recovery}}
\begin{proof}[\bf Proof of Proposition~\ref{prop:exact-recovery}]\label{app:proof-exact-recovery}
Our model $\cX_s = \cC_s \times _{j=1}^{d} M_j + \cE_s$ is the tensor-only specialization of \citet{cui2026estimation} with $r_j = m_j$ and $A_j = I_{m_j}$ in their notation. The identity loadings satisfy their loading-strength and row-separation conditions. The entrywise sub-Gaussian bound in Assumption~\ref{asmp:subgaussian} coincides with the tensor-noise bound in their Assumption~1.

We next show that, under Assumption~\ref{asmp:separation}, the separation conditions required by Theorem~3 of \citet{cui2026estimation} are satisfied with probability tending to one.

Define
\begin{align*}
\Theta_x = T_x^{-1} \sum_{s=1}^{T_x} \vec(\cC_s) \vec(\cC_s)^\top.
\end{align*}
By the concentration bound in the proof of Theorem~5 of \citet{cui2026estimation},
\begin{align*}
\| \Theta_x - \E \Theta_x \|
= O_p \bigg( \sqrt{\frac{m_* + \log T_x}{T_x}} + \frac{(m_* + \log T_x)^{1/\gamma^{*}}}{T_x} \bigg)
= o_p(1).
\end{align*}
By Assumption~\ref{asmp:factor}, $\lambda_{\min} (\E \Theta_x) \ge c_3$. On the event $\| \Theta_x - \E \Theta_x \| \le c_3/2$, which has probability tending to one, we have, for every $v \in \mathbb{R}^{m_*}$,
\begin{align*}
\bigg| v^\top (\Theta_x - \E \Theta_x) v \bigg|
\le \| \Theta_x - \E \Theta_x \| \| v \|_2^2
\le \frac{1}{2} v^\top \E \Theta_x v.
\end{align*}
Thus, the sample and population quadratic forms are uniformly comparable.

Let $\Delta_{j,x}^2$ denote the minimum squared distance between distinct noiseless mode-$j$ group centroids, after expansion by the membership matrices in the remaining modes and stacking over time. On the same event,
\begin{align}
\Delta_{j,x}^2
& \asymp \frac{p_{-j}}{m_{-j}} \min_{a\ne b} \sum_{s=1}^{T_x}
\| \text{mat}_j(\cC_s)_{a:}-\text{mat}_j(\cC_s)_{b:} \|_2^2 \notag\\
& \asymp T_x \frac{p_{-j}}{m_{-j}} \min_{a\ne b} \E
\| \text{mat}_j(\cC_s)_{a:}-\text{mat}_j(\cC_s)_{b:} \|_2^2 \notag\\
& = T_x (\Delta_j^{(\mathcal{X})})^2 \frac{p_{-j}}{m_{-j}},
\qquad j
= 1,\ldots,d.
\label{eq:proof-separation-equivalence}
\end{align}
The first comparison follows from the balanced-group condition in Assumption~\ref{asmp:clusters}; the second applies the uniform quadratic-form comparison to each core-row contrast before taking the minimum.
By Assumption~\ref{asmp:separation} and \eqref{eq:proof-separation-equivalence}, we have, for $j = 1,\ldots,d$,
\begin{align*}
\Delta_{j,x}^2
\gg \sigma_x^2 \frac{\bar{m} m_* T_x + \bar{p} \bar{m}^2 m_j}{p_j},
\qquad
\Delta_{j,x}^2
\ge C' \sigma_x^2 \log \bar{p},
\end{align*}
where $C'>0$ is a sufficiently large constant. Following the TTSC initialization argument in \citet{han2022exact} and \citet{cui2026estimation} with each mode-$j$ denominator $p_j \Delta_{j,x}^2$, the first inequality implies that the mode-$j$ initial misclassification rate is $o_p(m_j^{-1})$ for all $j = 1,\ldots,d$. By the TTLloyd refinement argument in the proof of Theorem~3 of \citet{cui2026estimation}, the second inequality then implies exact recovery after $K_{\max} \ge C \log \bar{p}$ iterations. Therefore, there exists a permutation matrix $\Phi_1$ such that
\begin{align}
\P( \widehat{M}_1
= M_1 \Phi_1 ) \longrightarrow 1.
\end{align}

\end{proof}

\section{Proofs of the Main Results}\label{app:proof}

Throughout this section, we assume the conditions of Proposition~\ref{prop:exact-recovery} hold, so $\P(\widehat{M}_1 = M_1 \Phi_1) \to 1$ for some permutation matrix $\Phi_1$. Suppressing the permutation matrix $\Phi_1$ for notational convenience, we have $\widehat{M}_1 = M_1$ with probability tending to one, so we carry out the proofs below treating $M_1$ as known.

Recall $w_n = \frac{n}{n - k_n + 2} \frac{1}{\psi_2 k_n T}$ and $\bar{\bZ}^{\star} = \bar{\bY}^{\star} - M_1 \beta^G \bar{\bG} - \beta^H \bar{\bH}$. Let $P_1 = (M_1^{\top} M_1)^{-1} M_1^{\top}$ and $\widetilde{\bar{\bZ}}^{\star} = P_1 \bar{\bZ}^{\star}$ with entries $\widetilde{\bar{Z}}_{li}^{\star} = P_{1,l} \bar{Z}_i^{\star}$. Since $M_1^\top \beta^H = 0$, we have $P_1 \bar{\bY}^{\star} = \beta^G \bar{\bG} + \widetilde{\bar{\bZ}}^{\star}$. For notational brevity in Appendices~\ref{app:proof}--\ref{app:gpca-tsr}, define $\widetilde{\varsigma}_p = \frac{m_1 \varsigma_p}{p_1}$.  
Under Assumption~\ref{asmp:sparsity}, $\E(\Psi_\sigma^2) \leq C$ implies $\Psi_\sigma = O_p(1)$, so $\max_{1 \leq i \leq p_1} \sum_{j=1}^{p_1} |\bGamma_{ij}|^q = O_p(\varsigma_p)$, $\sup_{0 \leq t \leq T} \|\gamma_t \gamma_t^\top\| = O_p(\varsigma_p)$, and, together with Assumption~\ref{asmp:bounded}, $\|\bGamma\| \leq \|\bGamma\|_\infty = O_p(\varsigma_p)$.

By a standard localization argument \citep[Section~5]{jacod2009microstructure}, we may assume without loss of generality that $V_t \leq C_V$ and $\|\gamma_t \gamma_t^\top\| \leq C_V \varsigma_p$ on $[0,T]$ for a constant $C_V < \infty$ independent of $p_1$ and $n$.

\subsection{Preliminary Lemmas}
\begin{lemma} \label{lemma1: gpca pre-avg bias}
Suppose that $n_{\delta}^{-\frac{1}{2}} \sqrt{\log p_1} = o(1)$. Under Assumptions \ref{asmp:bounded}--\ref{asmp:micro-noise}, we have
\begin{align*}
(i) & \max_{\substack{1\leq k,l\leq r_G}} \bigg| w_n \sum_{i=0}^{n-k_n+1} \bar{G}_i^{k} \bar{G}_i^{l} - T^{-1} \int_0^T e^G_{t,kl} \text{d} t \bigg|
= O_p( n_{\delta}^{-\frac{1}{2}} \sqrt{\log p_1} 
) \\
(ii) & \max_{\substack{1\leq k\leq r_G\\1\leq l\leq m_1}} \Bigg|w_n \sum_{i=0}^{n-k_n+1} \bar{G}_{i}^k \widetilde{\bar{Z}}_{li}^{\star} \Bigg|
= O_p \Big(n_\delta^{-\frac{1}{2}} \sqrt{\log p_1} (\widetilde{\varsigma}_p^{\frac{1}{2}} \wedge 1) \Big) \\
(iii) & \max_{\substack{1\leq k,l\leq m_1}} \bigg| w_n \sum_{i=0}^{n-k_n+1} \widetilde{\bar{Z}}_{ki}^{\star} \widetilde{\bar{Z}}_{li}^{\star}- T^{-1} \int_0^T P_{1,k} \gamma_t \gamma_t^\top P_{1,l}^{\top} \text{d} t \bigg|
= O_p\Big( n_{\delta}^{-\frac{1}{2}} \sqrt{\log p_1} (\widetilde{\varsigma}_p \wedge 1) \Big)
\end{align*}
\end{lemma}

\begin{proof}[\bf Proof of Lemma \ref{lemma1: gpca pre-avg bias}]
For each asset $a \in \{1,\ldots,p_1\}$ and refresh step $i \in \{0,\ldots,n\}$, denote its retained observation time by $t_{a,i}^o = t_{a, N_a(t_i)}$ (so $t_{a,0}^o = 0$ and $t_{a,i}^o \in (t_{i-1}, t_i]$ for $i \geq 1$). Define $\Delta_i^{\text{asy}} = (Y_{a, t_{a,i}^o} - Y_{a, t_i})_{a=1}^{p_1}$, and write $u_i = (u_{a, t_{a,i}^o})_{a=1}^{p_1}$, and $v_i = (v_{a, t_{a,i}^o})_{a=1}^{p_1}$, so that $\varepsilon_i = u_i + v_i$ and $Z_i^\star = Z_{t_i} + \varepsilon_i + \Delta_i^{\text{asy}}$. Let $\Delta_n = \max\{\max_{1 \leq i \leq n}(t_i - t_{i-1}),\, T - t_n\}$. By Assumption~\ref{asmp:sampling}, $\Delta_n \leq C_\Delta T/n$, and since the observation times are independent of $(G, H, Z)$ and the underlying noise processes, we treat them as deterministic throughout the proof. 

Define the pre-averaging kernel
\begin{align*}
K_{i,n}(s)
= \sum_{j=1}^{k_n-1} K\bigg(\frac{j}{k_n}\bigg) \mathbf{1}_{(t_{i+j-1}, t_{i+j}]}(s),
\qquad i = 0, \ldots, n - k_n + 1.
\end{align*}

\noindent\textbf{(i)} Write $\bar{G}_i^k = \bar{G}_{k,i}^* + \bar{G}_{k,i}^{\text{drift}}$, where $\bar{G}_{k,i}^* = \int_0^T K_{i,n}(s)(\eta_s^G\,\text{d}W_s^G)_k$ and $\bar{G}_{k,i}^{\text{drift}} = \int_0^T K_{i,n}(s) g_{k,s}\,\text{d}s$.
For the martingale part, we have
\begin{align*}
& w_n \sum_{i=0}^{n-k_n+1} \bar{G}_{k,i}^* \bar{G}_{l,i}^*
- T^{-1} \int_0^T e^G_{s,kl}\,\text{d}s \\
= & w_n \sum_{i=0}^{n-k_n+1} \zeta_{i,kl}^G
+ \bigg( w_n \sum_{i=0}^{n-k_n+1} \int_0^T K_{i,n}^2(s) e^G_{s,kl}\,\text{d}s
- T^{-1} \int_0^T e^G_{s,kl}\,\text{d}s \bigg),
\end{align*}
where $\zeta_{i,kl}^G = \bar{G}_{k,i}^* \bar{G}_{l,i}^* - \int_0^T K_{i,n}^2(s) e^G_{s,kl}\,\text{d}s$.

\noindent\textbf{Step 1:} By It\^{o}'s formula, $\E[\zeta_{i,kl}^G \mid \cF_{t_i}] = 0$. Since
\begin{align*}
\int_{t_i}^{t_{i+k_n-1}} K_{i,n}^2(s) e^G_{s,kk}\,\text{d}s
\leq C (t_{i+k_n-1} - t_i)
\leq C \frac{k_n}{n},
\end{align*}
the exponential martingale inequality implies $\P(|\bar{G}_{k,i}^*| > \mu \mid \cF_{t_i}) \leq 2\exp(-c \mu^2 n/k_n)$ for all $\mu > 0$. Since $|\bar{G}_{k,i}^* \bar{G}_{l,i}^*| \leq \frac{1}{2}((\bar{G}_{k,i}^*)^2 + (\bar{G}_{l,i}^*)^2)$ and $|\int_0^T K_{i,n}^2(s) e^G_{s,kl}\,\text{d}s| \leq C k_n/n$, $\zeta_{i,kl}^G$ has conditional sub-exponential tails at scale $k_n/n$:
\begin{align*}
\P\big(|\zeta_{i,kl}^G| > \mu \mid \cF_{t_i}\big)
\leq C_1 \exp\bigg(-c \frac{n}{k_n} \mu\bigg),
\qquad \forall \mu > 0.
\end{align*}

Split the sum into $k_n$ sums over non-overlapping windows:
\begin{align*}
w_n \sum_{i=0}^{n-k_n+1} \zeta_{i,kl}^G
= \frac{1}{k_n} \sum_{i_0=0}^{k_n-1} \bigg( k_n w_n \sum_{j=0}^{J_{i_0}-1} \zeta_{k_n j + i_0, kl}^G \bigg),
\end{align*}
where $J_{i_0} = \lfloor (n - k_n + 1 - i_0)/k_n \rfloor + 1 \leq C n/k_n$. Since $\E[\zeta_{i,kl}^G \mid \cF_{t_i}] = 0$ and $k_n w_n = O(1)$, the conditional sub-exponential tail above implies $\E[\exp(s k_n w_n \zeta_{i,kl}^G) \mid \cF_{t_i}] \leq \exp(C_0 (k_n/n)^2 s^2)$ for $|s| \leq c_0 n/k_n$. For each fixed $i_0$, since the windows $(t_{k_n j + i_0}, t_{k_n(j+1)+i_0-1}]$ are disjoint, we have 
\begin{align*}
\E\bigg[\exp\bigg(s k_n w_n \sum_{j=0}^{J_{i_0}-1} \zeta_{k_n j + i_0, kl}^G\bigg)\bigg]
\leq \exp\bigg(C_2 \frac{k_n}{n} s^2\bigg),
\qquad |s| \leq c_0 \frac{n}{k_n}.
\end{align*}
By Jensen's inequality, $\E[\exp(s w_n \sum_{i=0}^{n-k_n+1} \zeta_{i,kl}^G)] \leq \exp(C_2 (k_n/n) s^2)$ for $|s| \leq c_0 n/k_n$. Applying Markov's inequality, for every $\mu > 0$, we have,
\begin{align}
\P\bigg(\bigg| w_n \sum_{i=0}^{n-k_n+1} \zeta_{i,kl}^G \bigg| > \mu\bigg)
\leq 2 \exp\bigg(-c \frac{n}{k_n} (\mu^2 \wedge \mu)\bigg).
\label{supp:lem1-G-tail}
\end{align}

\noindent\textbf{Step 2:} Since $\sum_{i=0}^{n-k_n+1} K_{i,n}^2(s) = \sum_{j=1}^{k_n-1} K(j/k_n)^2 \mathbf{1}_{(t_{j-1}, t_{n-k_n+1+j}]}(s)$, we have
\begin{align*}
& w_n \sum_{i=0}^{n-k_n+1} \int_0^T K_{i,n}^2(s) e^G_{s,kl}\,\text{d}s - T^{-1} \int_0^T e^G_{s,kl}\,\text{d}s \\
= & \bigg[ w_n \sum_{j=1}^{k_n-1} K\Big(\frac{j}{k_n}\Big)^2 - T^{-1} \bigg] \int_0^T e^G_{s,kl}\,\text{d}s \\
& - w_n \sum_{j=1}^{k_n-1} K\Big(\frac{j}{k_n}\Big)^2 \bigg( \int_0^{t_{j-1}} e^G_{s,kl}\,\text{d}s + \int_{t_{n-k_n+1+j}}^T e^G_{s,kl}\,\text{d}s \bigg) \\
= & \, D_{k,l}(1) + D_{k,l}(2).
\end{align*}
For $D_{k,l}(1)$, since $K$ is piecewise continuously differentiable with $\psi_2 = \int_0^1 K^2(s)\,\text{d}s$, we have $|k_n^{-1} \sum_{j=1}^{k_n-1} K(j/k_n)^2 - \psi_2| \leq C k_n^{-1}$. Combined with $n/(n - k_n + 2) = 1 + O(k_n/n)$ and $|e^G_{s,kl}| \leq C_V$, this implies $|D_{k,l}(1)| \leq C(k_n^{-1} + k_n/n)$.

For $D_{k,l}(2)$, using $|e^G_{s,kl}| \leq C_V$, $t_{j-1} \leq (j-1)\Delta_n$, and $T - t_{n-k_n+1+j} \leq (k_n - j)\Delta_n$, we obtain
\begin{align*}
|D_{k,l}(2)|
\leq C \frac{1}{k_n} \sum_{j=1}^{k_n-1} K\Big(\frac{j}{k_n}\Big)^2 \big[(j-1)\Delta_n + (k_n - j)\Delta_n\big]
\leq C \frac{k_n}{n}.
\end{align*}
Thus $|D_{k,l}(1) + D_{k,l}(2)| \leq C(k_n^{-1} + k_n/n) = o(n_\delta^{-\frac{1}{2}})$.

\noindent Since $(k_n/n)\log p_1=o(1)$, choosing $\mu=C_0\sqrt{(k_n/n)\log p_1}$ in \eqref{supp:lem1-G-tail}, we have
\begin{align*}
\max_{1 \leq k,l \leq r_G} \bigg| w_n \sum_{i=0}^{n-k_n+1} \bar{G}_{k,i}^* \bar{G}_{l,i}^* - T^{-1} \int_0^T e^G_{t,kl}\,\text{d}t \bigg|
&= O_p\Big(\sqrt{(k_n/n)\log p_1} + k_n^{-1} + k_n/n\Big) \\
&= O_p\big(n_\delta^{-\frac{1}{2}}\sqrt{\log p_1}\big).
\end{align*}
In particular, $\max_{1 \leq k \leq r_G} w_n \sum_{i=0}^{n-k_n+1} (\bar{G}_{k,i}^*)^2 = O_p(1)$.\par\filbreak

\noindent\textbf{For the drift terms,} $|g_{k,s}| \leq C_V$ implies $|\bar{G}_{k,i}^{\text{drift}}| \leq C k_n/n$, and $\max_k w_n \sum_{i=0}^{n-k_n+1} (\bar{G}_{k,i}^{\text{drift}})^2 \leq C k_n/n$. By the Cauchy--Schwarz inequality,
\begin{align*}
\max_{1 \leq k,l \leq r_G} \bigg| w_n \sum_{i=0}^{n-k_n+1} \Big(\bar{G}_{k,i}^* \bar{G}_{l,i}^{\text{drift}} + \bar{G}_{k,i}^{\text{drift}} \bar{G}_{l,i}^* + \bar{G}_{k,i}^{\text{drift}} \bar{G}_{l,i}^{\text{drift}}\Big) \bigg|
= O_p\big(\sqrt{k_n/n}\big)
= O_p\big(n_\delta^{-\frac{1}{2}}\big).
\end{align*}
Combining these bounds, we have
\begin{align*}
\max_{1 \leq k,l \leq r_G} \bigg| w_n \sum_{i=0}^{n-k_n+1} \bar{G}_i^{k} \bar{G}_i^{l} - T^{-1} \int_0^T e^G_{t,kl}\,\text{d}t \bigg|
= O_p\big(n_{\delta}^{-\frac{1}{2}} \sqrt{\log p_1}\big),
\end{align*}
which also implies $\max_{1 \leq k \leq r_G} w_n \sum_{i=0}^{n-k_n+1} (\bar{G}_i^k)^2 = O_p(1)$.

\noindent\textbf{(ii)} Decompose the cross-product as
\begin{align*}
w_n \sum_{i=0}^{n-k_n+1} \bar{G}_i^k \widetilde{\bar{Z}}_{li}^{\star}
= & \, w_n \sum_{i=0}^{n-k_n+1} \bar{G}_i^k P_{1,l} \bar{Z}_i
+ w_n \sum_{i=0}^{n-k_n+1} \bar{G}_i^k \widetilde{\bar{\varepsilon}}_i^l 
+ w_n \sum_{i=0}^{n-k_n+1} \bar{G}_i^k P_{1,l} \bar{\Delta}_i^{\text{asy}},
\end{align*}
where $\bar{Z}_i$ and $\bar{\Delta}_i^{\text{asy}}$ are the pre-averaged vectors formed from $Z_{t_i}$ and $\Delta_i^{\text{asy}}$, respectively, and $\widetilde{\bar{\varepsilon}}_i^l = P_{1,l}\bar{\varepsilon}_i = \widetilde{\bar{u}}_i^l + \widetilde{\bar{v}}_i^l$. By Assumptions~\ref{asmp:bounded}, \ref{asmp:clusters}, and \ref{asmp:sparsity}, $\|P_{1,l}\|_1 = 1$ and $\|P_{1,l}\|_2^2 \leq C \frac{m_1}{p_1}$, so
\begin{align}
P_{1,l} \gamma_t \gamma_t^\top P_{1,l}^\top
\leq C_V \min\big\{ \|P_{1,l}\|_1^2,\; \varsigma_p \|P_{1,l}\|_2^2 \big\}
\leq C (\widetilde{\varsigma}_p \wedge 1).
\label{supp:lem1-sp}
\end{align}
Since $\varsigma_p \geq 1$ and $m_1 \leq p_1$, we also have $m_1/p_1 \leq \widetilde{\varsigma}_p \wedge 1$.

\noindent\textbf{For the first term} $w_n \sum_{i=0}^{n-k_n+1} \bar{G}_i^k P_{1,l}\bar{Z}_i$, split $\bar{G}_i^k P_{1,l}\bar{Z}_i = \bar{G}_{k,i}^* P_{1,l}\bar{Z}_i + \bar{G}_{k,i}^{\text{drift}} P_{1,l}\bar{Z}_i$. By Assumption~\ref{asmp:Orthogonal}, $[G_k^*, P_{1,l}Z]_s = 0$, so $\E[\bar{G}_{k,i}^* P_{1,l}\bar{Z}_i \mid \cF_{t_i}] = 0$. By \eqref{supp:lem1-sp},
\begin{align*}
\int_{t_i}^{t_{i+k_n-1}} K_{i,n}^2(s) P_{1,l}\gamma_s \gamma_s^\top P_{1,l}^\top\,\text{d}s
\leq C (\widetilde{\varsigma}_p \wedge 1) \frac{k_n}{n}.
\end{align*}

Applying the same argument as in \eqref{supp:lem1-G-tail}
to $(\widetilde{\varsigma}_p \wedge 1)^{-1/2} P_{1,l} \bar{Z}_i$ and taking a union bound over $k,l$, we have
\begin{align*}
\max_{1 \leq k \leq r_G,\, 1 \leq l \leq m_1}
\bigg| w_n \sum_{i=0}^{n-k_n+1}
\bar{G}_{k,i}^* P_{1,l}\bar{Z}_i \bigg|
= O_p\bigg(
(\widetilde{\varsigma}_p^{1/2} \wedge 1)
\sqrt{\frac{k_n}{n}\log p_1}
\bigg).
\end{align*}

Applying the same argument to $(P_{1,l}\bar{Z}_i)^2$, we have
\begin{align}
\max_{1 \leq l \leq m_1} w_n \sum_{i=0}^{n-k_n+1} (P_{1,l}\bar{Z}_i)^2
= O_p(\widetilde{\varsigma}_p \wedge 1).
\label{supp:lem1-Z-quad}
\end{align}
By the Cauchy--Schwarz inequality,
$$\max_{k,l} \bigg|w_n \sum_{i=0}^{n-k_n+1} \bar{G}_{k,i}^{\text{drift}} P_{1,l}\bar{Z}_i\bigg| = O_p\big(n_\delta^{-\frac{1}{2}} (\widetilde{\varsigma}_p^{\frac{1}{2}} \wedge 1)\big).$$

\noindent\textbf{For the second term} $w_n \sum_{i=0}^{n-k_n+1} \bar{G}_i^k \widetilde{\bar{\varepsilon}}_i^l = w_n \sum_{i=0}^{n-k_n+1} \bar{G}_i^k \widetilde{\bar{u}}_i^l + w_n \sum_{i=0}^{n-k_n+1} \bar{G}_i^k \widetilde{\bar{v}}_i^l$, summation by parts implies
\begin{align*}
\widetilde{\bar{u}}_i^l
= -\sum_{j=0}^{k_n-1} \Delta_j K \, P_{1,l} u_{i+j},
\qquad
\widetilde{\bar{v}}_i^l
= -\sum_{j=0}^{k_n-1} \Delta_j K \, P_{1,l} v_{i+j},
\end{align*}
where $\Delta_j K = K((j+1)/k_n) - K(j/k_n)$ satisfies $|\Delta_j K| \leq C k_n^{-1}$.
We first bound linear combinations of $(P_{1,l} u_j)_{j=0}^n$ and $(P_{1,l} v_j)_{j=0}^n$. For any $\cF_T$-measurable weights $c = (c_0, \ldots, c_n)^\top \in \R^{n+1}$, by Assumption~\ref{asmp:micro-noise}(1),
$$\sum_{j=0}^{n} c_j P_{1,l} u_j
= \sum_{a=1}^{p_1} (P_1)_{la} \sum_{j' \leq N_a(T)} \bigg(\sum_{\substack{0 \leq j \leq n,\, \ell \geq 0 \\ N_a(t_j)-\ell = j'}} c_j \rho_{a,\ell}(t_{a,j'})\bigg) \xi_{a, t_{a,j'}}.
$$

For each asset $a$, since $N_a(t_0) < \cdots < N_a(t_n)$ are distinct, by Minkowski's inequality,
\begin{align*}
\sum_{j' \leq N_a(T)} \bigg(\sum_{\substack{0 \leq j \leq n,\, \ell \geq 0 \\ N_a(t_j)-\ell = j'}} c_j \rho_{a,\ell}(t_{a,j'})\bigg)^2
\leq \bigg(\sum_{\ell=0}^{\infty} \sup_{t \leq T} |\rho_{a,\ell}(t)| \,\|c\|_2\bigg)^2
\leq C \|c\|_2^2.
\end{align*}
Since $\|P_{1,l}\|_2^2 \leq C m_1/p_1$, by Assumption~\ref{asmp:micro-noise}(1), we have
\begin{align}
\E\bigg[\exp\bigg(\sum_{j=0}^{n} c_j P_{1,l} u_j\bigg) \,\bigg|\, \cF_T\bigg]
& \leq \exp\bigg(\frac{\sigma_\xi^2}{2} \sum_{a=1}^{p_1} (P_1)_{la}^2 \sum_{j' \leq N_a(T)} \bigg(\sum_{\substack{0 \leq j \leq n,\, \ell \geq 0 \\ N_a(t_j)-\ell = j'}} c_j \rho_{a,\ell}(t_{a,j'})\bigg)^2\bigg) \nonumber \\
& \leq \exp\bigg(C \frac{m_1}{p_1}\frac{\|c\|_2^2}{2}\bigg).
\label{supp:lem1-u-mgf}
\end{align}

For any fixed $c \in \R^{n+1}$, by Assumption~\ref{asmp:micro-noise}(2),
\begin{align*}
\sum_{j=0}^{n} c_j P_{1,l} v_j
& = \sum_{a=1}^{p_1} (P_1)_{la} \sum_{j' \leq N_a(T)} \bigg(\sum_{\substack{0 \leq j \leq n,\, \ell \geq 0 \\ N_a(t_j) - \ell = j'}} c_j b_{a,\ell}(t_{a, j'-1})\bigg) \Delta_{a, j'}^{-1/4} \big(\widetilde{B}_{a, t_{a, j'}} - \widetilde{B}_{a, t_{a, j'-1}}\big) \\
& = \sum_{a=1}^{p_1} (P_1)_{la} \sum_{j' \leq N_a(T)} \int_{t_{a, j'-1}}^{t_{a, j'}} \bigg(\sum_{\substack{0 \leq j \leq n,\, \ell \geq 0 \\ N_a(t_j) - \ell = j'}} c_j b_{a,\ell}(t_{a, j'-1})\bigg) \Delta_{a, j'}^{-1/4}\,\text{d}\widetilde{B}_{a,s}.
\end{align*}
Each integrand is $\cF_{t_{a, j'-1}}$-measurable on $(t_{a, j'-1}, t_{a, j'}]$. By Assumption~\ref{asmp:sampling}, this sum is the terminal value of a continuous $\{\cF_t\}$-martingale. Under the refresh-time scheme, each interval $(t_{i-1}, t_i]$ contains at least one observation of asset $a$, so $\Delta_{a, j'} = t_{a, j'} - t_{a, j'-1} \leq 2\Delta_n$. Since $\{\widetilde{B}_a\}_{a=1}^{p_1}$ are independent and the intervals $(t_{a, j'-1}, t_{a, j'}]$ are disjoint across $j'$, its quadratic variation equals
\begin{align*}
& \sum_{a=1}^{p_1} (P_1)_{la}^2 \sum_{j' \leq N_a(T)} \int_{t_{a, j'-1}}^{t_{a, j'}} \bigg(\sum_{\substack{0 \leq j \leq n,\, \ell \geq 0 \\ N_a(t_j) - \ell = j'}} c_j b_{a,\ell}(t_{a, j'-1})\bigg)^2 \Delta_{a, j'}^{-\frac{1}{2}}\,\text{d}s \\
=& \sum_{a=1}^{p_1} (P_1)_{la}^2 \sum_{j' \leq N_a(T)} \bigg(\sum_{\substack{0 \leq j \leq n,\, \ell \geq 0 \\ N_a(t_j) - \ell = j'}} c_j b_{a,\ell}(t_{a, j'-1})\bigg)^2 \Delta_{a, j'}^{-\frac{1}{2}} \Delta_{a, j'} \\
\leq& (2\Delta_n)^{\frac{1}{2}} \sum_{a=1}^{p_1} (P_1)_{la}^2 \bigg(\sum_{\ell=0}^{\infty} \sup_{t \leq T} |b_{a,\ell}(t)| \,\|c\|_2\bigg)^2
\leq C n^{-\frac{1}{2}}\frac{m_1}{p_1}\|c\|_2^2,
\end{align*}
where the first inequality uses $\Delta_{a, j'}^{-\frac{1}{2}}\Delta_{a, j'} = \Delta_{a, j'}^{\frac{1}{2}} \leq (2\Delta_n)^{\frac{1}{2}}$ and Minkowski's inequality over $\ell \geq 0$. By the exponential martingale property, we have
\begin{align}
\E\bigg[\exp\bigg(\sum_{j=0}^{n} c_j P_{1,l} v_j\bigg)\bigg]
\leq \exp\bigg(C n^{-\frac{1}{2}}\frac{m_1}{p_1}\frac{\|c\|_2^2}{2}\bigg).
\label{supp:lem1-v-mgf}
\end{align}

Write $w_n \sum_{i=0}^{n-k_n+1} (\widetilde{\bar{u}}_i^l)^2 = \sum_{i=0}^{n-k_n+1} (w_n^{\frac{1}{2}}\sum_{j=0}^{k_n-1} \Delta_j K \, P_{1,l} u_{i+j})^2$, and analogously for $v$. For this quadratic form in $(P_{1,l} u_j)_{j=0}^n$, its trace satisfies
\begin{align*}
\sum_{i=0}^{n-k_n+1} \sum_{j=0}^{k_n-1} w_n (\Delta_j K)^2
\leq C n k_n \cdot w_n k_n^{-2}
\leq C \frac{n}{k_n^2}.
\end{align*}
For any $c \in \R^{n+1}$, by the Cauchy--Schwarz inequality and $|\Delta_j K| \leq C k_n^{-1}$,
\begin{align*}
w_n \sum_{i=0}^{n-k_n+1} \bigg(\sum_{j=0}^{k_n-1} \Delta_j K \, c_{i+j}\bigg)^2
& \leq w_n \sum_{i=0}^{n-k_n+1} \bigg(\sum_{j=0}^{k_n-1} (\Delta_j K)^2\bigg) \bigg(\sum_{j=0}^{k_n-1} c_{i+j}^2\bigg) \\
& \leq C w_n k_n^{-1} \sum_{i=0}^{n-k_n+1} \sum_{j=0}^{k_n-1} c_{i+j}^2
\leq C k_n^{-1} \|c\|_2^2,
\end{align*}
so its largest eigenvalue is at most $C k_n^{-1}$, and its Frobenius norm is bounded by $C\sqrt{n/k_n^3}$. Applying Theorem~2.1 of \citet{hsu2012tail} with \eqref{supp:lem1-u-mgf}--\eqref{supp:lem1-v-mgf}, for every $\mu > 0$, we have,
\begin{align*}
\P\bigg(w_n \sum_{i=0}^{n-k_n+1} (\widetilde{\bar{u}}_i^l)^2 > C \frac{m_1}{p_1}\Big(\frac{n}{k_n^2} + \sqrt{\frac{n \mu}{k_n^3}} + \frac{\mu}{k_n}\Big)\bigg)
& \leq e^{-\mu}, \\
\P\bigg(w_n \sum_{i=0}^{n-k_n+1} (\widetilde{\bar{v}}_i^l)^2 > C \frac{m_1}{p_1 \sqrt{n}}\Big(\frac{n}{k_n^2} + \sqrt{\frac{n \mu}{k_n^3}} + \frac{\mu}{k_n}\Big)\bigg)
& \leq e^{-\mu}.
\end{align*}
Choosing $\mu = 2\log p_1$, since $\sqrt{n \log p_1 / k_n^3} + (\log p_1)/k_n = o(n/k_n^2)$, we have
\begin{align}
\max_{1 \leq l \leq m_1} w_n \sum_{i=0}^{n-k_n+1} (\widetilde{\bar{u}}_i^l)^2
= O_p\bigg(\frac{m_1}{p_1}\frac{n}{k_n^2}\bigg),
\qquad
\max_{1 \leq l \leq m_1} w_n \sum_{i=0}^{n-k_n+1} (\widetilde{\bar{v}}_i^l)^2
= O_p\bigg(\frac{m_1}{p_1}\frac{\sqrt{n}}{k_n^2}\bigg).
\label{supp:lem1-noise-quad}
\end{align}

For the exogenous cross-product $w_n \sum_{i=0}^{n-k_n+1} \bar{G}_i^k \widetilde{\bar{u}}_i^l$, interchanging the order of summation, we obtain
\begin{align*}
w_n \sum_{i=0}^{n-k_n+1} \bar{G}_i^k \widetilde{\bar{u}}_i^l
= -\sum_{j=0}^{n} \bigg(w_n \sum_{i = (j-k_n+1)\vee 0}^{j \wedge (n-k_n+1)} \Delta_{j-i} K \, \bar{G}_i^k\bigg) P_{1,l} u_j.
\end{align*}
Since $|\Delta_{j-i} K| \leq C k_n^{-1}$ and at most $k_n$ indices $i$ enter each inner sum, the Cauchy--Schwarz inequality implies
\begin{align*}
\sum_{j=0}^{n} \bigg(w_n \sum_{i = (j-k_n+1)\vee 0}^{j \wedge (n-k_n+1)} \Delta_{j-i} K \, \bar{G}_i^k\bigg)^2
\leq C k_n^{-1} w_n \sum_{i=0}^{n-k_n+1} (\bar{G}_i^k)^2.
\end{align*}
Because these weights are $\cF_T$-measurable and $\max_k w_n \sum_i (\bar{G}_i^k)^2 = O_p(1)$, applying \eqref{supp:lem1-u-mgf} with a union bound over $(k,l)$, we obtain
\begin{align*}
\max_{\substack{1 \leq k \leq r_G \\ 1 \leq l \leq m_1}} \bigg| w_n \sum_{i=0}^{n-k_n+1} \bar{G}_i^k \widetilde{\bar{u}}_i^l \bigg|
= O_p\bigg(\sqrt{\frac{m_1 \log p_1}{p_1 k_n}}\bigg).
\end{align*}

For the endogenous cross-product $w_n \sum_{i=0}^{n-k_n+1} \bar{G}_i^k \widetilde{\bar{v}}_i^l$, by the Cauchy--Schwarz inequality and \eqref{supp:lem1-noise-quad},
\begin{align*}
\max_{\substack{1 \leq k \leq r_G \\ 1 \leq l \leq m_1}} \bigg| w_n \sum_{i=0}^{n-k_n+1} \bar{G}_i^k \widetilde{\bar{v}}_i^l \bigg|
& \leq \max_{1 \leq k \leq r_G} \bigg(w_n \sum_{i=0}^{n-k_n+1} (\bar{G}_i^k)^2\bigg)^{\frac{1}{2}} \max_{1 \leq l \leq m_1} \bigg(w_n \sum_{i=0}^{n-k_n+1} (\widetilde{\bar{v}}_i^l)^2\bigg)^{\frac{1}{2}} \\
& = O_p\bigg(\sqrt{\frac{m_1}{p_1}}\frac{n^{1/4}}{k_n}\bigg).
\end{align*}

\noindent\textbf{For the third term} $w_n \sum_{i=0}^{n-k_n+1} \bar{G}_i^k P_{1,l} \bar{\Delta}_i^{\text{asy}}$, we have
\begin{align*}
P_{1,l} \bar{\Delta}_i^{\text{asy}}
= \sum_{j=0}^{k_n-1} \Delta_j K \int_{t_{i+j-1}}^{t_{i+j}} P_{1,l} D_{i+j,s} \,\text{d}Y_s
= \Delta_{l,i}^* + \Delta_{l,i}^{\text{drift}},
\end{align*}
where $D_{i+j,s} = \text{diag}(\mathbf{1}\{t_{a,i+j}^o < s\})_{a=1}^{p_1}$, and $\Delta_{l,i}^*$ and $\Delta_{l,i}^{\text{drift}}$ denote the martingale and drift parts, respectively. Since $\|P_{1,l} D_{i+j,s}\|_1 \leq 1$ and $|\Delta_j K| \leq C k_n^{-1}$, by Assumptions~\ref{asmp:bounded} and~\ref{asmp:sampling}, we have $|\Delta_{l,i}^{\text{drift}}| \leq C n^{-1}$ and the quadratic variation of $\Delta_{l,i}^*$ is bounded by $C (n k_n)^{-1}$.

Conditioning on $\cF_{t_{i-1}}$ and using the same argument as in \eqref{supp:lem1-G-tail} at scale $(n k_n)^{-1}$, since $\max_{1 \leq l \leq m_1} w_n \sum_{i=0}^{n-k_n+1} (\Delta_{l,i}^{\text{drift}})^2 \leq C (n k_n)^{-1} = o(k_n^{-2})$, we have
\begin{align}
\max_{1 \leq l \leq m_1} w_n \sum_{i=0}^{n-k_n+1} \big|P_{1,l} \bar{\Delta}_i^{\text{asy}}\big|^2
= O_p\big(k_n^{-2}\big).
\label{supp:lem1-asy-quad}
\end{align}

Then decompose the third term as
\begin{align*}
w_n \sum_{i=0}^{n-k_n+1} \bar{G}_i^k P_{1,l} \bar{\Delta}_i^{\text{asy}}
= w_n \sum_{i=0}^{n-k_n+1} \bar{G}_{k,i}^* \Delta_{l,i}^*
+ w_n \sum_{i=0}^{n-k_n+1} \Big(\bar{G}_{k,i}^* \Delta_{l,i}^{\text{drift}}
+ \bar{G}_{k,i}^{\text{drift}} P_{1,l} \bar{\Delta}_i^{\text{asy}}\Big).
\end{align*}
For the martingale product, we write
\begin{align*}
w_n \sum_{i=0}^{n-k_n+1} \bar{G}_{k,i}^* \Delta_{l,i}^* 
= & \, w_n \sum_{i=0}^{n-k_n+1} \bigg(\bar{G}_{k,i}^* \Delta_{l,i}^*
- \sum_{j=0}^{k_n-1} K\Big(\frac{j}{k_n}\Big) \Delta_j K \int_{t_{i+j-1}}^{t_{i+j}} P_{1,l} D_{i+j,s} \,\text{d}[Y, G_k]_s\bigg) \\
& + w_n \sum_{i=0}^{n-k_n+1} \sum_{j=0}^{k_n-1} K\Big(\frac{j}{k_n}\Big) \Delta_j K \int_{t_{i+j-1}}^{t_{i+j}} P_{1,l} D_{i+j,s} \,\text{d}[Y, G_k]_s.
\end{align*}
Using the same argument as in \eqref{supp:lem1-G-tail} at scale $n^{-1}$, the first term is $O_p\big((n k_n)^{-\frac{1}{2}} \sqrt{\log p_1}\big)$ uniformly over $k, l$. For the second term, since $K(0) = K(1) = 0$ and $|\Delta_j K| \leq C k_n^{-1}$, we have $\sum_{j=0}^{k_n-1} K(j/k_n) \Delta_j K = -\frac{1}{2}\sum_{j=0}^{k_n-1}(\Delta_j K)^2 = O(k_n^{-1})$. By the same argument as in Step~2 of (i) with $K(j/k_n)\Delta_j K = O(k_n^{-1})$ in place of $K(j/k_n)^2$, the second term is $O(k_n^{-2} + n^{-1})$ uniformly over $k, l$.

For the drift terms, by the Cauchy--Schwarz inequality, \eqref{supp:lem1-asy-quad}, and the bounds on $\bar{G}_{k,i}^*$, $\bar{G}_{k,i}^{\text{drift}}$, and $\Delta_{l,i}^{\text{drift}}$ above, both terms are $O_p\big((n k_n)^{-\frac{1}{2}}\big)$ uniformly over $k, l$. 

Combining these bounds, since $p_1 = O(n)$ and $k_n \asymp n^{\frac{1}{2} + \delta}$, we obtain
\begin{align*}
\max_{\substack{1 \leq k \leq r_G \\ 1 \leq l \leq m_1}} \bigg| w_n \sum_{i=0}^{n-k_n+1} \bar{G}_i^k P_{1,l} \bar{\Delta}_i^{\text{asy}} \bigg|
= O_p\Big((n k_n)^{-\frac{1}{2}} \sqrt{\log p_1} + n^{-1}\Big)
= O_p\Big(n_\delta^{-\frac{1}{2}} p_1^{-\frac{1}{2}}\Big).
\end{align*}

Since $k_n^{-\frac{1}{2}} + n^{\frac{1}{4}}/k_n = O(n_\delta^{-\frac{1}{2}})$ and $p_1^{-1} \leq m_1/p_1 \lesssim (\widetilde{\varsigma}_p \wedge 1)$, combining the three terms, we obtain
\begin{align*}
 \max_{\substack{1 \leq k \leq r_G \\ 1 \leq l \leq m_1}} \bigg| w_n \sum_{i=0}^{n-k_n+1} \bar{G}_i^k \widetilde{\bar{Z}}_{li}^{\star} \bigg|
= O_p\Big( n_\delta^{-\frac{1}{2}}\sqrt{\log p_1}\,(\widetilde{\varsigma}_p^{\frac{1}{2}} \wedge 1) \Big).
\end{align*}

\noindent\textbf{(iii)} Since $\widetilde{\bar{Z}}_{ki}^{\star} = P_{1,k} \bar{Z}_i + \widetilde{\bar{\varepsilon}}_i^k + P_{1,k} \bar{\Delta}_i^{\text{asy}}$, we decompose
\begin{align*}
w_n \sum_{i=0}^{n-k_n+1} \widetilde{\bar{Z}}_{ki}^{\star} \widetilde{\bar{Z}}_{li}^{\star}
= & \, w_n \sum_{i=0}^{n-k_n+1} (P_{1,k} \bar{Z}_i) (P_{1,l} \bar{Z}_i)
+ w_n \sum_{i=0}^{n-k_n+1} (P_{1,k} \bar{Z}_i) \widetilde{\bar{\varepsilon}}_i^l
+ w_n \sum_{i=0}^{n-k_n+1} \widetilde{\bar{\varepsilon}}_i^k (P_{1,l} \bar{Z}_i) \\
& + w_n \sum_{i=0}^{n-k_n+1} \widetilde{\bar{\varepsilon}}_i^k \widetilde{\bar{\varepsilon}}_i^l
+ w_n \sum_{i=0}^{n-k_n+1} \Big((P_{1,k} \bar{Z}_i + \widetilde{\bar{\varepsilon}}_i^k) P_{1,l} \bar{\Delta}_i^{\text{asy}} \\
& \qquad + P_{1,k} \bar{\Delta}_i^{\text{asy}} (P_{1,l} \bar{Z}_i + \widetilde{\bar{\varepsilon}}_i^l)
+ (P_{1,k} \bar{\Delta}_i^{\text{asy}}) (P_{1,l} \bar{\Delta}_i^{\text{asy}})\Big).
\end{align*}

\noindent\textbf{For the first term} $w_n \sum_{i=0}^{n-k_n+1} (P_{1,k} \bar{Z}_i) (P_{1,l} \bar{Z}_i)$, using similar arguments as in (i) and (ii) with \eqref{supp:lem1-sp}, we obtain
\begin{align*}
\max_{1 \leq k,l \leq m_1} \bigg| w_n \sum_{i=0}^{n-k_n+1} (P_{1,k} \bar{Z}_i) (P_{1,l} \bar{Z}_i) - T^{-1} \int_0^T P_{1,k} \gamma_t \gamma_t^\top P_{1,l}^\top \text{d}t \bigg|
= O_p\Big(n_\delta^{-\frac{1}{2}} \sqrt{\log p_1} (\widetilde{\varsigma}_p \wedge 1)\Big).
\end{align*}

\noindent\textbf{For the idiosyncratic--noise products}, by \eqref{supp:lem1-Z-quad}, \eqref{supp:lem1-u-mgf}, and the Cauchy--Schwarz inequality with \eqref{supp:lem1-noise-quad} for $v$, we have
\begin{align*}
\max_{1 \leq k,l \leq m_1} \bigg| w_n \sum_{i=0}^{n-k_n+1} (P_{1,k} \bar{Z}_i) \widetilde{\bar{\varepsilon}}_i^l \bigg|
= O_p\bigg((\widetilde{\varsigma}_p^{\frac{1}{2}} \wedge 1) \sqrt{\frac{m_1 \log p_1}{p_1 k_n}}\bigg).
\end{align*}
By \eqref{supp:lem1-noise-quad}, the noise--noise products are $O_p((m_1/p_1) n/k_n^2)$ uniformly over $k,l$.

\noindent\textbf{For the terms involving $\bar{\Delta}_i^{\text{asy}}$}, replacing $\bar{G}_i^k$ by $P_{1,k} \bar{Z}_i$ in the third term of (ii) and using \eqref{supp:lem1-sp}, we have
\begin{align*}
\max_{1 \leq k,l \leq m_1} \bigg| w_n \sum_{i=0}^{n-k_n+1} (P_{1,k} \bar{Z}_i) P_{1,l} \bar{\Delta}_i^{\text{asy}} \bigg|
= O_p\Big(n_\delta^{-\frac{1}{2}} p_1^{-\frac{1}{2}} (\widetilde{\varsigma}_p^{\frac{1}{2}} \wedge 1)\Big).
\end{align*}
By \eqref{supp:lem1-noise-quad}, \eqref{supp:lem1-asy-quad}, and the Cauchy--Schwarz inequality,
\begin{align*}
\max_{1 \leq k,l \leq m_1} \bigg| w_n \sum_{i=0}^{n-k_n+1} \widetilde{\bar{\varepsilon}}_i^k P_{1,l} \bar{\Delta}_i^{\text{asy}} \bigg|
= O_p\bigg(\sqrt{\frac{m_1}{p_1}} \frac{\sqrt{n}}{k_n^2}\bigg)
= O_p\Big(n_\delta^{-\frac{1}{2}} (\widetilde{\varsigma}_p \wedge 1)\Big),
\end{align*}
and $\max_{1 \leq k,l \leq m_1} \big| w_n \sum_{i=0}^{n-k_n+1} (P_{1,k} \bar{\Delta}_i^{\text{asy}}) (P_{1,l} \bar{\Delta}_i^{\text{asy}}) \big| = O_p(k_n^{-2})$.

Since $p_1^{-1} \leq m_1/p_1 \lesssim (\widetilde{\varsigma}_p \wedge 1)$, $p_1/k_n^2 \lesssim n/k_n^2$, and $k_n^{-\frac{1}{2}} + n/k_n^2 = O(n_\delta^{-\frac{1}{2}})$, (iii) follows.
\end{proof}

\begin{lemma}\label{lemma: pca H pre-avg bias}
Suppose that $n_{\delta}^{-\frac{1}{2}} \sqrt{\log p_1} = o(1)$. Under Assumptions~\ref{asmp:bounded}--\ref{asmp:micro-noise}, we have
\begin{align*}
& (i) \quad \max_{1\leq k,l\leq r_H} \bigg|w_n \sum_{i=0}^{n-k_n+1} \bar{H}_i^k \bar{H}_i^l - T^{-1} \int_0^T e^H_{t,kl}\text{d}t \bigg|
 = O_p \bigg(n_{\delta}^{-\frac{1}{2}} \sqrt{\log p_1} \bigg),\\
& (ii) \quad \max_{\substack{1\leq k\leq r_H\\1\leq l\leq p_1}} \bigg|w_n \sum_{i=0}^{n-k_n+1} \bar{H}_i^k \bar{Z}_{li}^{\star} \bigg|
 = O_p \bigg(n_{\delta}^{-\frac{1}{2}} \sqrt{\log p_1} \bigg),\\
& (iii) \quad \max_{1\leq k,l\leq p_1} \bigg|w_n \sum_{i=0}^{n-k_n+1} \bar{Z}_{ki}^{\star} \bar{Z}_{li}^{\star} - \bigg(T^{-1} \int_0^T \gamma_t \gamma_t^\top\text{d}t \bigg)_{kl} \bigg|
= O_p \bigg(n_{\delta}^{-\frac{1}{2}} \sqrt{\log p_1} \bigg),\\
& (iv) \quad \max_{\substack{1\leq k\leq r_H\\1\leq l\leq r_G}} \bigg|w_n \sum_{i=0}^{n-k_n+1} \bar{H}_i^k \bar{G}_i^l - T^{-1} \int_0^T e^{HG}_{t,kl}\text{d}t \bigg|
 = O_p \bigg(n_{\delta}^{-\frac{1}{2}} \sqrt{\log p_1} \bigg),\\
& (v) \quad w_n \| \bar{\bG} (\bar{\bZ}^{\star})^\top \|_{\MAX}
= O_p \bigg(n_{\delta}^{-\frac{1}{2}} \sqrt{\log p_1}\bigg),\\
& (vi) \quad w_n \| \bar{\bH} (\widetilde{\bar{\bZ}}^{\star})^\top \|_{\MAX}
= O_p \Big(n_{\delta}^{-\frac{1}{2}} \sqrt{\log p_1} (\widetilde{\varsigma}_p^{\frac{1}{2}} \wedge 1)\Big),\\
& (vii) \quad \| w_n \widetilde{\bar{\bZ}}^{\star} (\bar{\bZ}^{\star})^\top - P_1 \bGamma \|_{\MAX}
= O_p \Big(n_{\delta}^{-\frac{1}{2}} \sqrt{\log p_1} (\widetilde{\varsigma}_p^{\frac{1}{2}} \wedge 1)\Big),\\
& (viii) \quad w_n^{\frac{1}{2}} p_1^{-1} \| (\beta^H)^\top \bar{\bZ}^{\star} \|
= O_p \Big(p_1^{-\frac{1}{2}} \varsigma_p^{\frac{1}{2}}\Big).
\end{align*}
\end{lemma}

\begin{proof}[\bf Proof of Lemma \ref{lemma: pca H pre-avg bias}]
The results follow from arguments similar to those in Lemma~\ref{lemma1: gpca pre-avg bias}. For (vii), we follow the proof of Lemma~\ref{lemma1: gpca pre-avg bias}(iii), replacing the second group average $P_{1,l} \bar{Z}_i^\star$ by $\bar{Z}_{li}^\star$. For (viii), since $\|p_1^{-1} \beta^H_{\cdot k}\|_2 = O(p_1^{-\frac{1}{2}})$ by Assumption~\ref{asmp:factor strength}, repeating the proof of Lemma~\ref{lemma1: gpca pre-avg bias}(iii) with $P_{1,l}$ replaced by $p_1^{-1} (\beta^H_{\cdot k})^\top$, we obtain $w_n p_1^{-2} \|(\beta^H_{\cdot k})^\top \bar{\bZ}^\star\|_2^2 = O_p(p_1^{-1} \varsigma_p)$. In (iv), $e^{HG}_t$ denotes the spot covariance between $H_t$ and $G_t$; under Assumption~\ref{asmp:Orthogonal}, $\int_0^T e^{HG}_{t,kl}\,\text{d}t = 0$.
\end{proof}

Let $\widetilde{\bar{\bY}}^{\star} = P_1 \bar{\bY}^{\star}$, $\widehat{\Sigma}^G = w_n \widetilde{\bar{\bY}}^{\star} (\widetilde{\bar{\bY}}^{\star})^\top$, and $\widetilde{\bGamma}^G = P_1 \bGamma P_1^\top$. Denote the eigenvalues of $\widehat{\Sigma}^G$ in decreasing order by $\widehat{\lambda}^G_j$, their corresponding orthonormal eigenvectors by $\widehat{\xi}^G_j$, and set $\widehat{\bLambda}^G = \text{diag}(\widehat{\lambda}^G_1,\ldots,\widehat{\lambda}^G_{r_G})$. Under Algorithm~\ref{alg:GPCA},
\begin{align*}
\widehat{\bar{\bG}}
= (\widehat{\bLambda}^G)^{-\frac{1}{2}} (\widehat{\xi}^G_1,\ldots,\widehat{\xi}^G_{r_G})^\top \widetilde{\bar{\bY}}^{\star}, \qquad
\widehat{\beta}^G
= w_n \widetilde{\bar{\bY}}^{\star} \widehat{\bar{\bG}}^\top
= (\widehat{\xi}^G_1,\ldots,\widehat{\xi}^G_{r_G}) (\widehat{\bLambda}^G)^{\frac{1}{2}},
\end{align*}
which satisfy $\widehat{\Sigma}^G \widehat{\beta}^G = \widehat{\beta}^G \widehat{\bLambda}^G$, $(\widehat{\beta}^G)^\top \widehat{\beta}^G = \widehat{\bLambda}^G$, $\widehat{\bar{\bG}} = (\widehat{\bLambda}^G)^{-1} (\widehat{\beta}^G)^\top \widetilde{\bar{\bY}}^{\star}$, and $w_n \widehat{\bar{\bG}} \widehat{\bar{\bG}}^\top = I_{r_G}$. Define
\begin{align*}
\bR^G
= w_n \bar{\bG} \widehat{\bar{\bG}}^\top
= w_n \bar{\bG} (\widetilde{\bar{\bY}}^{\star})^\top \widehat{\beta}^G (\widehat{\bLambda}^G)^{-1}.
\end{align*}
Recall $\phi_n = n_\delta^{-\frac{1}{2}} \sqrt{\log p_1} + p_1^{\vartheta_1 - 1} \varsigma_p$ and $\phi_{G,n} = (\widetilde{\varsigma}_p \wedge 1) p_1^{\vartheta_1} n_\delta^{-\frac{1}{2}} \sqrt{\log p_1}$; under Assumption~\ref{asmp:sparsity} and the rate conditions in Theorem~\ref{thm:factor loading}, $\phi_n = o(1)$ and $\phi_{G,n} = o(1)$.

\begin{lemma} \label{GPCA G error}
Suppose the rate conditions in Theorem~\ref{thm:factor loading} hold. Under Assumptions~\ref{asmp:bounded}--\ref{asmp:micro-noise}, for each column $1 \leq l \leq r_G$ of $\widehat{\beta}^G - \beta^G \bR^G$, we have
\begin{align}
\| (\widehat{\beta}^G - \beta^G \bR^G)_{\cdot l} \|_{\MAX}
= & O_p\Big((\widetilde{\varsigma}_p^{\frac{1}{2}} \wedge 1) n_{\delta}^{-\frac{1}{2}} \sqrt{\log p_1}
+ p_1^{\vartheta_{1,l} - 1} \varsigma_p\Big), \label{lemma2: betaG col}\\
m_1^{-\frac{1}{2}} \| (\widehat{\beta}^G - \beta^G \bR^G)_{\cdot l} \|_2
= & O_p\Big((\widetilde{\varsigma}_p^{\frac{1}{2}} \wedge 1) n_{\delta}^{-\frac{1}{2}} \sqrt{\log p_1}
+ p_1^{\frac{\vartheta_{1,l}}{2} - 1} \varsigma_p\Big). \label{lemma2: betaG MAX}
\end{align}
Moreover,
\begin{align}
\| \bR^G \| = O_p(1), \qquad
\| (\bR^G)^{-1} \|
= & O_p(1), \label{lemma2:R_inv}
\end{align}
\begin{align}
w_n^{\frac{1}{2}} \| \widehat{\bar{\bG}} - (\bR^G)^{-1} \bar{\bG} \|
= & O_p\Big(p_1^{\frac{\vartheta_1 - 1}{2}} \varsigma_p^{\frac{1}{2}} + n_\delta^{-\frac{1}{4}} \phi_{G,n}\Big). \label{lemma2: G norm}
\end{align}
In particular, $\| \widehat{\beta}^G \|_{\MAX} = O_p(1)$, $\| \bD^{\frac{1}{2}} \bR^G \bD^{-\frac{1}{2}} \| = O_p(1)$, and $\| \bD^{\frac{1}{2}} (\bR^G)^{-1} \bD^{-\frac{1}{2}} \| = O_p(1)$.
\end{lemma}

\begin{proof}[\bf Proof of Lemma \ref{GPCA G error}]
We first establish the orders of the leading $r_G$ eigenvalues $\widehat{\lambda}_j^G$, $1 \leq j \leq r_G$, of $\widehat{\Sigma}^G$.

For $\widetilde{\bGamma}^G = P_1 \bGamma P_1^\top$, by Assumptions~\ref{asmp:bounded}, \ref{asmp:clusters}, and~\ref{asmp:sparsity}, we have
\begin{align*}
\| \widetilde{\bGamma}^G \|
\leq \| \widetilde{\bGamma}^G \|_1
= \| \widetilde{\bGamma}^G \|_\infty
= \max_{1 \leq l \leq m_1} \sum_{k=1}^{m_1} \bigg| \sum_{a,b=1}^{p_1} P_{1,la} \bGamma_{ab} P_{1,kb} \bigg|
= O_p\bigg(\frac{m_1 \varsigma_p}{p_1}\bigg)
= O_p(\widetilde{\varsigma}_p).
\end{align*}
By Lemma~\ref{lemma1: gpca pre-avg bias}(iii), Assumption~\ref{asmp:sparsity}, and $\phi_{G,n} = o(1)$, we have
\begin{align*}
\frac{w_n}{m_1} \| \widetilde{\bar{\bZ}}^\star \|^2
\leq & \, \| w_n \widetilde{\bar{\bZ}}^\star (\widetilde{\bar{\bZ}}^\star)^\top - \widetilde{\bGamma}^G \|_{\MAX}
+ \frac{\| \widetilde{\bGamma}^G \|}{m_1} \\
= & \, O_p\Big((\widetilde{\varsigma}_p \wedge 1) n_\delta^{-\frac{1}{2}} \sqrt{\log p_1} + p_1^{-1} \varsigma_p\Big)
= o_p\big(p_1^{-\vartheta_1}\big).
\end{align*}

Let $E^{\bar{G}} = w_n \bar{\bG} \bar{\bG}^\top$. By Assumption~\ref{asmp:factor strength} and Lemma~\ref{lemma1: gpca pre-avg bias}(i), the eigenvalues of both $E^{\bar{G}}$ and $\frac{p_1}{m_1} \bD^{-\frac{1}{2}} (\beta^G)^\top \beta^G \bD^{-\frac{1}{2}}$ are bounded above and away from zero in probability. Applying Ostrowski's theorem, for $1 \leq j \leq r_G$,
\begin{align*}
\sigma_j^2\big(w_n^{\frac{1}{2}} \beta^G \bar{\bG}\big)
= \lambda_j\Big((E^{\bar{G}})^{\frac{1}{2}} (\beta^G)^\top \beta^G (E^{\bar{G}})^{\frac{1}{2}}\Big)
\asymp_p \lambda_j\big((\beta^G)^\top \beta^G\big)
\asymp \frac{m_1}{p_1} \lambda_j(\bD)
= m_1 p_1^{-\vartheta_{1,j}}.
\end{align*}

Since $\widetilde{\bar{\bY}}^\star = \beta^G \bar{\bG} + \widetilde{\bar{\bZ}}^\star$ and $w_n^{\frac{1}{2}} \|\widetilde{\bar{\bZ}}^\star\| = o_p(m_1^{\frac{1}{2}} p_1^{-\frac{\vartheta_1}{2}})$, by Weyl's inequality, we have $\widehat{\lambda}_j^G \asymp_p m_1 p_1^{-\vartheta_{1,j}}$ for $1 \leq j \leq r_G$. Moreover, since $w_n \widehat{\bar{\bG}} \widehat{\bar{\bG}}^\top = I_{r_G}$, we have $\|\bR^G\| = \|w_n \bar{\bG} \widehat{\bar{\bG}}^\top\| \leq \|E^{\bar{G}}\|^{\frac{1}{2}} = O_p(1)$.

\noindent\textbf{For \eqref{lemma2: betaG col} and \eqref{lemma2: betaG MAX}}, since $\widehat{\beta}^G - \beta^G \bR^G = w_n \widetilde{\bar{\bZ}}^\star \widehat{\bar{\bG}}^\top$ and $\widehat{\bar{\bG}}_{l\cdot}^\top = (\widetilde{\bar{\bY}}^\star)^\top \widehat{\beta}_{\cdot l}^G (\widehat{\lambda}_l^G)^{-1}$, we have
\begin{align*}
(\widehat{\beta}^G - \beta^G \bR^G)_{\cdot l}
= & \, w_n \widetilde{\bar{\bZ}}^\star \bar{\bG}^\top (\beta^G)^\top \widehat{\beta}_{\cdot l}^G (\widehat{\lambda}_l^G)^{-1}
+ \big(w_n \widetilde{\bar{\bZ}}^\star (\widetilde{\bar{\bZ}}^\star)^\top - \widetilde{\bGamma}^G\big) \beta^G \bR_{\cdot l}^G (\widehat{\lambda}_l^G)^{-1} \\
& + \widetilde{\bGamma}^G \beta^G \bR_{\cdot l}^G (\widehat{\lambda}_l^G)^{-1}
+ w_n \widetilde{\bar{\bZ}}^\star (\widetilde{\bar{\bZ}}^\star)^\top (\widehat{\beta}^G - \beta^G \bR^G)_{\cdot l} (\widehat{\lambda}_l^G)^{-1} \\
= & \, \I^{G} + \II^{G} + \III^{G} + \IV^{G}.
\end{align*}

\noindent For $\I^{G}$, using $\beta^G \bar{\bG} = \widetilde{\bar{\bY}}^\star - \widetilde{\bar{\bZ}}^\star$, $\|\widehat{\beta}_{\cdot l}^G\|_2 = (\widehat{\lambda}_l^G)^{\frac{1}{2}}$, and $w_n \|(\widetilde{\bar{\bY}}^\star)^\top \widehat{\beta}_{\cdot l}^G\|_2^2 = (\widehat{\lambda}_l^G)^2$, we have
\begin{align*}
\| (\beta^G)^\top \widehat{\beta}_{\cdot l}^G \|_2
\leq & \, \| (E^{\bar{G}})^{-\frac{1}{2}} \| \, w_n^{\frac{1}{2}}
\Big(\| (\widetilde{\bar{\bY}}^\star)^\top \widehat{\beta}_{\cdot l}^G \|_2
+ \| \widetilde{\bar{\bZ}}^\star \| \, \| \widehat{\beta}_{\cdot l}^G \|_2\Big) \\
= & \, O_p(1) \Big(O_p\big(m_1 p_1^{-\vartheta_{1,l}}\big)
+ o_p\big(m_1^{\frac{1}{2}} p_1^{-\frac{\vartheta_1}{2}}\big) O_p\big(m_1^{\frac{1}{2}} p_1^{-\frac{\vartheta_{1,l}}{2}}\big)\Big)
= O_p\big(m_1 p_1^{-\vartheta_{1,l}}\big).
\end{align*}

Using a similar argument as in the proof of Lemma~\ref{lemma1: gpca pre-avg bias}(ii), we have $m_1^{-\frac{1}{2}} w_n \|\widetilde{\bar{\bZ}}^\star \bar{\bG}^\top\|_F = O_p\big((\widetilde{\varsigma}_p^{\frac{1}{2}} \wedge 1) n_\delta^{-\frac{1}{2}}\big)$. Together with Lemma~\ref{lemma1: gpca pre-avg bias}(ii) and $\widehat{\lambda}_l^G \asymp_p m_1 p_1^{-\vartheta_{1,l}}$, we obtain
\begin{align*}
\| \I^{G} \|_{\MAX}
\leq & \, w_n \| \widetilde{\bar{\bZ}}^\star \bar{\bG}^\top \|_{\MAX} \| (\beta^G)^\top \widehat{\beta}_{\cdot l}^G \|_1 (\widehat{\lambda}_l^G)^{-1} \\
= & \, O_p\Big((\widetilde{\varsigma}_p^{\frac{1}{2}} \wedge 1) n_\delta^{-\frac{1}{2}} \sqrt{\log p_1} \cdot m_1 p_1^{-\vartheta_{1,l}} \cdot m_1^{-1} p_1^{\vartheta_{1,l}}\Big) \\
= & \, O_p\Big((\widetilde{\varsigma}_p^{\frac{1}{2}} \wedge 1) n_\delta^{-\frac{1}{2}} \sqrt{\log p_1}\Big), \\
m_1^{-\frac{1}{2}} \| \I^{G} \|_2
\leq & \, m_1^{-\frac{1}{2}} w_n \| \widetilde{\bar{\bZ}}^\star \bar{\bG}^\top \|_F \| (\beta^G)^\top \widehat{\beta}_{\cdot l}^G \|_2 (\widehat{\lambda}_l^G)^{-1} \\
= & \, O_p\Big((\widetilde{\varsigma}_p^{\frac{1}{2}} \wedge 1) n_\delta^{-\frac{1}{2}} \cdot m_1 p_1^{-\vartheta_{1,l}} \cdot m_1^{-1} p_1^{\vartheta_{1,l}}\Big) \\
= & \, O_p\Big((\widetilde{\varsigma}_p^{\frac{1}{2}} \wedge 1) n_\delta^{-\frac{1}{2}}\Big).
\end{align*}

For $\II^{G}$ and $\III^{G}$, note that $\|(\widehat{\beta}^G - \beta^G \bR^G)_{\cdot l}\|_2 \leq w_n^{\frac{1}{2}} \|\widetilde{\bar{\bZ}}^\star\| = o_p(m_1^{\frac{1}{2}} p_1^{-\frac{\vartheta_1}{2}})$, so $\|\beta^G \bR_{\cdot l}^G\|_2 \leq \|\widehat{\beta}_{\cdot l}^G\|_2 + \|(\widehat{\beta}^G - \beta^G \bR^G)_{\cdot l}\|_2 = O_p(m_1^{\frac{1}{2}} p_1^{-\frac{\vartheta_{1,l}}{2}})$. By Assumption~\ref{asmp:factor strength}, $\|\bD^{\frac{1}{2}} \bR_{\cdot l}^G\|_2 = O_p(p_1^{\frac{1 - \vartheta_{1,l}}{2}})$; together with $|\bR_{kl}^G| = O_p(1)$, we have $\|\bD^{\frac{1}{2}} \bR^G \bD^{-\frac{1}{2}}\| = O_p(1)$ and, by Assumption~\ref{asmp:bounded},
\begin{align}
\| \beta^G \bR_{\cdot l}^G \|_{\MAX}
\leq \sum_{k=1}^{r_G} \| \beta^G_{\cdot k} \|_{\MAX} |\bR_{kl}^G|
= O_p(1).
\label{eq:betaG-R0-inf}
\end{align}

By similar arguments as in the proof of Lemma~\ref{lemma1: gpca pre-avg bias}(iii) with weights $P_1^\top \beta^G \bD^{-\frac{1}{2}}$, we obtain
\begin{align*}
\big\| \big(w_n \widetilde{\bar{\bZ}}^\star (\widetilde{\bar{\bZ}}^\star)^\top - \widetilde{\bGamma}^G\big) \beta^G \bD^{-\frac{1}{2}} \big\|_{\MAX}
= O_p\bigg(\frac{m_1}{p_1} (\widetilde{\varsigma}_p^{\frac{1}{2}} \wedge 1) \varsigma_p^{\frac{1}{2}} n_\delta^{-\frac{1}{2}} \sqrt{\log p_1}\bigg).
\end{align*}
Since $\|\bD^{\frac{1}{2}} \bR_{\cdot l}^G\|_1 = O_p(p_1^{\frac{1 - \vartheta_{1,l}}{2}})$ and $p_1^{\frac{\vartheta_1 - 1}{2}} \varsigma_p^{\frac{1}{2}} = o(1)$,
\begin{align*}
m_1^{-\frac{1}{2}} \| \II^{G} \|_2
\leq \| \II^{G} \|_{\MAX}
\leq & \, \big\| \big(w_n \widetilde{\bar{\bZ}}^\star (\widetilde{\bar{\bZ}}^\star)^\top - \widetilde{\bGamma}^G\big) \beta^G \bD^{-\frac{1}{2}} \big\|_{\MAX} \|\bD^{\frac{1}{2}} \bR_{\cdot l}^G\|_1 (\widehat{\lambda}_l^G)^{-1} \\
= & \, O_p\bigg(\frac{m_1}{p_1} (\widetilde{\varsigma}_p^{\frac{1}{2}} \wedge 1) \varsigma_p^{\frac{1}{2}} n_\delta^{-\frac{1}{2}} \sqrt{\log p_1} \cdot p_1^{\frac{1 - \vartheta_{1,l}}{2}} \cdot m_1^{-1} p_1^{\vartheta_{1,l}}\bigg) \\
= & \, O_p\Big(p_1^{\frac{\vartheta_{1,l} - 1}{2}} \varsigma_p^{\frac{1}{2}} (\widetilde{\varsigma}_p^{\frac{1}{2}} \wedge 1) n_\delta^{-\frac{1}{2}} \sqrt{\log p_1}\Big)
= o_p\Big((\widetilde{\varsigma}_p^{\frac{1}{2}} \wedge 1) n_\delta^{-\frac{1}{2}} \sqrt{\log p_1}\Big).
\end{align*}

For $\III^{G}$, by \eqref{eq:betaG-R0-inf}, $\|\beta^G \bR_{\cdot l}^G\|_2 = O_p(m_1^{\frac{1}{2}} p_1^{-\frac{\vartheta_{1,l}}{2}})$, and $\|\widetilde{\bGamma}^G\| \leq \|\widetilde{\bGamma}^G\|_\infty = O_p(\widetilde{\varsigma}_p)$, we have
\begin{align*}
\| \III^{G} \|_{\MAX}
\leq & \, \| \widetilde{\bGamma}^G \|_\infty \| \beta^G \bR_{\cdot l}^G \|_{\MAX} (\widehat{ \lambda}_l^G)^{-1} \\
= & O_p\bigg(\frac{m_1 \varsigma_p}{p_1} \cdot m_1^{-1} p_1^{\vartheta_{1,l}}\bigg) 
= O_p\big(p_1^{\vartheta_{1,l} - 1} \varsigma_p\big), \\
m_1^{-\frac{1}{2}} \| \III^{G} \|_2
\leq & \, \| \widetilde{\bGamma}^G \| \big(m_1^{-\frac{1}{2}} \| \beta^G \bR_{\cdot l}^G \|_2\big) (\widehat{\lambda}_l^G)^{-1} \\
= & O_p\bigg(\frac{m_1 \varsigma_p}{p_1} \cdot p_1^{-\frac{\vartheta_{1,l}}{2}} \cdot m_1^{-1} p_1^{\vartheta_{1,l}}\bigg)
= O_p\big(p_1^{\frac{\vartheta_{1,l}}{2} - 1} \varsigma_p\big).
\end{align*}

For $\IV^{G}$, by Lemma~\ref{lemma1: gpca pre-avg bias}(iii), $\|\widetilde{\bGamma}^G\|_\infty = O_p(\widetilde{\varsigma}_p)$, and $\phi_{G,n} + p_1^{\vartheta_1 - 1} \varsigma_p = o(1)$,
\begin{align*}
\| \IV^{G} \|_{\MAX}
\leq & \, \Big(m_1 \| w_n \widetilde{\bar{\bZ}}^\star (\widetilde{\bar{\bZ}}^\star)^\top - \widetilde{\bGamma}^G \|_{\MAX} + \| \widetilde{\bGamma}^G \|_\infty\Big) (\widehat{\lambda}_l^G)^{-1} \| (\widehat{\beta}^G - \beta^G \bR^G)_{\cdot l} \|_{\MAX} \\
= & \, o_p(1) \| (\widehat{\beta}^G - \beta^G \bR^G)_{\cdot l} \|_{\MAX}, \\
m_1^{-\frac{1}{2}} \| \IV^{G} \|_2
\leq & \, \frac{w_n \| \widetilde{\bar{\bZ}}^\star \|^2}{\widehat{\lambda}_l^G} \big(m_1^{-\frac{1}{2}} \| (\widehat{\beta}^G - \beta^G \bR^G)_{\cdot l} \|_2\big)
= o_p(1) \big(m_1^{-\frac{1}{2}} \| (\widehat{\beta}^G - \beta^G \bR^G)_{\cdot l} \|_2\big).
\end{align*}

Combining $\I^{G}$--$\IV^{G}$ we have
\begin{align*}
m_1^{-\frac{1}{2}} \| (\widehat{\beta}^G - \beta^G \bR^G)_{\cdot l} \|_2
= O_p\Big(( \widetilde{\varsigma}_p^{ \frac{1}{2}} \wedge 1) n_\delta^{-\frac{1}{2}} \big(1 + p_1^{\frac{ \vartheta_{1,l} - 1}{2}} \varsigma_p^{ \frac{1}{2}} \sqrt{\log p_1}\big)
+ p_1^{ \frac{\vartheta_{1,l}}{2} - 1} \varsigma_p\Big),
\end{align*}
and, since $p_1^{\vartheta_{1,l}-1} \varsigma_p = o(1)$, we obtain
\eqref{lemma2: betaG col} and \eqref{lemma2: betaG MAX}.

\noindent\textbf{For \eqref{lemma2:R_inv}}, since $\|\widehat{\beta}^G\|_{\MAX} \leq \|\beta^G \bR^G\|_{\MAX} + \|\widehat{\beta}^G - \beta^G \bR^G\|_{\MAX} = O_p(1)$, by \eqref{lemma2: betaG MAX}, we have
\begin{align*}
\bigg\| \Big(\frac{p_1}{m_1}\Big)^{\frac{1}{2}} (\widehat{\beta}^G - \beta^G \bR^G) \bD^{-\frac{1}{2}} \bigg\|
= O_p\Big(\phi_{G,n}^{\frac{1}{2}} \phi_n^{\frac{1}{2}} + p_1^{\vartheta_1 - 1} \varsigma_p\Big)
= o_p(1).
\end{align*}
Since $(\widehat{\beta}^G)^\top \widehat{\beta}^G = \widehat{\bLambda}^G$ and $\|(\frac{p_1}{m_1})^{\frac{1}{2}} \beta^G \bR^G \bD^{-\frac{1}{2}}\| = O_p(1)$, we have
\begin{align*}
\Big(\bD^{\frac{1}{2}} \bR^G \bD^{-\frac{1}{2}}\Big)^\top
\Big(\frac{p_1}{m_1} \bD^{-\frac{1}{2}} (\beta^G)^\top \beta^G \bD^{-\frac{1}{2}}\Big)
\Big(\bD^{\frac{1}{2}} \bR^G \bD^{-\frac{1}{2}}\Big)
= \frac{p_1}{m_1} \bD^{-\frac{1}{2}} \widehat{\bLambda}^G \bD^{-\frac{1}{2}} + o_p(1).
\end{align*}
By Assumption~\ref{asmp:factor strength} and $\widehat{\lambda}_j^G \asymp_p m_1 p_1^{-\vartheta_{1,j}}$, both $\frac{p_1}{m_1} \bD^{-\frac{1}{2}} (\beta^G)^\top \beta^G \bD^{-\frac{1}{2}}$ and $\frac{p_1}{m_1} \bD^{-\frac{1}{2}} \widehat{\bLambda}^G \bD^{-\frac{1}{2}}$ have eigenvalues bounded above and away from zero in probability. Hence $\bD^{\frac{1}{2}} \bR^G \bD^{-\frac{1}{2}}$ is invertible with probability tending to one, with $\|\bD^{\frac{1}{2}} (\bR^G)^{-1} \bD^{-\frac{1}{2}}\| = O_p(1)$. Consequently, $|\det(\bR^G)| = |\det(\bD^{\frac{1}{2}} \bR^G \bD^{-\frac{1}{2}})|$ is bounded away from zero in probability. Since $r_G$ is fixed and $\|\bR^G\| = O_p(1)$, we obtain $\|(\bR^G)^{-1}\| \leq \|\bR^G\|^{r_G - 1} / |\det(\bR^G)| = O_p(1)$.

\noindent\textbf{For \eqref{lemma2: G norm}}, using $\widehat{\bar{\bG}} = (\widehat{\bLambda}^G)^{-1} (\widehat{\beta}^G)^\top (\beta^G \bar{\bG} + \widetilde{\bar{\bZ}}^\star)$ and $(\widehat{\beta}^G)^\top \widehat{\beta}^G = \widehat{\bLambda}^G$, we decompose
\begin{align*}
\widehat{\bar{\bG}} - (\bR^G)^{-1} \bar{\bG}
= & \, (\widehat{\bLambda}^G)^{-1} (\widehat{\beta}^G)^\top (\beta^G \bR^G - \widehat{\beta}^G) (\bR^G)^{-1} \bar{\bG}
+ (\widehat{\bLambda}^G)^{-1} (\widehat{\beta}^G)^\top \widetilde{\bar{\bZ}}^\star \\
= & \, (\widehat{\bLambda}^G)^{-1} (\widehat{\beta}^G)^\top \widetilde{\bar{\bZ}}^\star
\Big(I_{n-k_n+2} - w_n \widehat{\bar{\bG}}^\top (\bR^G)^{-1} \bar{\bG}\Big),
\end{align*}
where the second equality uses $\beta^G \bR^G - \widehat{\beta}^G = -w_n \widetilde{\bar{\bZ}}^\star \widehat{\bar{\bG}}^\top$. Since $w_n^{\frac{1}{2}} \|\widehat{\bar{\bG}}\| = 1$, $\|(\bR^G)^{-1}\| = O_p(1)$, and $w_n^{\frac{1}{2}} \|\bar{\bG}\| = O_p(1)$, the last matrix has spectral norm $O_p(1)$. Substituting $\widehat{\beta}^G = \beta^G \bR^G + (\widehat{\beta}^G - \beta^G \bR^G)$, we obtain
\begin{align*}
w_n^{\frac{1}{2}} \| \widehat{\bar{\bG}} - (\bR^G)^{-1} \bar{\bG} \|
\leq & \, O_p(1) \Big(w_n^{\frac{1}{2}} \| (\widehat{\bLambda}^G)^{-1} (\bR^G)^\top (\beta^G)^\top \widetilde{\bar{\bZ}}^\star \| \\
& + w_n^{\frac{1}{2}} \| (\widehat{\bLambda}^G)^{-1} (\widehat{\beta}^G - \beta^G \bR^G)^\top \widetilde{\bar{\bZ}}^\star \|\Big).
\end{align*}

For the first term, by Assumptions~\ref{asmp:clusters} and~\ref{asmp:factor strength}, $\|P_1^\top \beta^G \bD^{-\frac{1}{2}}\| \leq \|P_1\| \|\beta^G \bD^{-\frac{1}{2}}\| = O(\frac{m_1}{p_1})$. By similar arguments as in the proof of Lemma~\ref{lemma1: gpca pre-avg bias}(iii) with weights $\bD^{-\frac{1}{2}} (\beta^G)^\top P_1$, we have $w_n^{\frac{1}{2}} \|\bD^{-\frac{1}{2}} (\beta^G)^\top \widetilde{\bar{\bZ}}^\star\| = O_p(\frac{m_1}{p_1} \varsigma_p^{\frac{1}{2}})$ and
\begin{align*}
w_n^{\frac{1}{2}} \| (\widehat{\bLambda}^G)^{-1} (\bR^G)^\top (\beta^G)^\top \widetilde{\bar{\bZ}}^\star \|
\leq & \, \| (\widehat{\bLambda}^G)^{-1} \bD^{\frac{1}{2}} \| \, \| \bD^{-\frac{1}{2}} (\bR^G)^\top \bD^{\frac{1}{2}} \| \, w_n^{\frac{1}{2}} \| \bD^{-\frac{1}{2}} (\beta^G)^\top \widetilde{\bar{\bZ}}^\star \| \\
= & \, O_p\bigg(m_1^{-1} p_1^{\frac{1 + \vartheta_1}{2}} \cdot   \frac{m_1}{p_1} \varsigma_p^{\frac{1}{2}}\bigg)
= O_p\Big(p_1^{\frac{\vartheta_1 - 1}{2}} \varsigma_p^{\frac{1}{2}}\Big).
\end{align*}

For the second term, each row $1 \leq j \leq r_G$ satisfies
\begin{align*}
w_n^{\frac{1}{2}} (\widehat{\lambda}_j^G)^{-1} \| (\widehat{\beta}^G - \beta^G \bR^G)_{\cdot j}^\top \widetilde{\bar{\bZ}}^\star \|_2
\leq \Big((\widehat{\lambda}_j^G)^{-\frac{1}{2}} \| (\widehat{\beta}^G - \beta^G \bR^G)_{\cdot j} \|_2\Big)
\Big((\widehat{\lambda}_j^G)^{-\frac{1}{2}} w_n^{\frac{1}{2}} \| \widetilde{\bar{\bZ}}^\star \|\Big).
\end{align*}
By $\widehat{\lambda}_j^G \asymp_p m_1 p_1^{-\vartheta_{1,j}}$, $\phi_n = o(1)$, and $\phi_{G,n} = o(1)$, the $\ell_2$ bound above and the bound on $w_n \|\widetilde{\bar{\bZ}}^\star\|^2$ imply
\begin{align*}
\frac{\| (\widehat{\beta}^G - \beta^G \bR^G)_{\cdot j} \|_2^2}{\widehat{\lambda}_j^G}
= & \, O_p\big(n_\delta^{-\frac{1}{2}} \phi_{G,n} + p_1^{\vartheta_1 - 1} \varsigma_p\big), \\
\frac{w_n \| \widetilde{\bar{\bZ}}^\star \|^2}{\widehat{\lambda}_j^G}
= & \, O_p\big(\phi_{G,n} + p_1^{\vartheta_1 - 1} \varsigma_p\big).
\end{align*}

Thus,
\begin{align*}
w_n^{\frac{1}{2}} \| (\widehat{\bLambda}^G)^{-1} (\widehat{\beta}^G - \beta^G \bR^G)^\top \widetilde{\bar{\bZ}}^\star \|
= O_p\Big(p_1^{\frac{\vartheta_1 - 1}{2}} \varsigma_p^{\frac{1}{2}} + n_\delta^{-\frac{1}{4}} \phi_{G,n}\Big).
\end{align*}
Combining both terms proves \eqref{lemma2: G norm}.
\end{proof}

\noindent The second PCA step uses the residual returns after removing the fitted group component. We first bound the estimation error of this fitted group component.

\begin{lemma}\label{lemma: group common component error}
Suppose that the conditions of Lemma~\ref{GPCA G error} hold. Define the estimation error of the fitted group component as $\Delta^G = M_1 \widehat{\beta}^G \widehat{\bar{\bG}} - M_1 \beta^G \bar{\bG} \in \mathbb R^{p_1\times(n-k_n+2)}$.
Then
\begin{align*}
& w_n \| \bar{\bH} (\Delta^G)^\top \|_{\MAX}
= O_p(\phi_n),\\
& w_n \| \bar{\bZ}^{\star} (\Delta^G)^\top \|_{\MAX}
= O_p(\phi_n),\\
& w_n \| \Delta^G (\Delta^G)^\top \|_{\MAX}
= O_p(\phi_n).
\end{align*}
Moreover, we have
\begin{align}
(\beta^H)^\top \Delta^G
 & = 0.
\label{eq: betaH DG orth}
\end{align}
\end{lemma}

\begin{proof}[\bf Proof of Lemma \ref{lemma: group common component error}]
Since $w_n \|\widehat{\bar{\bG}}\|^2 = 1$, by Lemma~\ref{GPCA G error},
\begin{align*}
\Delta^G
= & M_1 (\widehat{\beta}^G - \beta^G \bR^G) \widehat{\bar{\bG}}
+ M_1 \beta^G \bR^G \big(\widehat{\bar{\bG}} - (\bR^G)^{-1} \bar{\bG}\big),\\
w_n \| \Delta^G (\Delta^G)^\top \|_{\MAX}
\leq & C \|\widehat{\beta}^G - \beta^G \bR^G\|_{\MAX}^2 w_n \|\widehat{\bar{\bG}}\|^2
+ C \|\beta^G \bR^G\|_{\MAX}^2 w_n \|\widehat{\bar{\bG}} - (\bR^G)^{-1} \bar{\bG}\|^2\\
= & O_p\big(\phi_n^2 + p_1^{\vartheta_1 - 1} \varsigma_p + n_\delta^{-\frac{1}{2}} \phi_{G,n}^2\big)
= O_p(\phi_n).
\end{align*}

For $w_n \|\bar{\bH} (\Delta^G)^\top\|_{\MAX}$ and $w_n \|\bar{\bZ}^{\star} (\Delta^G)^\top\|_{\MAX}$, write $\Delta^G = M_1 \sum_{l=1}^{r_G} \widehat{\beta}_{\cdot l}^G \widehat{\bar{\bG}}_{l\cdot} - M_1 \beta^G \bar{\bG}$ with $\widehat{\bar{\bG}}_{l\cdot} = (\widehat{\lambda}_l^G)^{-1} (\widehat{\beta}_{\cdot l}^G)^\top \widetilde{\bar{\bY}}^\star$. Since $\|P_1^\top \beta^G \bD^{-\frac{1}{2}}\| = O(\frac{m_1}{p_1})$, by similar arguments as in the proof of Lemma~\ref{lemma1: gpca pre-avg bias}(ii)--(iii), we have
\begin{align*}
w_n \big\| \bar{\bH} (\widetilde{\bar{\bZ}}^\star)^\top \beta^G \bD^{-\frac{1}{2}} \big\|_{\MAX}
= O_p\bigg(\frac{m_1}{p_1} \varsigma_p^{\frac{1}{2}} n_\delta^{-\frac{1}{2}} \sqrt{\log p_1}\bigg), \\
\big\| \big(w_n \bar{\bZ}^\star (\widetilde{\bar{\bZ}}^\star)^\top - \bGamma P_1^\top\big) \beta^G \bD^{-\frac{1}{2}} \big\|_{\MAX}
= O_p\bigg(\frac{m_1}{p_1} \varsigma_p^{\frac{1}{2}} n_\delta^{-\frac{1}{2}} \sqrt{\log p_1}\bigg).
\end{align*}

Using $\widehat{\beta}_{\cdot l}^G = \beta^G \bR_{\cdot l}^G + (\widehat{\beta}^G - \beta^G \bR^G)_{\cdot l}$, by Lemma~\ref{lemma: pca H pre-avg bias}(iv), (vi) and Lemma~\ref{GPCA G error}, we have
\begin{align*}
w_n \| \bar{\bH} (\widehat{\bar{\bG}}_{l\cdot})^\top \|_{\MAX}
\leq & \, (\widehat{\lambda}_l^G)^{-1} \Big(C w_n \| \bar{\bH} \bar{\bG}^\top \|_{\MAX} \| (\beta^G)^\top \widehat{\beta}_{\cdot l}^G \|_2 \\
& + w_n \| \bar{\bH} (\widetilde{\bar{\bZ}}^\star)^\top \beta^G \bD^{-\frac{1}{2}} \|_{\MAX} \|\bD^{\frac{1}{2}} \bR_{\cdot l}^G\|_1 \\
& + w_n \| \bar{\bH} (\widetilde{\bar{\bZ}}^\star)^\top \|_F \| (\widehat{\beta}^G - \beta^G \bR^G)_{\cdot l} \|_2\Big) \\
= & \, O_p\Big(n_\delta^{-\frac{1}{2}} \sqrt{\log p_1}
+ \phi_{G,n} n_\delta^{-\frac{1}{2}} \sqrt{\log p_1}
+ (\widetilde{\varsigma}_p^{\frac{1}{2}} \wedge 1) p_1^{\frac{\vartheta_1}{2}} n_\delta^{-\frac{1}{2}} \sqrt{\log p_1} \, p_1^{\vartheta_1 - 1} \varsigma_p\Big) \\
= & \, O_p(\phi_n),
\end{align*}
since $\big((\widetilde{\varsigma}_p^{\frac{1}{2}} \wedge 1) p_1^{\frac{\vartheta_1}{2}} n_\delta^{-\frac{1}{2}} \sqrt{\log p_1}\big)^2 = \phi_{G,n} n_\delta^{-\frac{1}{2}} \sqrt{\log p_1} = o(1)$. 

For $w_n \bar{\bZ}^\star (\widehat{\bar{\bG}}_{l\cdot})^\top$, using $\widetilde{\bar{\bY}}^\star = \beta^G \bar{\bG} + \widetilde{\bar{\bZ}}^\star$ and $\widehat{\beta}_{\cdot l}^G = \beta^G \bR_{\cdot l}^G + (\widehat{\beta}^G - \beta^G \bR^G)_{\cdot l}$, we decompose
\begin{align*}
w_n \bar{\bZ}^\star (\widehat{\bar{\bG}}_{l\cdot})^\top
= & \, w_n \bar{\bZ}^\star \bar{\bG}^\top (\beta^G)^\top \widehat{\beta}_{\cdot l}^G (\widehat{\lambda}_l^G)^{-1}
+ \big(w_n \bar{\bZ}^\star (\widetilde{\bar{\bZ}}^\star)^\top - \bGamma P_1^\top\big) \beta^G \bR_{\cdot l}^G (\widehat{\lambda}_l^G)^{-1} \\
& + \bGamma P_1^\top \beta^G \bR_{\cdot l}^G (\widehat{\lambda}_l^G)^{-1}
+ w_n \bar{\bZ}^\star (\widetilde{\bar{\bZ}}^\star)^\top (\widehat{\beta}^G - \beta^G \bR^G)_{\cdot l} (\widehat{\lambda}_l^G)^{-1} \\
= & \, \I^{Z} + \II^{Z} + \III^{Z} + \IV^{Z}.
\end{align*}

For $\I^{Z}$, by Lemma~\ref{lemma: pca H pre-avg bias}(v), $\|(\beta^G)^\top \widehat{\beta}_{\cdot l}^G\|_2 = O_p(m_1 p_1^{-\vartheta_{1,l}})$, and $\widehat{\lambda}_l^G \asymp_p m_1 p_1^{-\vartheta_{1,l}}$, we have
\begin{align*}
\| \I^{Z} \|_{\MAX}
\leq & \, w_n \| \bar{\bZ}^\star \bar{\bG}^\top \|_{\MAX} \| (\beta^G)^\top \widehat{\beta}_{\cdot l}^G \|_1 (\widehat{\lambda}_l^G)^{-1} \\
= & \, O_p\Big(n_\delta^{-\frac{1}{2}} \sqrt{\log p_1} \cdot m_1 p_1^{-\vartheta_{1,l}} \cdot m_1^{-1} p_1^{\vartheta_{1,l}}\Big)
= O_p\Big(n_\delta^{-\frac{1}{2}} \sqrt{\log p_1}\Big).
\end{align*}

For $\II^{Z}$, since $\|\bD^{\frac{1}{2}} \bR_{\cdot l}^G\|_1 = O_p(p_1^{\frac{1 - \vartheta_{1,l}}{2}})$ and $p_1^{\frac{\vartheta_1 - 1}{2}} \varsigma_p^{\frac{1}{2}} = o(1)$, we have
\begin{align*}
\| \II^{Z} \|_{\MAX}
\leq & \, \big\| \big(w_n \bar{\bZ}^\star (\widetilde{\bar{\bZ}}^\star)^\top - \bGamma P_1^\top\big) \beta^G \bD^{-\frac{1}{2}} \big\|_{\MAX} \|\bD^{\frac{1}{2}} \bR_{\cdot l}^G\|_1 (\widehat{\lambda}_l^G)^{-1} \\
= & \, O_p\bigg(\frac{m_1}{p_1} \varsigma_p^{\frac{1}{2}} n_\delta^{-\frac{1}{2}} \sqrt{\log p_1} \cdot p_1^{\frac{1 - \vartheta_{1,l}}{2}} \cdot m_1^{-1} p_1^{\vartheta_{1,l}}\bigg) \\
= & \, O_p\Big(p_1^{\frac{\vartheta_{1,l} - 1}{2}} \varsigma_p^{\frac{1}{2}} n_\delta^{-\frac{1}{2}} \sqrt{\log p_1}\Big)
= o_p\Big(n_\delta^{-\frac{1}{2}} \sqrt{\log p_1}\Big).
\end{align*}

For $\III^{Z}$, since $\|\bGamma\|_\infty = O_p( \varsigma_p)$, $\| P_1^\top \|_\infty \leq C m_1 / p_1$, and $\|\beta^G \bR_{\cdot l}^G\|_{\MAX} = O_p(1)$ by \eqref{eq:betaG-R0-inf}, we have
\begin{align*}
\| \III^{Z} \|_{\MAX}
\leq & \, \| \bGamma \|_\infty \| P_1^\top \|_\infty \| \beta^G \bR_{\cdot l}^G \|_{\MAX} (\widehat{\lambda}_l^G)^{-1} \\
= & \, O_p\bigg(\varsigma_p \cdot \frac{m_1}{p_1} \cdot   m_1^{-1} p_1^{\vartheta_{1,l}}\bigg)
= O_p\big(p_1^{\vartheta_{1,l} - 1} \varsigma_p\big).
\end{align*}

For $\IV^{Z}$, since $\max_a \|(\bGamma P_1^\top)_{a\cdot}\|_2 \leq \|P_1\| \max_a \|\bGamma_{a\cdot}\|_2 = O_p\big((\frac{m_1}{p_1})^{\frac{1}{2}} \varsigma_p^{\frac{1}{2}}\big)$, by Lemma~\ref{lemma: pca H pre-avg bias}(vii) and \eqref{lemma2: betaG MAX},
\begin{align*}
\| \IV^{Z} \|_{\MAX}
\leq & \, \Big(m_1^{\frac{1}{2}} \| w_n \bar{\bZ}^\star (\widetilde{\bar{\bZ}}^\star)^\top - \bGamma P_1^\top \|_{\MAX}
+ \max_a \| (\bGamma P_1^\top)_{a\cdot} \|_2\Big) \| (\widehat{\beta}^G - \beta^G \bR^G)_{\cdot l} \|_2 (\widehat{\lambda}_l^G)^{-1} \\
= & \, O_p\bigg(\Big(m_1^{\frac{1}{2}} (\widetilde{\varsigma}_p^{\frac{1}{2}} \wedge 1) n_\delta^{-\frac{1}{2}} \sqrt{\log p_1}
+ \Big(\frac{m_1}{p_1}\Big)^{\frac{1}{2}} \varsigma_p^{\frac{1}{2}}\Big) \\
& \qquad \times m_1^{\frac{1}{2}} \Big((\widetilde{\varsigma}_p^{\frac{1}{2}} \wedge 1) n_\delta^{-\frac{1}{2}} \sqrt{\log p_1}
+ p_1^{\frac{\vartheta_{1,l}}{2} - 1} \varsigma_p\Big) \cdot m_1^{-1} p_1^{\vartheta_{1,l}}\bigg) \\
= & \, O_p\Big(\phi_{G,n} n_\delta^{-\frac{1}{2}} \sqrt{\log p_1}
+ (\phi_{G,n} n_\delta^{-\frac{1}{2}} \sqrt{\log p_1})^{\frac{1}{2}} p_1^{\frac{\vartheta_{1,l} - 1}{2}} \varsigma_p^{\frac{1}{2}}
+ (p_1^{\vartheta_{1,l} - 1} \varsigma_p)^{\frac{3}{2}}\Big) \\
= & \, o_p(\phi_n),
\end{align*}
since $\phi_{G,n} = o(1)$, $p_1^{\vartheta_1 - 1} \varsigma_p = o(1)$, and $(n_\delta^{-\frac{1}{2}} \sqrt{\log p_1})^{\frac{1}{2}} (p_1^{\vartheta_{1,l} - 1} \varsigma_p)^{\frac{1}{2}} \leq \phi_n$. Combining $\I^{Z}$--$\IV^{Z}$, we have $w_n \| \bar{\bZ}^\star (\widehat{\bar{\bG}}_{l\cdot})^\top \|_{\MAX} = O_p(\phi_n)$. Multiplying by $\|\widehat{\beta}_{\cdot l}^G\|_{\MAX} = O_p(1)$ and summing over $l$, we obtain the first two bounds by Lemma~\ref{lemma: pca H pre-avg bias}.

Finally, by Assumption~\ref{asmp:Orthogonal},
\begin{align*}
(\beta^H)^\top \Delta^G
 & = (\beta^H)^\top M_1 (\widehat{\beta}^G \widehat{\bar{\bG}} - \beta^G \bar{\bG} )
= 0.
\end{align*}
\end{proof}

\begin{lemma}\label{lemma: H strong residual}
Suppose the conditions of Theorem~\ref{thm:factor loading} hold. For PCA applied to $\bar{\bY}^{\text{res}} = \bar{\bY}^{\star} - M_1 \widehat{\beta}^G \widehat{\bar{\bG}}$ under the factor normalization $w_n \widehat{\bar{\bH}} \widehat{\bar{\bH}}^\top = I_{r_H}$, there is an invertible rotation $\bR^H$ with $\|\bR^H\| = O_p(1)$ and $\|(\bR^H)^{-1}\| = O_p(1)$ such that
\begin{align*}
\| \widehat{\beta}^H - \beta^H \bR^H \|_{\MAX}
= & O_p(\phi_n),\\
w_n^{\frac{1}{2}} \| \widehat{\bar{\bH}} - (\bR^H)^{-1} \bar{\bH} \|
= & O_p\big(\phi_n + p_1^{-\frac{1}{2}} \varsigma_p^{\frac{1}{2}}\big).
\end{align*}
\end{lemma}

\begin{proof}[\bf Proof of Lemma \ref{lemma: H strong residual}]
Write the residual panel as $\bar{\bY}^{\text{res}} = \bar{\bY}^{\star} - M_1 \widehat{\beta}^G \widehat{\bar{\bG}} = \beta^H \bar{\bH} + \bar{\bU}^{H,\star}$, where $\bar{\bU}^{H,\star} = \bar{\bZ}^{\star} - \Delta^G$. Let $\widehat{\bLambda}^H$ be the diagonal matrix of the $r_H$ leading eigenvalues of $\widehat{\Sigma}^H = w_n \bar{\bY}^{\text{res}} (\bar{\bY}^{\text{res}})^\top$. Under the factor normalization in Algorithm~\ref{alg:GPCA}, we have $w_n \widehat{\bar{\bH}} \widehat{\bar{\bH}}^\top = I_{r_H}$, $\widehat{\beta}^H = w_n \bar{\bY}^{\text{res}} \widehat{\bar{\bH}}^\top$, $(\widehat{\beta}^H)^\top \widehat{\beta}^H = \widehat{\bLambda}^H$, and $\widehat{\bar{\bH}} = (\widehat{\bLambda}^H)^{-1} (\widehat{\beta}^H)^\top \bar{\bY}^{\text{res}}$. Define $\bR^H = w_n \bar{\bH} \widehat{\bar{\bH}}^\top = w_n \bar{\bH} (\bar{\bY}^{\text{res}})^\top \widehat{\beta}^H (\widehat{\bLambda}^H)^{-1}$.

By Lemmas~\ref{lemma: pca H pre-avg bias}(ii)--(iii) and~\ref{lemma: group common component error},
\begin{align*}
w_n \| \bar{\bH} (\bar{\bU}^{H,\star})^\top \|_{\MAX}
\leq & \, w_n \| \bar{\bH} (\bar{\bZ}^{\star})^\top \|_{\MAX}
+ w_n \| \bar{\bH} (\Delta^G)^\top \|_{\MAX}
= O_p(\phi_n), \\
\big\| w_n \bar{\bU}^{H,\star} (\bar{\bU}^{H,\star})^\top - \bGamma \big\|_{\MAX}
\leq & \, \big\| w_n \bar{\bZ}^{\star} (\bar{\bZ}^{\star})^\top - \bGamma \big\|_{\MAX}
+ 2 w_n \| \bar{\bZ}^{\star} (\Delta^G)^\top \|_{\MAX} \\
& + w_n \| \Delta^G (\Delta^G)^\top \|_{\MAX}
= O_p(\phi_n).
\end{align*}
Hence, by Assumption~\ref{asmp:sparsity},
\begin{align*}
\frac{w_n}{p_1} \| \bar{\bU}^{H,\star} \|^2
\leq \big\| w_n \bar{\bU}^{H,\star} (\bar{\bU}^{H,\star})^\top - \bGamma \big\|_{\MAX} + \frac{\|\bGamma\|}{p_1}
= O_p\big(\phi_n + p_1^{-1} \varsigma_p\big)
= O_p(\phi_n)
= o_p(1).
\end{align*}

By Assumption~\ref{asmp:factor strength}, Lemma~\ref{lemma: pca H pre-avg bias}(i), and Weyl's inequality, $\widehat{\lambda}_j^H \asymp_p p_1$ for $1 \leq j \leq r_H$, so $\|(\widehat{\bLambda}^H)^{-1}\| = O_p(p_1^{-1})$, $\|\widehat{\beta}^H\| = (\widehat{\lambda}_1^H)^{\frac{1}{2}} = O_p(p_1^{\frac{1}{2}})$, and $\|\widehat{\beta}^H\|_1 \leq p_1^{\frac{1}{2}} (\widehat{\lambda}_1^H)^{\frac{1}{2}} = O_p(p_1)$. Moreover, since $w_n \widehat{\bar{\bH}} \widehat{\bar{\bH}}^\top = I_{r_H}$, we have $\|\bR^H\| = \|w_n \bar{\bH} \widehat{\bar{\bH}}^\top\| \leq \|E^{\bar{H}}\|^{\frac{1}{2}} = O_p(1)$.

For the MAX-norm loading bound, we decompose
\begin{align*}
\widehat{\beta}^H - \beta^H \bR^H
= & \, w_n \bar{\bU}^{H,\star} \bar{\bH}^\top (\beta^H)^\top \widehat{\beta}^H (\widehat{\bLambda}^H)^{-1}
+ w_n \bar{\bU}^{H,\star} (\bar{\bU}^{H,\star})^\top \beta^H \bR^H (\widehat{\bLambda}^H)^{-1} \\
& + w_n \bar{\bU}^{H,\star} (\bar{\bU}^{H,\star})^\top (\widehat{\beta}^H - \beta^H \bR^H) (\widehat{\bLambda}^H)^{-1} \\
= & \, \I^{H} + \II^{H} + \III^{H}.
\end{align*}

For $\I^{H}$, note that $\|(\beta^H)^\top \widehat{\beta}^H\|_1 \leq r_H \|\beta^H\|_{\MAX} \|\widehat{\beta}^H\|_1 = O_p(p_1)$, so
\begin{align*}
\| \I^{H} \|_{\MAX}
\leq & \, w_n \| \bar{\bU}^{H,\star} \bar{\bH}^\top \|_{\MAX} \, \| (\beta^H)^\top \widehat{\beta}^H \|_1 \, \| (\widehat{\bLambda}^H)^{-1} \| \\
= & \, O_p\big(\phi_n \cdot p_1 \cdot p_1^{-1}\big)
= O_p(\phi_n).
\end{align*}

For $\II^{H}$, since $(\Delta^G)^\top \beta^H = 0$ by \eqref{eq: betaH DG orth}, we have $w_n \bar{\bU}^{H,\star} (\bar{\bU}^{H,\star})^\top \beta^H = (w_n \bar{\bZ}^\star (\bar{\bZ}^\star)^\top - \bGamma) \beta^H + \bGamma \beta^H - w_n \Delta^G (\bar{\bZ}^\star)^\top \beta^H$. By Assumption~\ref{asmp:bounded}, Assumption~\ref{asmp:sparsity}, Lemma~\ref{lemma: pca H pre-avg bias}(iii), and Lemma~\ref{lemma: group common component error},
\begin{align*}
\| \II^{H} \|_{\MAX}
\leq & \, \Big(\| w_n \bar{\bZ}^\star (\bar{\bZ}^\star)^\top - \bGamma \|_{\MAX} \|\beta^H\|_1
+ \|\bGamma\|_\infty \|\beta^H\|_{\MAX}
+ w_n \| \Delta^G (\bar{\bZ}^\star)^\top \|_{\MAX} \|\beta^H\|_1\Big) \\
& \times \|\bR^H\|_1 \|(\widehat{\bLambda}^H)^{-1}\| \\
= & \, O_p\Big(\big(n_\delta^{-\frac{1}{2}} \sqrt{\log p_1} \cdot p_1 + \varsigma_p + \phi_n \cdot p_1\big) \cdot p_1^{-1}\Big)
= O_p(\phi_n).
\end{align*}

For $\III^{H}$,
\begin{align*}
\| \III^{H} \|_{\MAX}
\leq & \, \Big(p_1 \| w_n \bar{\bU}^{H,\star} (\bar{\bU}^{H,\star})^\top - \bGamma \|_{\MAX} + \|\bGamma\|_\infty\Big) \|(\widehat{\bLambda}^H)^{-1}\| \, \|\widehat{\beta}^H - \beta^H \bR^H\|_{\MAX} \\
= & \, O_p\Big((p_1 \phi_n + \varsigma_p) \cdot p_1^{-1}\Big) \|\widehat{\beta}^H - \beta^H \bR^H\|_{\MAX}
= o_p(1) \|\widehat{\beta}^H - \beta^H \bR^H\|_{\MAX}.
\end{align*}
Combining all, we have $\|\widehat{\beta}^H - \beta^H \bR^H\|_{\MAX} = O_p(\phi_n)$ and hence $\|\widehat{\beta}^H - \beta^H \bR^H\|_F \leq (p_1 r_H)^{\frac{1}{2}} \|\widehat{\beta}^H - \beta^H \bR^H\|_{\MAX} = O_p(p_1^{\frac{1}{2}} \phi_n)$.

For the invertibility of $\bR^H$, since $(\widehat{\beta}^H)^\top \widehat{\beta}^H = \widehat{\bLambda}^H$ and $\|\beta^H \bR^H\|_F = O_p(p_1^{\frac{1}{2}})$, we have
\begin{align*}
& \Big\| (\bR^H)^\top \big(p_1^{-1} (\beta^H)^\top \beta^H\big) \bR^H - p_1^{-1} \widehat{\bLambda}^H \Big\| \\
\leq & \, p_1^{-1} \|\widehat{\beta}^H - \beta^H \bR^H\|_F^2
+ 2 p_1^{-1} \|\beta^H \bR^H\|_F \|\widehat{\beta}^H - \beta^H \bR^H\|_F \\
= & \, O_p\Big(p_1^{-1} \cdot p_1 \phi_n^2 + p_1^{-1} \cdot p_1^{\frac{1}{2}} \cdot p_1^{\frac{1}{2}} \phi_n\Big)
= O_p(\phi_n)
= o_p(1).
\end{align*}
By Assumption~\ref{asmp:factor strength} and $\widehat{\lambda}_j^H \asymp_p p_1$, both $p_1^{-1} (\beta^H)^\top \beta^H$ and $p_1^{-1} \widehat{\bLambda}^H$ have eigenvalues bounded above and away from zero in probability, so $\bR^H$ is invertible with probability tending to one and $\|(\bR^H)^{-1}\| = O_p(1)$.

Next, using $\widehat{\beta}^H = \beta^H \bR^H + (\widehat{\beta}^H - \beta^H \bR^H)$ and $(\beta^H)^\top \Delta^G = 0$, we have
\begin{align*}
\widehat{\bar{\bH}} - (\bR^H)^{-1} \bar{\bH}
= & \, (\widehat{\bLambda}^H)^{-1} (\bR^H)^\top (\beta^H)^\top \bar{\bZ}^{\star}
+ (\widehat{\bLambda}^H)^{-1} (\widehat{\beta}^H - \beta^H \bR^H)^\top \bar{\bU}^{H,\star} \\
& - (\widehat{\bLambda}^H)^{-1} (\widehat{\beta}^H)^\top (\widehat{\beta}^H - \beta^H \bR^H) (\bR^H)^{-1} \bar{\bH}.
\end{align*}
By Lemma~\ref{lemma: pca H pre-avg bias}(i), (viii) and the bounds above,
\begin{align*}
w_n^{\frac{1}{2}} \| \widehat{\bar{\bH}} - (\bR^H)^{-1} \bar{\bH} \|
\leq & \, \|(\widehat{\bLambda}^H)^{-1}\| \, \|\bR^H\| \, w_n^{\frac{1}{2}} \|(\beta^H)^\top \bar{\bZ}^{\star}\| \\
& + \|(\widehat{\bLambda}^H)^{-1}\| \, \|\widehat{\beta}^H - \beta^H \bR^H\|_F \, w_n^{\frac{1}{2}} \|\bar{\bU}^{H,\star}\| \\
& + \|(\widehat{\bLambda}^H)^{-1}\| \, \|\widehat{\beta}^H\| \, \|\widehat{\beta}^H - \beta^H \bR^H\|_F \, \|(\bR^H)^{-1}\| \, w_n^{\frac{1}{2}} \|\bar{\bH}\| \\
= & \, O_p\Big(p_1^{-1} \cdot   p_1^{\frac{1}{2}} \varsigma_p^{\frac{1}{2}}
+ p_1^{-1} \cdot p_1^{\frac{1}{2}} \phi_n \cdot p_1^{\frac{1}{2}} \phi_n^{\frac{1}{2}}
+ p_1^{-1} \cdot p_1^{\frac{1}{2}} \cdot p_1^{\frac{1}{2}} \phi_n \Big) \\
= & \, O_p\big(\phi_n + p_1^{-\frac{1}{2}} \varsigma_p^{\frac{1}{2}}\big).
\end{align*}
\end{proof}

\noindent Combining the group and global estimators from Algorithm~\ref{alg:GPCA}, define $r = r_G + r_H$, $\beta = [M_1 \beta^G, \beta^H]$, $\widehat{\beta} = [M_1 \widehat{\beta}^G, \widehat{\beta}^H]$, $\bar{\bF} = [\bar{\bG}^{\top}, \bar{\bH}^{\top}]^{\top}$, $\widehat{\bar{\bF}} = [\widehat{\bar{\bG}}^{\top}, \widehat{\bar{\bH}}^{\top}]^{\top}$, $\bR = \text{diag}(\bR^G, \bR^H)$, $\widehat{\bE} = w_n \widehat{\bar{\bF}} \widehat{\bar{\bF}}^\top$,
\begin{align*}
\bE_{\bar{F}}
= w_n \bar{\bF} \bar{\bF}^\top
= \begin{pmatrix}
E^{\bar{G}} & E^{\bar{G}\bar{H}}\\
E^{\bar{H}\bar{G}} & E^{\bar{H}}
\end{pmatrix},
\qquad
\bE^F
= \begin{pmatrix}
E^G & E^{GH}\\
E^{HG} & E^H
\end{pmatrix},
\qquad
\bE_R
= \bR^{-1} \bE_{\bar{F}} (\bR^{-1})^\top,
\end{align*}
where $E^{\bar{G}} = w_n \bar{\bG} \bar{\bG}^\top$, $E^{\bar{H}} = w_n \bar{\bH} \bar{\bH}^\top$, $E^{\bar{G}\bar{H}} = (E^{\bar{H}\bar{G}})^\top = w_n \bar{\bG} \bar{\bH}^\top$, and $E^{GH} = (E^{HG})^\top$ is the integrated covariance between $G$ and $H$.

\begin{lemma}\label{lemma: loading error F norm}
Suppose the conditions of Theorem~\ref{thm:factor loading} hold. Then
\begin{align*}
& (i) \quad \|\widehat{\beta} - \beta \bR \|_F^2
= O_p\big(p_1 \phi_n^2\big), \\
& (ii) \quad \| (\widehat{\beta} - \beta \bR) \widehat{\bE} (\widehat{\beta} - \beta \bR)^{\top} \|_{\Sigma}^2
= O_p\big(p_1 \phi_n^4\big), \\
& (iii) \quad \| \beta \bR \widehat{\bE} (\widehat{\beta} - \beta \bR)^{\top} \|_{\Sigma}^2
= O_p(\phi_n^2), \\
& (iv) \quad \| \beta (\bR \widehat{\bE} \bR^{\top} - \bE^F) \beta^{\top} \|_{\Sigma}^2
= O_p\big(p_1^{-1} \phi_n^2\big), \\
& (v) \quad \| \widehat{\bE} - \bE_R \|
= O_p(\phi_n).
\end{align*}
\end{lemma}

\begin{proof}[\bf Proof of Lemma \ref{lemma: loading error F norm}]
(i) By Assumption~\ref{asmp:clusters}, \eqref{lemma2: betaG MAX} of Lemma~\ref{GPCA G error}, and Lemma~\ref{lemma: H strong residual},
\begin{align*}
\|\widehat{\beta} - \beta \bR \|_F^2
= & \, \|M_1 (\widehat{\beta}^G - \beta^G \bR^G)\|_F^2 + \|\widehat{\beta}^H - \beta^H \bR^H\|_F^2 \\
\leq & \, c_2 \frac{p_1}{m_1} \|\widehat{\beta}^G - \beta^G \bR^G\|_F^2 + \|\widehat{\beta}^H - \beta^H \bR^H\|_F^2
= O_p\big(p_1 \phi_n^2\big).
\end{align*}

(ii) Since $\|\Sigma^{-1}\| = O(1)$ by Assumption~\ref{asmp:sparsity}, and $w_n \widehat{\bar{\bG}} \widehat{\bar{\bG}}^\top = I_{r_G}$ and $w_n \widehat{\bar{\bH}} \widehat{\bar{\bH}}^\top = I_{r_H}$ imply $\|\widehat{\bE}\| \leq 2$, we have
\begin{align*}
\| (\widehat{\beta} - \beta \bR) \widehat{\bE} (\widehat{\beta} - \beta \bR)^{\top} \|_{\Sigma }^2
\leq p_1^{-1} \| \Sigma^{-1} \|^2 \| \widehat{\beta} - \beta \bR \|_F^4 \| \widehat{\bE} \|^2
= O_p\big(p_1 \phi_n^4\big).
\end{align*}

(iii) By Assumptions~\ref{asmp:Orthogonal} and~\ref{asmp:factor strength}, $\|(\bE^F)^{-1}\| = O(1)$. Since $\Sigma \succeq \beta \bE^F \beta^\top$, we have $\beta^\top \Sigma^{-1} \beta \preceq (\bE^F)^{-1}$ and hence $\|\beta^\top \Sigma^{-1} \beta\| = O(1)$. Thus,
\begin{align*}
\| \beta \bR \widehat{\bE} (\widehat{\beta} - \beta \bR)^{\top} \|_{\Sigma}^2 
= & \, p_1^{-1} \operatorname{tr}\big( \bR \widehat{\bE} (\widehat{\beta} - \beta \bR)^{\top} \Sigma^{-1} (\widehat{\beta} - \beta \bR) \widehat{\bE} \bR^{\top} \beta^{\top} \Sigma^{-1} \beta \big) \\
\leq & \, p_1^{-1} \| \bR \|^2 \| \widehat{\bE} \|^2 \| \beta^{\top} \Sigma^{-1} \beta \| \| \Sigma^{-1} \| \| \widehat{\beta} - \beta \bR \|_F^2
= O_p(\phi_n^2).
\end{align*}

(iv)--(v) Since $\|\beta^{\top} \Sigma^{-1} \beta \| = O(1)$, we have
\begin{align*}
\| \beta (\bR \widehat{\bE} \bR^{\top} - \bE^F) \beta^{\top} \|_{\Sigma}^2
= p_1^{-1} \| \Sigma^{-\frac{1}{2}} \beta (\bR \widehat{\bE} \bR^{\top} - \bE^F) \beta^{\top} \Sigma^{-\frac{1}{2}} \|_F^2
\leq C p_1^{-1} \| \bR \widehat{\bE} \bR^{\top} - \bE^F \|_F^2.
\end{align*}
By the triangle inequality, $\| \bR \widehat{\bE} \bR^{\top} - \bE^F \|_F \leq \| \bR \widehat{\bE} \bR^{\top} - \bE_{\bar{F}} \|_F + \| \bE_{\bar{F}} - \bE^F \|_F$, where $\| \bE_{\bar{F}} - \bE^F \|_F = O_p(n_\delta^{-\frac{1}{2}} \sqrt{\log p_1})$ by Lemmas~\ref{lemma1: gpca pre-avg bias}(i) and~\ref{lemma: pca H pre-avg bias}(i),(iv). We decompose $\bR \widehat{\bE} \bR^{\top} - \bE_{\bar{F}}$ blockwise as
\begin{align*}
\bR \widehat{\bE} \bR^{\top} - \bE_{\bar{F}}
= \begin{pmatrix}
w_n \bR^G \widehat{\bar{\bG}} \widehat{\bar{\bG}}^\top (\bR^G)^\top - E^{\bar{G}}
& w_n \bR^G \widehat{\bar{\bG}} \widehat{\bar{\bH}}^\top (\bR^H)^\top - E^{\bar{G}\bar{H}} \\
w_n \bR^H \widehat{\bar{\bH}} \widehat{\bar{\bG}}^\top (\bR^G)^\top - E^{\bar{H}\bar{G}}
& w_n \bR^H \widehat{\bar{\bH}} \widehat{\bar{\bH}}^\top (\bR^H)^\top - E^{\bar{H}}
\end{pmatrix}.
\end{align*}

For the top-left block, since $\bR^G = w_n \bar{\bG} \widehat{\bar{\bG}}^\top$, $w_n \widehat{\bar{\bG}} \widehat{\bar{\bG}}^\top = I_{r_G}$, and $(\bar{\bG} - \bR^G \widehat{\bar{\bG}}) \widehat{\bar{\bG}}^\top = 0$, we have
\begin{align}
E^{\bar{G}} - \bR^G (\bR^G)^\top
= w_n (\bar{\bG} - \bR^G \widehat{\bar{\bG}}) (\bar{\bG} - \bR^G \widehat{\bar{\bG}})^\top.
\label{eq:G-cov-identity}
\end{align}
By Lemma~\ref{GPCA G error},
\begin{align*}
\| w_n \bR^G \widehat{\bar{\bG}} \widehat{\bar{\bG}}^\top (\bR^G)^\top - E^{\bar{G}} \|
= & \, \| \bR^G (\bR^G)^\top - E^{\bar{G}} \|
\leq w_n \|\bR^G\|^2 \| \widehat{\bar{\bG}} - (\bR^G)^{-1} \bar{\bG} \|^2 \\
= & \, O_p\big(p_1^{\vartheta_1 - 1} \varsigma_p + n_\delta^{-\frac{1}{2}} \phi_{G,n}^2\big)
= O_p(\phi_n).
\end{align*}

For the bottom-right block, just as in \eqref{eq:G-cov-identity}, we have $E^{\bar{H}} - \bR^H (\bR^H)^\top = w_n (\bar{\bH} - \bR^H \widehat{\bar{\bH}}) (\bar{\bH} - \bR^H \widehat{\bar{\bH}})^\top$. By Lemma~\ref{lemma: H strong residual},
\begin{align*}
\| w_n \bR^H \widehat{\bar{\bH}} \widehat{\bar{\bH}}^\top (\bR^H)^\top - E^{\bar{H}} \|
= & \, \| \bR^H (\bR^H)^\top - E^{\bar{H}} \|
\leq w_n \|\bR^H\|^2 \| \widehat{\bar{\bH}} - (\bR^H)^{-1} \bar{\bH} \|^2 \\
= & \, O_p\big(\phi_n^2 + p_1^{-1} \varsigma_p\big)
= O_p(\phi_n).
\end{align*}

For the off-diagonal blocks, using $\widehat{\bar{\bH}} = (\widehat{\bLambda}^H)^{-1} (\widehat{\beta}^H)^\top (\beta^H \bar{\bH} + \bar{\bZ}^\star - \Delta^G)$ and $w_n \Delta^G \widehat{\bar{\bG}}^\top = M_1 (\widehat{\beta}^G - \beta^G \bR^G)$, we have
\begin{align*}
w_n \widehat{\bar{\bH}} \widehat{\bar{\bG}}^\top
= (\widehat{\bLambda}^H)^{-1} (\widehat{\beta}^H)^\top
\Big(\beta^H w_n \bar{\bH} \widehat{\bar{\bG}}^\top
+ w_n \bar{\bZ}^\star \widehat{\bar{\bG}}^\top
- M_1 (\widehat{\beta}^G - \beta^G \bR^G)\Big).
\end{align*}
By Lemma~\ref{GPCA G error}, the proof of Lemma~\ref{lemma: group common component error}, and the proof of Lemma~\ref{lemma: H strong residual},
\begin{align*}
w_n \|\widehat{\bar{\bH}} \widehat{\bar{\bG}}^\top\|_{\MAX}
\leq & \, \|(\widehat{\bLambda}^H)^{-1}\| \, \|\widehat{\beta}^H\|_1
\Big(r_H \|\beta^H\|_{\MAX} w_n \|\bar{\bH} \widehat{\bar{\bG}}^\top\|_{\MAX} \\
& + w_n \|\bar{\bZ}^\star \widehat{\bar{\bG}}^\top\|_{\MAX}
+ \|\widehat{\beta}^G - \beta^G \bR^G\|_{\MAX}\Big) \\
= & \, O_p(p_1^{-1} \cdot p_1 \cdot \phi_n)
= O_p(\phi_n).
\end{align*}
Together with $\|\bR^G\| = O_p(1)$, $\|\bR^H\| = O_p(1)$, and $\|E^{\bar{H}\bar{G}}\| = O_p(\phi_n)$ by Lemma~\ref{lemma: pca H pre-avg bias}(iv), we obtain
\begin{align*}
\| w_n \bR^H \widehat{\bar{\bH}} \widehat{\bar{\bG}}^\top (\bR^G)^\top - E^{\bar{H}\bar{G}} \|
\leq \|\bR^H\| \|\bR^G\| \, w_n \|\widehat{\bar{\bH}} \widehat{\bar{\bG}}^\top\| + \|E^{\bar{H}\bar{G}}\|
= O_p(\phi_n).
\end{align*}

Combining all blocks, we have $\| \bR \widehat{\bE} \bR^{\top} - \bE_{\bar{F}} \|_F = O_p(\phi_n)$. Since $\|\bR^{-1}\| = O_p(1)$, we obtain
\begin{align*}
\| \widehat{\bE} - \bE_R \|
= \| \bR^{-1} (\bR \widehat{\bE} \bR^{\top} - \bE_{\bar{F}}) (\bR^{-1})^\top \|
= O_p(\phi_n).
\end{align*}

Since $\| \bR \widehat{\bE} \bR^{\top} - \bE^F \|_F = O_p(\phi_n)$, we prove (iv).

\end{proof}

\subsection{Proof of Theorem~\ref{thm:factor loading}}

\begin{proof}[\bf Proof of Theorem \ref{thm:factor loading}]
By Lemma~\ref{GPCA G error}, $\bR^G$ is invertible with probability tending to one, with $\|\bR^G\| = O_p(1)$ and $\|(\bR^G)^{-1}\| = O_p(1)$, and \eqref{eq:thm betaG}--\eqref{eq:thm G} follow directly from \eqref{lemma2: betaG col} and \eqref{lemma2: G norm} since $\vartheta_{1,l} \leq \vartheta_1$. The global loading and factor bounds and the properties of $\bR^H$ follow from Lemma~\ref{lemma: H strong residual}.
\end{proof}

\subsection{Proof of Theorem~\ref{thm:L MAX erorr}}

\begin{proof}[\bf Proof of Theorem \ref{thm:L MAX erorr}]
\noindent\textbf{For \eqref{eq: LG MAX norm}}, since $\widehat{\bL}^{\widetilde{G}} = \widehat{\beta}^G (\widehat{\beta}^G)^\top$ and $\bL^{\widetilde{G}} = \beta^G E^G (\beta^G)^\top$, we decompose
\begin{align*}
\widehat{\bL}^{\widetilde{G}} - \bL^{\widetilde{G}}
= & \, (\widehat{\beta}^G - \beta^G \bR^G) (\widehat{\beta}^G - \beta^G \bR^G)^\top
+ \beta^G \bR^G (\widehat{\beta}^G - \beta^G \bR^G)^\top
+ (\widehat{\beta}^G - \beta^G \bR^G) (\beta^G \bR^G)^\top \\
& + \beta^G \big(\bR^G (\bR^G)^\top - E^{\bar{G}}\big) (\beta^G)^\top
+ \beta^G \big(E^{\bar{G}} - E^G\big) (\beta^G)^\top \\
= & \, \I^{L} + \II^{L} + (\II^{L})^\top + \III^{L}
+ \beta^G \big(E^{\bar{G}} - E^G\big) (\beta^G)^\top.
\end{align*}
By \eqref{eq:betaG-R0-inf} and \eqref{lemma2: betaG col},
\begin{align*}
\|\I^{L}\|_{\MAX}
\leq & \, r_G \|\widehat{\beta}^G - \beta^G \bR^G\|_{\MAX}^2
= o_p\Big((\widetilde{\varsigma}_p^{\frac{1}{2}} \wedge 1) n_\delta^{-\frac{1}{2}} \sqrt{\log p_1}
+ p_1^{\vartheta_1 - 1} \varsigma_p\Big), \\
\|\II^{L}\|_{\MAX}
\leq & \, r_G \|\beta^G \bR^G\|_{\MAX} \|\widehat{\beta}^G - \beta^G \bR^G\|_{\MAX}
= O_p\Big((\widetilde{\varsigma}_p^{\frac{1}{2}} \wedge 1) n_\delta^{-\frac{1}{2}} \sqrt{\log p_1}
+ p_1^{\vartheta_1 - 1} \varsigma_p\Big).
\end{align*}
For $\III^{L}$, by Assumption~\ref{asmp:bounded}, \eqref{eq:G-cov-identity}, and Lemma~\ref{GPCA G error},
\begin{align*}
\|\III^{L}\|_{\MAX}
\leq & \, r_G^2 \|\beta^G\|_{\MAX}^2 \|\bR^G (\bR^G)^\top - E^{\bar{G}}\|
\leq C \|\bR^G\|^2 w_n \|\widehat{\bar{\bG}} - (\bR^G)^{-1} \bar{\bG}\|^2 \\
= & \, O_p\big(p_1^{\vartheta_1 - 1} \varsigma_p + n_\delta^{-\frac{1}{2}} \phi_{G,n}^2\big)
= O_p\big(p_1^{\vartheta_1 - 1} \varsigma_p\big) + o_p\big(n_\delta^{-\frac{1}{2}}\big).
\end{align*}
For the last term, since $r_G$ is fixed and $\|\beta^G\|_{\MAX} \leq C$, by the proof of Lemma~\ref{lemma1: gpca pre-avg bias}(i),
\begin{align*}
\| \beta^G (E^{\bar{G}} - E^G) (\beta^G)^\top \|_{\MAX}
\leq r_G^2 \|\beta^G\|_{\MAX}^2 \| E^{\bar{G}} - E^G \|_{\MAX}
= O_p\big(n_\delta^{-\frac{1}{2}}\big).
\end{align*}
Combining these bounds, we obtain \eqref{eq: LG MAX norm}.

\noindent\textbf{For \eqref{eq: LH MAX norm}}, by Lemma~\ref{lemma: pca H pre-avg bias}(i) and the proof of Lemma~\ref{lemma: loading error F norm},
\begin{align*}
\| \bR^H (\bR^H)^\top - E^H \|
\leq \| \bR^H (\bR^H)^\top - E^{\bar{H}} \| + \| E^{\bar{H}} - E^H \|
= O_p(\phi_n).
\end{align*}
Thus, by $\widehat{\bL}^H = \widehat{\beta}^H (\widehat{\beta}^H)^\top$ and Lemma~\ref{lemma: H strong residual},
\begin{align*}
\| \widehat{\bL}^H - \bL^H \|_{\MAX}
\leq & \, C \| \widehat{\beta}^H - \beta^H \bR^H \|_{\MAX} \big(\| \widehat{\beta}^H \|_{\MAX} + \| \beta^H \bR^H \|_{\MAX}\big) \\
& + C \| \beta^H \|_{\MAX}^2 \| \bR^H (\bR^H)^\top - E^H \|
= O_p(\phi_n).
\end{align*}

Under Assumption~\ref{asmp:Orthogonal}, $E^{GH} = 0$ and $\bL = \bL^G + \bL^H$. Writing $\widehat{\bL} = \widehat{\bL}^G + \widehat{\bL}^H + \widehat{\bL}^{GH} + (\widehat{\bL}^{GH})^\top$ with $\widehat{\bL}^{GH} = w_n M_1 \widehat{\beta}^G \widehat{\bar{\bG}} \widehat{\bar{\bH}}^\top (\widehat{\beta}^H)^\top$, by Lemmas~\ref{GPCA G error} and~\ref{lemma: H strong residual} and the proof of Lemma~\ref{lemma: loading error F norm}, we have
\begin{align*}
\| \widehat{\bL}^{GH} \|_{\MAX}
\leq r_G r_H \|\widehat{\beta}^G\|_{\MAX} \|\widehat{\beta}^H\|_{\MAX} w_n \|\widehat{\bar{\bG}} \widehat{\bar{\bH}}^\top\|_{\MAX}
= O_p(\phi_n).
\end{align*}
Combining this with \eqref{eq: LG MAX norm} and the bound on $\|\widehat{\bL}^H - \bL^H\|_{\MAX}$, we obtain
\begin{align*}
\| \widehat{\bL} - \bL \|_{\MAX}
\leq \| \widehat{\bL}^{G} - \bL^G \|_{\MAX}
+ \| \widehat{\bL}^{H} - \bL^H \|_{\MAX}
+ 2 \| \widehat{\bL}^{GH} \|_{\MAX}
= O_p(\phi_n).
\end{align*}
\end{proof}

\paragraph{\textit{Direct-PCA bound in Remark~\ref{rem:direct-pca}.}}
For the oracle group-only panel $\bar{\bY}^{\star} - \beta^H \bar{\bH} = M_1 \beta^G \bar{\bG} + \bar{\bZ}^{\star}$, setting $m_1 = p_1$ and replacing $M_1, P_1, \beta^G$ with $I_{p_1}, I_{p_1}, M_1 \beta^G$, we have $\widetilde{\varsigma}_p = \varsigma_p \gtrsim 1$, so $\widetilde{\varsigma}_p \wedge 1 \asymp 1$ and $\phi_{G,n} \asymp p_1^{\vartheta_1} n_\delta^{-\frac{1}{2}} \sqrt{\log p_1}$. By Assumptions~\ref{asmp:clusters} and~\ref{asmp:factor strength}, $\bD^{-\frac{1}{2}} (M_1 \beta^G)^\top M_1 \beta^G \bD^{-\frac{1}{2}}$ has eigenvalues bounded above and away from zero.

The condition $\phi_{G,n} = o(1)$ thus reduces to $p_1^{\vartheta_1} n_\delta^{-\frac{1}{2}} \sqrt{\log p_1} = o(1)$. Applying the proof of \eqref{eq: LG MAX norm} with $m_1 = p_1$, we obtain
\begin{align*}
\| \widehat{\bL}^G_{\text{PCA}} - \bL^G \|_{\MAX}
= O_p(\phi_n).
\end{align*}

\subsection{Proof of Theorem~\ref{thm:COV hat}}

Before proving Theorem~\ref{thm:COV hat}, we establish the error bounds for the thresholded idiosyncratic covariance estimator $\widehat{\bGamma}^S$.

\begin{lemma}[Error bounds for $\widehat{\bGamma}^S$] \label{lem:sparsity part norm}
Suppose the conditions of Theorem~\ref{thm:factor loading} hold. Then
\begin{align}
\| \widehat{\bGamma}^S - \bGamma \|_{\text{MAX}}
= & O_p(\phi_n), \label{Gamma MAX norm} \\
\| \widehat{\bGamma}^S - \bGamma \|
= & O_p\big(\varsigma_p \phi_n^{1-q}\big). \label{Gamma L2 norm}
\end{align}
Moreover, if in addition $\varsigma_p \phi_n^{1-q} = o(1)$ holds, then $\lambda_{\min} (\widehat{\bGamma}^S)$ is bounded away from $0$ with probability approaching $1$, and
\begin{equation}
\| (\widehat{\bGamma}^S)^{-1} - \bGamma^{-1} \| = O_p\big(\varsigma_p \phi_n^{1-q}\big).
\end{equation}
\end{lemma}

\begin{proof}[\bf Proof of Lemma~\ref{lem:sparsity part norm}]
\noindent\textbf{For \eqref{Gamma MAX norm}}, note that $\bar{\bY}^{\star} - \widehat{\bar{\bY}} = \bar{\bY}^{\text{res}} - \widehat{\beta}^H \widehat{\bar{\bH}}$. Since $\widehat{\beta}^H = w_n \bar{\bY}^{\text{res}} \widehat{\bar{\bH}}^\top$ and $w_n \widehat{\bar{\bH}} \widehat{\bar{\bH}}^\top = I_{r_H}$, we have $\widehat{\bGamma} = \widehat{\Sigma}^H - \widehat{\bL}^H$. Using $\bar{\bY}^{\text{res}} = \beta^H \bar{\bH} + \bar{\bU}^{H,\star}$ and the bounds $w_n \|\bar{\bH} (\bar{\bU}^{H,\star})^\top\|_{\MAX} = O_p(\phi_n)$ and $\|w_n \bar{\bU}^{H,\star} (\bar{\bU}^{H,\star})^\top - \bGamma\|_{\MAX} = O_p(\phi_n)$ from the proof of Lemma~\ref{lemma: H strong residual}, we obtain
\begin{align*}
& \| \widehat{\Sigma}^H - \beta^H E^{\bar{H}} (\beta^H)^\top - \bGamma \|_{\MAX} \\
\leq & \, 2 r_H \|\beta^H\|_{\MAX} w_n \|\bar{\bH} (\bar{\bU}^{H,\star})^\top\|_{\MAX}  + \|w_n \bar{\bU}^{H,\star} (\bar{\bU}^{H,\star})^\top - \bGamma\|_{\MAX} \\
= & \, O_p( \phi_n + \phi_n)
= O_p(\phi_n).
\end{align*}
Hence, by Lemma~\ref{lemma: pca H pre-avg bias}(i) and \eqref{eq: LH MAX norm} of Theorem~\ref{thm:L MAX erorr},
\begin{align*}
\| \widehat{\bGamma} - \bGamma \|_{\MAX}
\leq & \, \|\widehat{\Sigma}^H - \beta^H E^{\bar{H}} (\beta^H)^\top - \bGamma\|_{\MAX}
+ r_H^2 \|\beta^H\|_{\MAX}^2 \|E^{\bar{H}} - E^H\|_{\MAX} \\
& + \|\widehat{\bL}^H - \bL^H\|_{\MAX} \\
= & \, O_p\Big(\phi_n +  n_\delta^{-\frac{1}{2}} \sqrt{\log p_1} + \phi_n\Big)
= O_p(\phi_n).
\end{align*}

Since $\|\widehat{\bGamma} - \bGamma\|_{\MAX} = O_p(\phi_n) = o_p(1)$, Assumptions~\ref{asmp:bounded} and~\ref{asmp:sparsity} imply $\max_i \widehat{\bGamma}_{ii} = O_p(1)$ and $\min_i \widehat{\bGamma}_{ii} \geq c_\Gamma / 2$ with probability tending to one, where $c_\Gamma > 0$ satisfies $\lambda_{\min}(\bGamma) \geq c_\Gamma$. Let $\varsigma_{\text{row}}$ denote the largest integer not exceeding the per-row nonzero bound $C \varsigma_p \phi_n^{-q}$ from Section~\ref{sec:theoretical}; since $C \geq 1$, $\varsigma_p \geq 1$, and $\phi_n = o(1)$, we have $\varsigma_{\text{row}} \asymp \varsigma_p \phi_n^{-q}$. When $\lambda_n > 0$ and $\min_i \widehat{\bGamma}_{ii} \geq c_\Gamma / 2$, there is a row $i$ with at least $\varsigma_{\text{row}}$ off-diagonal entries satisfying $|\widehat{\bGamma}_{ij}| \geq \lambda_{ij} \geq c_\Gamma \lambda_n / 2$. Among these off-diagonal entries, at least one satisfies $|\bGamma_{ij}|^q \leq \Psi_\sigma \varsigma_p / \varsigma_{\text{row}}$ when $q \in (0,1)$ by Assumption~\ref{asmp:sparsity}, and $\bGamma_{ij} = 0$ with probability tending to one when $q = 0$ since $\bGamma_{ii} \geq c_\Gamma > 0$. For this entry,
\begin{align*}
\frac{c_\Gamma}{2} \lambda_n
\leq |\widehat{\bGamma}_{ij}|
\leq \|\widehat{\bGamma} - \bGamma\|_{\MAX} + |\bGamma_{ij}|,
\end{align*}
so $\lambda_n = O_p(\phi_n)$ since $\varsigma_{\text{row}} \asymp \varsigma_p \phi_n^{-q}$ and $\Psi_\sigma = O_p(1)$. Hence $\max_{i \neq j} \lambda_{ij} = O_p(\phi_n)$, and by \eqref{eq:threshold},
\begin{align*}
\|\widehat{\bGamma}^S - \bGamma\|_{\MAX}
\leq \max_{i\neq j} \lambda_{ij} + \|\widehat{\bGamma} - \bGamma\|_{\MAX}
= O_p(\phi_n),
\end{align*}
proving \eqref{Gamma MAX norm}.

\noindent\textbf{For \eqref{Gamma L2 norm}}, each row of $\widehat{\bGamma}^S$ has at most $\varsigma_{\text{row}}$ nonzero entries, and $|\bGamma_{ij}| \leq \|\widehat{\bGamma}^S - \bGamma\|_{\MAX}$ whenever $\widehat{\bGamma}_{ij}^S = 0$. Since $\widehat{\bGamma}^S - \bGamma$ is symmetric, by Assumption~\ref{asmp:sparsity} and \eqref{Gamma MAX norm}, we have
\begin{align*}
\|\widehat{\bGamma}^S - \bGamma\|
\leq & \, \|\widehat{\bGamma}^S - \bGamma\|_1 
\leq  \, \varsigma_{\text{row}} \|\widehat{\bGamma}^S - \bGamma\|_{\MAX}
+ \Psi_\sigma \varsigma_p \|\widehat{\bGamma}^S - \bGamma\|_{\MAX}^{1-q} \\
= & \, O_p\big(\varsigma_p \phi_n^{1-q}\big).
\end{align*}

Moreover, since $\lambda_{\min}(\bGamma) \geq c_\Gamma > 0$ and $\varsigma_p \phi_n^{1-q} = o(1)$, by Weyl's inequality we have $\lambda_{\min}(\widehat{\bGamma}^S) \geq c_\Gamma - o_p(1)$. As a result, we have
\begin{align*}
\| (\widehat{\bGamma}^S)^{-1} - \bGamma^{-1} \| 
= & \, \| (\widehat{\bGamma}^S)^{-1} (\bGamma - \widehat{\bGamma}^S) \bGamma^{-1} \|
\leq \lambda_{\min} (\bGamma)^{-1} \lambda_{\min} (\widehat{\bGamma}^S)^{-1} \| \bGamma - \widehat{\bGamma}^S \| \\
= & \, O_p\big(\varsigma_p \phi_n^{1-q}\big).
\end{align*}
\end{proof}

\begin{proof}[\bf Proof of Theorem \ref{thm:COV hat}]
\noindent\textbf{For \eqref{Sigma MAX norm}}, by Theorem~\ref{thm:L MAX erorr} and Lemma~\ref{lem:sparsity part norm}, we have
\begin{align*}
\| \widehat{\Sigma}_{\text{GPCA}} - \Sigma \|_{\text{MAX}}
\leq \| \widehat{\bL}_{\text{GPCA}} - \bL \|_{\text{MAX}}
+ \| \widehat{\bGamma}^S - \bGamma \|_{\text{MAX}}
= O_p(\phi_n + \phi_n)
= O_p(\phi_n).
\end{align*}

\noindent\textbf{For \eqref{Sigma Sigma norm}}, write $\widehat{\Sigma}_{\text{GPCA}} = \widehat{\beta} \widehat{\bE} \widehat{\beta}^{\top} + \widehat{\bGamma}^S$ and $\Sigma = \beta \bE^F \beta^{\top} + \bGamma$. Since $\|\Sigma^{-1}\| \leq \|\bGamma^{-1}\| = O(1)$, by \eqref{Gamma MAX norm} and the row sum bound in the proof of \eqref{Gamma L2 norm}, we have
\begin{align*}
\|\widehat{\bGamma}^S - \bGamma\|_\Sigma^2
\leq & \, C p_1^{-1} \|\widehat{\bGamma}^S - \bGamma\|_F^2 
\leq \, C \|\widehat{\bGamma}^S - \bGamma\|_{\MAX}
\max_{1 \leq i \leq p_1} \sum_{j=1}^{p_1} |\widehat{\bGamma}_{ij}^S - \bGamma_{ij}| \\
= & O_p\big(\phi_n \cdot \varsigma_p \phi_n^{1-q}\big)
= O_p\big(\varsigma_p \phi_n^{2-q}\big).
\end{align*}
By the triangle inequality and Lemma~\ref{lemma: loading error F norm}, we have
\begin{align*}
\|\widehat{\Sigma}_{\text{GPCA}} - \Sigma \|_{\Sigma}^2
\leq & C \Big[ \|(\widehat{\beta} - \beta \bR) \widehat{\bE} (\widehat{\beta} - \beta \bR)^{\top} \|_{\Sigma}^2
+ \|\beta \bR \widehat{\bE} (\widehat{\beta} - \beta \bR)^{\top} \|_{\Sigma}^2 \\
& + \|\beta(\bR \widehat{\bE} \bR^\top - \bE^F) \beta^\top \|_{\Sigma}^2
+ \|\widehat{\bGamma}^S - \bGamma \|_{\Sigma}^2 \Big] \\
= & O_p\Big(p_1 \phi_n^4 + \phi_n^2 + p_1^{-1} \phi_n^2 + \varsigma_p \phi_n^{2-q}\Big)
= O_p\big(p_1 \phi_n^4 + \varsigma_p \phi_n^{2-q}\big),
\end{align*}
since $\varsigma_p \gtrsim 1$ under Assumption~\ref{asmp:sparsity} implies $\phi_n^2 + p_1^{-1} \phi_n^2 \lesssim \varsigma_p \phi_n^{2-q}$. Taking square roots proves \eqref{Sigma Sigma norm}.

\noindent\textbf{For \eqref{Sigma inverse norm}}, since $\varsigma_p \phi_n^{1-q} = o(1)$, by Lemma~\ref{lem:sparsity part norm}, we have $\lambda_{\min}(\widehat{\Sigma}_{\text{GPCA}}) \geq \lambda_{\min}(\widehat{\bGamma}^S) \geq c_\Gamma - o_p(1)$ and hence $\|\widehat{\Sigma}_{\text{GPCA}}^{-1}\| = O_p(1)$. Let $\bE_{F,R} = \bR^{-1} \bE^F (\bR^{-1})^\top$ and $\bD_F = \text{diag}(\bD, p_1 I_{r_H})$, so that $\Sigma = \beta \bR \bE_{F,R} \bR^\top \beta^\top + \bGamma$ and
\begin{align*}
\widehat{\Sigma}_{\text{GPCA}} - \Sigma
= & \, \widehat{\bGamma}^S - \bGamma
+ (\widehat{\beta} - \beta \bR) \bE_{F,R} \bR^\top \beta^\top \\
& + \widehat{\beta} (\widehat{\bE} - \bE_{F,R}) \bR^\top \beta^\top
+ \widehat{\beta} \widehat{\bE} (\widehat{\beta} - \beta \bR)^\top.
\end{align*}
Therefore,
\begin{align*}
& \| \widehat{\Sigma}_{\text{GPCA}}^{-1} - \Sigma^{-1} \|
= \| \widehat{\Sigma}_{\text{GPCA}}^{-1} (\widehat{\Sigma}_{\text{GPCA}} - \Sigma) \Sigma^{-1} \| \\
\leq & \, \| \widehat{\Sigma}_{\text{GPCA}}^{-1} \| \| \widehat{\bGamma}^S - \bGamma \| \| \Sigma^{-1} \|
+ \| \widehat{\Sigma}_{\text{GPCA}}^{-1} \| \| (\widehat{\beta} - \beta \bR) \bD_F^{-\frac{1}{2}} \|
\| \Sigma^{-1} \beta \bR \bE_{F,R} \bD_F^{\frac{1}{2}} \| \\
& + \| \widehat{\Sigma}_{\text{GPCA}}^{-1} \widehat{\beta} \| \| \widehat{\bE} - \bE_{F,R} \| \| \Sigma^{-1} \beta \bR \|
+ \| \widehat{\Sigma}_{\text{GPCA}}^{-1} \widehat{\beta} \widehat{\bE} \bD_F^{\frac{1}{2}} \|
\| (\widehat{\beta} - \beta \bR) \bD_F^{-\frac{1}{2}} \| \| \Sigma^{-1} \|.
\end{align*}
We bound each term in this decomposition.

First, by Lemmas~\ref{GPCA G error}, ~\ref{lemma: H strong residual}, \ref{lemma1: gpca pre-avg bias}(i), \ref{lemma: pca H pre-avg bias}(i),(iv), and~\ref{lemma: loading error F norm}(v),
\begin{align*}
\| \widehat{\bE} - \bE_{F,R} \|
\leq \| \widehat{\bE} - \bE_R \| + \| \bR^{-1} \|^2 \| \bE_{\bar{F}} - \bE^F \|
= O_p\Big(\phi_n +  n_\delta^{-\frac{1}{2}} \sqrt{\log p_1}\Big)
= O_p(\phi_n).
\end{align*}

By Assumptions~\ref{asmp:Orthogonal} and~\ref{asmp:factor strength}, $\|\bE_{F,R}^{-1}\| \leq \|\bR\|^2 \|(\bE^F)^{-1}\| = O_p(1)$, and by Weyl's inequality, $\|\widehat{\bE}^{-1}\| = O_p(1)$. Using $\beta \bR \bE_{F,R} \bR^\top \beta^\top \preceq \Sigma$ and $\widehat{\beta} \widehat{\bE} \widehat{\beta}^\top \preceq \widehat{\Sigma}_{\text{GPCA}}$, we have
\begin{align*}
\| \Sigma^{-1} \beta \bR \|^2
\leq \| \Sigma^{-1} \| \| \bE_{F,R}^{-1} \|
= O_p(1),
\qquad
\| \widehat{\Sigma}_{\text{GPCA}}^{-1} \widehat{\beta} \|^2
\leq \| \widehat{\Sigma}_{\text{GPCA}}^{-1} \| \| \widehat{\bE}^{-1} \|
= O_p(1).
\end{align*}

Second, by Assumption~\ref{asmp:clusters}, \eqref{lemma2: betaG MAX} of Lemma~\ref{GPCA G error}, and Lemma~\ref{lemma: H strong residual}, we have
\begin{align*}
\| (\beta \bR - \widehat{\beta}) \bD_F^{-\frac{1}{2}} \|
\leq & \, \|M_1\| \, \|(\beta^G \bR^G - \widehat{\beta}^G) \bD^{-\frac{1}{2}}\|_F
+ p_1^{-\frac{1}{2}} \|\beta^H \bR^H - \widehat{\beta}^H\|_F \\
\leq & \, c_2^{\frac{1}{2}} \Big(\frac{p_1}{m_1}\Big)^{\frac{1}{2}} \sum_{l=1}^{r_G} p_1^{-\frac{1-\vartheta_{1,l}}{2}} \|(\beta^G \bR^G - \widehat{\beta}^G)_{\cdot l}\|_2
+ p_1^{-\frac{1}{2}} \|\beta^H \bR^H - \widehat{\beta}^H\|_F \\
= & \, O_p\bigg(\Big(\frac{p_1}{m_1}\Big)^{\frac{1}{2}} p_1^{-\frac{1-\vartheta_1}{2}} \cdot m_1^{\frac{1}{2}} \Big((\widetilde{\varsigma}_p^{\frac{1}{2}} \wedge 1) n_\delta^{-\frac{1}{2}} \sqrt{\log p_1} + p_1^{\frac{\vartheta_1}{2} - 1} \varsigma_p\Big) \\
& \qquad + p_1^{-\frac{1}{2}} \cdot p_1^{\frac{1}{2}} \phi_n\bigg) \\
= & \, O_p\Big(p_1^{\frac{\vartheta_1}{2}} (\widetilde{\varsigma}_p^{\frac{1}{2}} \wedge 1) n_\delta^{-\frac{1}{2}} \sqrt{\log p_1} + p_1^{\vartheta_1 - 1} \varsigma_p + \phi_n\Big) \\
= & \, O_p\big(\phi_n^{\frac{1}{2}} \phi_{G,n}^{\frac{1}{2}} + \phi_n\big)
= o_p(1).
\end{align*}

Third, to bound $\|\Sigma^{-1} \beta \bR \bE_{F,R} \bD_F^{\frac{1}{2}}\|$ and $\|\widehat{\Sigma}_{\text{GPCA}}^{-1} \widehat{\beta} \widehat{\bE} \bD_F^{\frac{1}{2}}\|$, by Assumption~\ref{asmp:clusters} and the eigenvalue bounds in the proofs of Lemmas~\ref{GPCA G error} and~\ref{lemma: H strong residual}, the eigenvalues of both diagonal blocks of $\bD_F^{-\frac{1}{2}} \widehat{\beta}^\top \widehat{\beta} \bD_F^{-\frac{1}{2}}$ are bounded above and away from zero in probability. Since $M_1^\top \beta^H = 0$, by Lemma~\ref{lemma: H strong residual}, the off-diagonal block has spectral norm at most
\begin{align*}
\|M_1 \widehat{\beta}^G \bD^{-\frac{1}{2}}\| \, p_1^{-\frac{1}{2}} \| \widehat{\beta}^H - \beta^H \bR^H \|_F
= O_p\big(p_1^{-\frac{1}{2}} \cdot p_1^{\frac{1}{2}} \phi_n\big)
= O_p(\phi_n)
= o_p(1).
\end{align*}
Hence all singular values of $\widehat{\beta} \bD_F^{-\frac{1}{2}}$ are bounded above and away from zero with probability, and since $\|(\beta \bR - \widehat{\beta}) \bD_F^{-\frac{1}{2}}\| = o_p(1)$, the same holds for $\beta \bR \bD_F^{-\frac{1}{2}}$.

Moreover, since $\bGamma \preceq \Sigma$ implies $\|\Sigma^{-\frac{1}{2}} \bGamma^{\frac{1}{2}}\| \leq 1$, we have
\begin{align*}
\| \Sigma^{-1} \bGamma \|
\leq \| \Sigma^{-\frac{1}{2}} \| \, \| \Sigma^{-\frac{1}{2}} \bGamma^{\frac{1}{2}} \| \, \| \bGamma^{\frac{1}{2}} \|
= O_p\big(\varsigma_p^{\frac{1}{2}}\big),
\end{align*}
and similarly $\|\widehat{\Sigma}_{\text{GPCA}}^{-1} \widehat{\bGamma}^S\| = O_p(\varsigma_p^{\frac{1}{2}})$ since $\widehat{\bGamma}^S \preceq \widehat{\Sigma}_{\text{GPCA}}$ and $\|\widehat{\bGamma}^S\| \leq \|\bGamma\| + \|\widehat{\bGamma}^S - \bGamma\| = O_p(\varsigma_p)$. Using $\Sigma^{-1} (\Sigma - \bGamma) = I_{p_1} - \Sigma^{-1} \bGamma$, we have
\begin{align*}
\Sigma^{-1} \beta \bR \bE_{F,R} \bD_F^{\frac{1}{2}}
= (I_{p_1} - \Sigma^{-1} \bGamma) \beta \bR \bD_F^{-\frac{1}{2}}
\bigg(\bD_F^{-\frac{1}{2}} \bR^\top \beta^\top \beta \bR \bD_F^{-\frac{1}{2}}\bigg)^{-1},
\end{align*}
so
\begin{align*}
\| \Sigma^{-1} \beta \bR \bE_{F,R} \bD_F^{\frac{1}{2}} \|
\leq & \, \|I_{p_1} - \Sigma^{-1} \bGamma\| \, \|\beta \bR \bD_F^{-\frac{1}{2}}\| \,
\bigg\|\bigg(\bD_F^{-\frac{1}{2}} \bR^\top \beta^\top \beta \bR \bD_F^{-\frac{1}{2}}\bigg)^{-1}\bigg\| \\
= & \, O_p\big(\varsigma_p^{\frac{1}{2}}\big),
\end{align*}
and identically $\|\widehat{\Sigma}_{\text{GPCA}}^{-1} \widehat{\beta} \widehat{\bE} \bD_F^{\frac{1}{2}}\| = O_p(\varsigma_p^{\frac{1}{2}})$.

Then, we have
\begin{align*}
\| \widehat{\Sigma}_{\text{GPCA}}^{-1} - \Sigma^{-1} \|
= & \, O_p\Big( \varsigma_p \phi_n^{1-q}
+  (\phi_n^{\frac{1}{2}} \phi_{G,n}^{\frac{1}{2}} + \phi_n) \cdot \varsigma_p^{\frac{1}{2}} \\
& \qquad +  \phi_n
+ \varsigma_p^{\frac{1}{2}} \cdot (\phi_n^{\frac{1}{2}} \phi_{G,n}^{\frac{1}{2}} + \phi_n) \Big) \\
= & \, O_p\Big(\varsigma_p \phi_n^{1-q} + \varsigma_p^{\frac{1}{2}} \phi_n^{\frac{1}{2}} \phi_{G,n}^{\frac{1}{2}}\Big),
\end{align*}
where the last equality uses $\varsigma_p \gtrsim 1$ under Assumption~\ref{asmp:sparsity}, which implies $\phi_n + \varsigma_p^{\frac{1}{2}} \phi_n \lesssim \varsigma_p \phi_n^{1-q}$.
\end{proof}

\section{GPCA with TSR Reconstruction under Nonorthogonal Loadings} \label{app:gpca-tsr}

\subsection{Algorithm and Proof of Theorem~\ref{thm:group-first-tsr}}

Algorithm~\ref{alg:gpca-tsr} retains the group-first ordering of GPCA and uses TSR to reconstruct the combined group and mixed-factor component under Assumption~\ref{asmp:group-mix}. Theorem~\ref{thm:group-first-tsr} establishes the corresponding error bounds.

\begin{algorithm}[ht!]
\caption{GPCA with TSR Reconstruction (GPCA-TSR) under Assumption~\ref{asmp:group-mix}} \label{alg:gpca-tsr}
\KwIn{The inputs of Algorithm~\ref{alg:GPCA}, with $r_G$ replaced by $r_G + r_{\text{mix}}$.}
\KwOut{
Estimated membership $\widehat{M}_1$, loadings $\widehat{\bB}_{\text{mix},\text{TSR}}$ and $\widehat{\beta}^H$,
factors $\widehat{\bar{\bG}}^{\text{mix}}$ and $\widehat{\bar{\bH}}$,
and integrated covariance estimator $\widehat{\Sigma}_{\text{GPCA-TSR}}$.
}
Apply the tensor time series clustering and pre-averaging steps of Algorithm~\ref{alg:GPCA} to obtain $\widehat{M}_1$, $\widehat{P}_1$, $\bar{\bY}^{\star}$, and $w_n$.\;
Apply PCA to $\widehat{P}_1 \bar{\bY}^{\star}$ and retain the leading $r_G + r_{\text{mix}}$ components, using the factor normalization in Algorithm~\ref{alg:GPCA}, to obtain $\widehat{\bar{\bG}}^{\text{mix}}$ with $w_n \widehat{\bar{\bG}}^{\text{mix}} (\widehat{\bar{\bG}}^{\text{mix}})^\top = I_{r_G + r_{\text{mix}}}$.\;
Treat $\widehat{\bar{\bG}}^{\text{mix}}$ as observable factors and apply the TSR in \citet{DaiLuXiu2019}: regress $\bar{\bY}^{\star}$ on $\widehat{\bar{\bG}}^{\text{mix}}$ and set
$\widehat{\bB}_{\text{mix},\text{TSR}} = w_n \bar{\bY}^{\star} (\widehat{\bar{\bG}}^{\text{mix}})^\top$ and $\widehat{\bL}^{\text{mix}} = \widehat{\bB}_{\text{mix},\text{TSR}} \widehat{\bB}_{\text{mix},\text{TSR}}^\top$.\;
Apply PCA to $\bar{\bY}^{\star} - \widehat{\bB}_{\text{mix},\text{TSR}} \widehat{\bar{\bG}}^{\text{mix}}$ and retain the leading $r_H$ components, using the factor normalization in Algorithm~\ref{alg:GPCA}, to obtain $\widehat{\bar{\bH}}$ and $\widehat{\beta}^H$, and set $\widehat{\bL}^H = \widehat{\beta}^H (\widehat{\beta}^H)^\top$.\;
Calculate the estimated common component of the pre-averaged returns:
$$
\widehat{\bar{\bY}}
= \widehat{\bB}_{\text{mix},\text{TSR}} \widehat{\bar{\bG}}^{\text{mix}} + \widehat{\beta}^H \widehat{\bar{\bH}}.
$$
Construct the low-rank and raw idiosyncratic covariance estimators:
\begin{align*}
\widehat{\bL}
= w_n \widehat{\bar{\bY}} (\widehat{\bar{\bY}})^\top,\qquad
\widehat{\bGamma}
= w_n \bigl( \bar{\bY}^{\star} - \widehat{\bar{\bY}} \bigr)
\bigl( \bar{\bY}^{\star} - \widehat{\bar{\bY}} \bigr)^\top.
\end{align*}
Threshold the off-diagonal entries of $\widehat{\bGamma}$ as in Algorithm~\ref{alg:GPCA} to obtain $\widehat{\bGamma}^S$.\;
Return $\widehat{M}_1$, $\widehat{\bB}_{\text{mix},\text{TSR}}$, $\widehat{\bar{\bG}}^{\text{mix}}$, $\widehat{\beta}^H$, $\widehat{\bar{\bH}}$, and $\widehat{\Sigma}_{\text{GPCA-TSR}} = \widehat{\bL} + \widehat{\bGamma}^S$.\;
\end{algorithm}

\begin{proof}[\bf Proof of Theorem~\ref{thm:group-first-tsr}]
By the rate conditions in Theorem~\ref{thm:factor loading} and Assumption~\ref{asmp:sparsity}, $\phi_{G,n} = o(1)$ and $\phi_n = o(1)$. By Proposition~\ref{prop:exact-recovery}, we take $\widehat{M}_1 = M_1$ up to a permutation of the group labels. Write $\bar{\bU}^{\text{mix}} = \beta^H \bar{\bH} + \bar{\bZ}^{\star}$, $\widetilde{\bar{\bY}}^{\star} = P_1 \bar{\bY}^{\star}$, and $\widetilde{\bar{\bZ}}^{\star} = P_1 \bar{\bZ}^{\star}$. Since $P_1 \beta^H = 0$, we have
\begin{align*}
\bar{\bY}^{\star}
= \beta^{G,\text{mix}} \bar{\bG}^{\text{mix}} + \bar{\bU}^{\text{mix}}, \qquad
\widetilde{\bar{\bY}}^{\star}
= \beta^{G,\text{mix},P_1} \bar{\bG}^{\text{mix}} + \widetilde{\bar{\bZ}}^{\star}.
\end{align*}
Recall from Algorithm~\ref{alg:gpca-tsr} that $w_n \widehat{\bar{\bG}}^{\text{mix}} (\widehat{\bar{\bG}}^{\text{mix}})^\top = I_{r_G+r_{\text{mix}}}$ and
\begin{align*}
\widehat{\bB}_{\text{mix},\text{TSR}}
= w_n \bar{\bY}^{\star} (\widehat{\bar{\bG}}^{\text{mix}})^\top,
\qquad
\widehat{\bL}^{\text{mix}}
= \widehat{\bB}_{\text{mix},\text{TSR}} \widehat{\bB}_{\text{mix},\text{TSR}}^\top.
\end{align*}

\noindent\textbf{For \eqref{eq:mix-covariance-rate}}, write $E^{\bar{G}^{\text{mix}}} = w_n \bar{\bG}^{\text{mix}} (\bar{\bG}^{\text{mix}})^\top$ and define $\bR^{\text{mix}} = w_n \bar{\bG}^{\text{mix}} (\widehat{\bar{\bG}}^{\text{mix}})^\top$. Applying Lemma~\ref{GPCA G error} to the group-averaged panel $\widetilde{\bar{\bY}}^{\star} = \beta^{G,\text{mix},P_1} \bar{\bG}^{\text{mix}} + \widetilde{\bar{\bZ}}^{\star}$ under Assumption~\ref{asmp:group-mix}, we have $\|\bR^{\text{mix}}\| = O_p(1)$, $\|(\bR^{\text{mix}})^{-1}\| = O_p(1)$, and
\begin{align*}
w_n^{\frac{1}{2}} \|\widehat{\bar{\bG}}^{\text{mix}} - (\bR^{\text{mix}})^{-1} \bar{\bG}^{\text{mix}}\|
= O_p\Big(p_1^{\frac{\vartheta_1 - 1}{2}} \varsigma_p^{\frac{1}{2}} + n_\delta^{-\frac{1}{4}} \phi_{G,n}\Big).
\end{align*}
In particular, by Assumption~\ref{asmp:bounded}, $\|\beta^{G,\text{mix}} \bR^{\text{mix}}\|_{\MAX} = O_p(1)$.

We first bound the TSR loading error $\widehat{\bB}_{\text{mix},\text{TSR}} - \beta^{G,\text{mix}} \bR^{\text{mix}}$. Using $\bar{\bY}^{\star} = \beta^{G,\text{mix}} \bar{\bG}^{\text{mix}} + \beta^H \bar{\bH} + \bar{\bZ}^{\star}$ and $\bR^{\text{mix}} = w_n \bar{\bG}^{\text{mix}} (\widehat{\bar{\bG}}^{\text{mix}})^\top$, we have
\begin{align*}
\widehat{\bB}_{\text{mix},\text{TSR}} - \beta^{G,\text{mix}} \bR^{\text{mix}}
= w_n \bar{\bU}^{\text{mix}} (\widehat{\bar{\bG}}^{\text{mix}})^\top
= \beta^H w_n \bar{\bH} (\widehat{\bar{\bG}}^{\text{mix}})^\top
+ w_n \bar{\bZ}^{\star} (\widehat{\bar{\bG}}^{\text{mix}})^\top.
\end{align*}
By the proof of Lemma~\ref{lemma: group common component error} applied to $\widetilde{\bar{\bY}}^{\star}$, we have
\begin{align}
w_n \| \bar{\bH} (\widehat{\bar{\bG}}^{\text{mix}})^\top \|_{\MAX}
= O_p(\phi_n),
\qquad
w_n \| \bar{\bZ}^{\star} (\widehat{\bar{\bG}}^{\text{mix}})^\top \|_{\MAX}
= O_p(\phi_n).
\label{eq:tsr-I-col}
\end{align}
Hence, by Assumption~\ref{asmp:bounded},
\begin{align*}
\|\widehat{\bB}_{\text{mix},\text{TSR}} - \beta^{G,\text{mix}} \bR^{\text{mix}}\|_{\MAX}
\leq & \, r_H \|\beta^H\|_{\MAX} w_n \|\bar{\bH} (\widehat{\bar{\bG}}^{\text{mix}})^\top\|_{\MAX}
+ w_n \|\bar{\bZ}^{\star} (\widehat{\bar{\bG}}^{\text{mix}})^\top\|_{\MAX} \\
= & \, O_p(  \phi_n + \phi_n)
= O_p(\phi_n),
\end{align*}
and therefore $\|\widehat{\bB}_{\text{mix},\text{TSR}}\|_{\MAX} = O_p(1)$.

Next, as in \eqref{eq:G-cov-identity}, $E^{\bar{G}^{\text{mix}}} - \bR^{\text{mix}} (\bR^{\text{mix}})^\top = w_n (\bar{\bG}^{\text{mix}} - \bR^{\text{mix}} \widehat{\bar{\bG}}^{\text{mix}}) (\bar{\bG}^{\text{mix}} - \bR^{\text{mix}} \widehat{\bar{\bG}}^{\text{mix}})^\top$, so by Lemma~\ref{GPCA G error} and the proof of Lemma~\ref{lemma1: gpca pre-avg bias}(i),
\begin{align*}
\|\bR^{\text{mix}} (\bR^{\text{mix}})^\top - E^{\text{mix}}\|
\leq & \, \|\bR^{\text{mix}}\|^2 w_n \|\widehat{\bar{\bG}}^{\text{mix}} - (\bR^{\text{mix}})^{-1} \bar{\bG}^{\text{mix}}\|^2
+ \|E^{\bar{G}^{\text{mix}}} - E^{\text{mix}}\| \\
= & \, O_p\Big(p_1^{\vartheta_1 - 1} \varsigma_p + n_\delta^{-\frac{1}{2}} \phi_{G,n}^2 + n_\delta^{-\frac{1}{2}}\Big)
= O_p(\phi_n).
\end{align*}

Using similar arguments as in the proof of \eqref{eq: LG MAX norm} in Theorem~\ref{thm:L MAX erorr}, we obtain
\begin{align*}
\|\widehat{\bL}^{\text{mix}} - \bL^{\text{mix}}\|_{\MAX}
\leq & \, C \|\widehat{\bB}_{\text{mix},\text{TSR}} - \beta^{G,\text{mix}} \bR^{\text{mix}}\|_{\MAX}
\big(\|\widehat{\bB}_{\text{mix},\text{TSR}}\|_{\MAX} + \|\beta^{G,\text{mix}} \bR^{\text{mix}}\|_{\MAX}\big) \\
& + C \|\beta^{G,\text{mix}}\|_{\MAX}^2 \|\bR^{\text{mix}} (\bR^{\text{mix}})^\top - E^{\text{mix}}\| \\
= & \, O_p\big(\phi_n + \phi_n\big)
= O_p(\phi_n),
\end{align*}
proving \eqref{eq:mix-covariance-rate}.

\noindent\textbf{For \eqref{eq:tsr-global-covariance-rate}}, let $\bar{\bY}^{(-G)} = \bar{\bY}^{\star} - \widehat{\bB}_{\text{mix},\text{TSR}} \widehat{\bar{\bG}}^{\text{mix}}$. By the definition of $\widehat{\bB}_{\text{mix},\text{TSR}}$ and $w_n \widehat{\bar{\bG}}^{\text{mix}} (\widehat{\bar{\bG}}^{\text{mix}})^\top = I_{r_G + r_{\text{mix}}}$, we have $\bar{\bY}^{(-G)} (\widehat{\bar{\bG}}^{\text{mix}})^\top = 0$, and hence $\widehat{\Sigma}^H = w_n \bar{\bY}^{(-G)} (\bar{\bY}^{(-G)})^\top = w_n \bar{\bY}^{\star} (\bar{\bY}^{\star})^\top - \widehat{\bL}^{\text{mix}}$. By \eqref{eq:mix-covariance-rate}, Lemma~\ref{lemma1: gpca pre-avg bias}(i), and Lemma~\ref{lemma: pca H pre-avg bias}(i)--(v),
\begin{align*}
& \|\widehat{\Sigma}^H - \beta^H E^{\bar{H}} (\beta^H)^\top - \bGamma\|_{\MAX} \\
\leq & \, \|w_n \bar{\bY}^{\star} (\bar{\bY}^{\star})^\top - \Sigma\|_{\MAX}
+ \|\widehat{\bL}^{\text{mix}} - \bL^{\text{mix}}\|_{\MAX}
+ r_H^2 \|\beta^H\|_{\MAX}^2 \|E^{\bar{H}} - E^H\|_{\MAX} \\
= & \, O_p\Big(n_\delta^{-\frac{1}{2}} \sqrt{\log p_1} + \phi_n +  n_\delta^{-\frac{1}{2}} \sqrt{\log p_1}\Big)
= O_p(\phi_n),
\end{align*}
which implies $\|\widehat{\Sigma}^H - \beta^H E^{\bar{H}} (\beta^H)^\top\| \leq p_1 \|\widehat{\Sigma}^H - \beta^H E^{\bar{H}} (\beta^H)^\top - \bGamma\|_{\MAX} + \|\bGamma\| = O_p(p_1 \phi_n + \varsigma_p) = o_p(p_1)$ and $\widehat{\lambda}_j^H \asymp_p p_1$ for $1 \leq j \leq r_H$ by Weyl's inequality. 

Under the factor normalization in Algorithm~\ref{alg:gpca-tsr}, define $\bR^H = E^{\bar{H}} (\beta^H)^\top \widehat{\beta}^H (\widehat{\bLambda}^H)^{-1}$, so that $\|\bR^H\| = O_p(1)$ and
\begin{align*}
\widehat{\beta}^H - \beta^H \bR^H
= \big(\widehat{\Sigma}^H - \beta^H E^{\bar{H}} (\beta^H)^\top - \bGamma\big) \widehat{\beta}^H (\widehat{\bLambda}^H)^{-1}
+ \bGamma \widehat{\beta}^H (\widehat{\bLambda}^H)^{-1}.
\end{align*}

Since $\|\widehat{\beta}^H\|_1 \leq p_1^{\frac{1}{2}} (\widehat{\lambda}_1^H)^{\frac{1}{2}} = O_p(p_1)$, $\|\bGamma\|_\infty = O_p(\varsigma_p)$, and $\|(\widehat{\bLambda}^H)^{-1}\| = O_p(p_1^{-1})$, substituting $\widehat{\beta}^H = \beta^H \bR^H + (\widehat{\beta}^H - \beta^H \bR^H)$ into the second term gives
\begin{align*}
\|\widehat{\beta}^H - \beta^H \bR^H\|_{\MAX}
\leq & \, \|\widehat{\Sigma}^H - \beta^H E^{\bar{H}} (\beta^H)^\top - \bGamma\|_{\MAX} \|\widehat{\beta}^H\|_1 \|(\widehat{\bLambda}^H)^{-1}\| \\
& + \|\bGamma\|_\infty \big(\|\beta^H \bR^H\|_{\MAX} + \|\widehat{\beta}^H - \beta^H \bR^H\|_{\MAX}\big) \|(\widehat{\bLambda}^H)^{-1}\| \\
= & \, O_p(\phi_n) + O_p(p_1^{-1}\varsigma_p)\big(O_p(1) + \|\widehat{\beta}^H - \beta^H \bR^H\|_{\MAX}\big),
\end{align*}
which implies $\|\widehat{\beta}^H - \beta^H \bR^H\|_{\MAX} = O_p(\phi_n)$ and $\|\widehat{\beta}^H\|_{\MAX} = O_p(1)$. Since $(\widehat{\beta}^H)^\top \widehat{\beta}^H = \widehat{\bLambda}^H$, we have
\begin{align*}
\|(\bR^H)^\top (E^{\bar{H}})^{-1} \bR^H - I_{r_H}\|
= \|(\widehat{\beta}^H - \beta^H \bR^H)^\top \widehat{\beta}^H (\widehat{\bLambda}^H)^{-1}\|
= O_p\Big(p_1^{\frac{1}{2}} \phi_n \cdot p_1^{\frac{1}{2}} \cdot p_1^{-1}\Big)
= O_p(\phi_n),
\end{align*}
and by inversion and Lemma~\ref{lemma: pca H pre-avg bias}(i), $\|\bR^H (\bR^H)^\top - E^H\| = O_p(\phi_n)$.

Applying the same argument as in the proof of \eqref{eq: LH MAX norm} in Theorem~\ref{thm:L MAX erorr} proves \eqref{eq:tsr-global-covariance-rate}.

\noindent\textbf{For \eqref{eq:tsr-covariance-max} and \eqref{eq:tsr-covariance-relative}}, since $\bar{\bY}^{(-G)} (\widehat{\bar{\bG}}^{\text{mix}})^\top = 0$ implies $\widehat{\bar{\bH}} (\widehat{\bar{\bG}}^{\text{mix}})^\top = 0$, we have $\widehat{\bL} = \widehat{\bL}^{\text{mix}} + \widehat{\bL}^H$ and $\widehat{\bGamma} = \widehat{\Sigma}^H - \widehat{\bL}^H$. Using $\|\widehat{\Sigma}^H - \beta^H E^{\bar{H}} (\beta^H)^\top - \bGamma\|_{\MAX} = O_p(\phi_n)$ and \eqref{eq:tsr-global-covariance-rate}, by the proof of Lemma~\ref{lem:sparsity part norm}, we obtain $\|\widehat{\bGamma}^S - \bGamma\|_{\MAX} = O_p(\phi_n)$ and $\|\widehat{\bGamma}^S - \bGamma\| = O_p(\varsigma_p \phi_n^{1-q})$. Combining these bounds with \eqref{eq:mix-covariance-rate} and \eqref{eq:tsr-global-covariance-rate} proves \eqref{eq:tsr-covariance-max}. 

Finally, since $\widehat{\bL} = \widehat{\bL}^{\text{mix}} + \widehat{\bL}^H$ with $\|\widehat{\bB}_{\text{mix},\text{TSR}} - \beta^{G,\text{mix}} \bR^{\text{mix}}\|_{\MAX} = O_p(\phi_n)$, $\|\widehat{\beta}^H - \beta^H \bR^H\|_{\MAX} = O_p(\phi_n)$, $\|\bR^{\text{mix}} (\bR^{\text{mix}})^\top - E^{\text{mix}}\| = O_p(\phi_n)$, and $\|\bR^H (\bR^H)^\top - E^H\| = O_p(\phi_n)$, applying the same arguments as in Lemma~\ref{lemma: loading error F norm} and the proof of \eqref{Sigma Sigma norm} in Theorem~\ref{thm:COV hat} proves \eqref{eq:tsr-covariance-relative}.
\end{proof}

\subsection{Comparison of GPCA and GPCA-TSR}

When $r_{\text{mix}} = 0$, we have $\alpha_{P_1,j} = 1$ for $1 \leq j \leq r_G$, and $\bL^{\text{mix}} = \bL^G$. Let $\widehat{\bL}^G_{\text{TSR}} = \widehat{\bB}_{\text{mix},\text{TSR}} \widehat{\bB}_{\text{mix},\text{TSR}}^\top$ denote the GPCA-TSR estimator $\widehat{\bL}^{\text{mix}}$ in this case, and recall $\widehat{\bL}^G_{\text{GPCA}} = \widehat{M}_1 \widehat{\beta}^G (\widehat{\beta}^G)^\top \widehat{M}_1^\top$. On the exact-recovery event, GPCA and GPCA-TSR extract the same factors $\widehat{\bar{\bG}}$ from $P_1 \bar{\bY}^{\star}$. Since $Q_1 = M_1 P_1$ and $Q_1 \widehat{\bB}_{\text{mix},\text{TSR}} = M_1 P_1 \widehat{\bB}_{\text{mix},\text{TSR}} = M_1 \widehat{\beta}^G$, we have
\begin{align*}
\widehat{\bL}^G_{\text{GPCA}} = Q_1 \widehat{\bL}^G_{\text{TSR}} Q_1,
\qquad
\bL^G = Q_1 \bL^G Q_1.
\end{align*}
Each row of $Q_1$ has nonnegative entries summing to one, so in finite samples,
\begin{align*}
\|\widehat{\bL}^G_{\text{GPCA}} - \bL^G\|_{\MAX}
= \|Q_1 (\widehat{\bL}^G_{\text{TSR}} - \bL^G) Q_1\|_{\MAX}
\leq \|\widehat{\bL}^G_{\text{TSR}} - \bL^G\|_{\MAX}.
\end{align*}
The difference between \eqref{eq:thm betaG}, \eqref{eq: LG MAX norm} and \eqref{eq:tsr-I-col}, \eqref{eq:mix-covariance-rate} arises from the asset-level regression in GPCA-TSR, which involves $w_n \bar{\bZ}^{\star} \bar{\bG}^\top$ instead of $w_n P_1 \bar{\bZ}^{\star} \bar{\bG}^\top$, so GPCA shrinks the entrywise loading sampling term by $\widetilde{\varsigma}_p^{\frac{1}{2}} \wedge 1$.

When $\alpha_{P_1,j} < 1$ for some mixed factor $j$, let $\widehat{\bL}^{\text{mix}}_{\text{GPCA}} = \widehat{M}_1 \widehat{\beta}^G (\widehat{\beta}^G)^\top \widehat{M}_1^\top$ denote the group component fitted by GPCA with $r_G + r_{\text{mix}}$ factors in the group step. On the exact-recovery event, its columns lie in the group space, so $Q_{1,\perp} \widehat{\bL}^{\text{mix}}_{\text{GPCA}} = 0$. By Assumptions~\ref{asmp:clusters} and~\ref{asmp:group-mix},
\begin{align*}
\| \widehat{\bL}^{\text{mix}}_{\text{GPCA}} - \bL^{\text{mix}} \|
\geq & \| Q_{1,\perp} \bL^{\text{mix}} Q_{1,\perp} \| 
\geq  \lambda_{\min}(E^{\text{mix}}) \| Q_{1,\perp} \beta^{G,\text{mix}}_{\cdot j} \|_2^2 \\
= & \lambda_{\min}(E^{\text{mix}}) (1 - \alpha_{P_1,j}) \| \beta^{G,\text{mix}}_{\cdot j} \|_2^2
\gtrsim (1 - \alpha_{P_1,j}) p_1^{1-\vartheta_{1,j}}.
\end{align*}
Then,
\begin{align*}
\| \widehat{\bL}^{\text{mix}}_{\text{GPCA}} - \bL^{\text{mix}} \|_{\MAX}
\geq p_1^{-1} \| \widehat{\bL}^{\text{mix}}_{\text{GPCA}} - \bL^{\text{mix}} \|
\gtrsim (1 - \alpha_{P_1,j}) p_1^{-\vartheta_{1,j}}.
\end{align*}

The simulation in Appendix~\ref{app:simulation-Non-orthogonal} illustrates this contrast for the full low-rank component $\bL$. Panel B of Table~\ref{tab:cov-error-nonorth} shows a substantially larger spectral-norm error for GPCA than for GPCA-TSR, even though their MAX-norm errors are close.

\end{document}